\documentclass[12pt]{iopart}
\ifdefined\pdftexversion
  \pdfoutput=1
\fi

\usepackage[utf8]{inputenc}
\usepackage[english]{babel}
\usepackage{iopams}
\usepackage{booktabs}
\usepackage{graphicx}
\usepackage{placeins}
\usepackage{makecell}
\usepackage{multirow}
\usepackage{tikz}
\newcommand{\nestfigtext}{\fontencoding{T1}\fontfamily{DejaVuSans-TLF}\selectfont}
\newcommand{\nestfiglabelsize}{\fontsize{8.5}{10.2}\selectfont}
\DeclareMathAlphabet{\nestfigvar}{T1}{DejaVuSans-TLF}{m}{it}
\DeclareMathAlphabet{\nestfigupright}{T1}{DejaVuSans-TLF}{m}{n}
\tikzset{
  every picture/.append style={
    font=\fontsize{9.5}{11.5}\selectfont,
    execute at begin node=\nestfigtext
  },
  figure panel/.style={font=\nestfiglabelsize},
  figure index/.style={font=\nestfiglabelsize\itshape}
}
\usepackage[ruled,linesnumbered]{algorithm2e}
\usepackage{xcolor}
\usepackage{url}
\usepackage{cite}
\usepackage{longtable}
\makeatletter
\expandafter\let\csname equation*\endcsname\relax
\expandafter\let\csname endequation*\endcsname\relax
\let\NestIOPEquation\equation
\let\NestIOPEndEquation\endequation
\RequirePackage{amsmath,amsthm}
\let\NestAMSEquation\equation
\let\NestAMSEndEquation\endequation
\let\equation\NestIOPEquation
\let\endequation\NestIOPEndEquation
\theoremstyle{definition}
\newtheorem{definition}{Definition}
\theoremstyle{plain}
\newcommand{\StartSupplement}{%
  \setlength{\paperwidth}{210mm}\setlength{\paperheight}{297mm}%
  \pdfpagewidth=\paperwidth\pdfpageheight=\paperheight
  \makeatletter\input{size11.clo}\makeatother
  \setlength{\hoffset}{0pt}\setlength{\voffset}{0pt}%
  \setlength{\oddsidemargin}{0pt}\setlength{\evensidemargin}{0pt}%
  \setlength{\topmargin}{\dimexpr-\headheight-\headsep\relax}%
  \setlength{\textwidth}{\dimexpr\paperwidth-2in\relax}%
  \setlength{\textheight}{\dimexpr\paperheight-2in\relax}%
  \hsize=\textwidth\linewidth=\textwidth\columnwidth=\textwidth
  \vsize=\textheight\@colht=\textheight\@colroom=\textheight
  \setlength{\LTcapwidth}{\textwidth}%
  \setcounter{section}{0}\setcounter{subsection}{0}\setcounter{equation}{0}%
  \setcounter{figure}{0}\setcounter{table}{0}\setcounter{footnote}{0}%
  \setcounter{theorem}{0}\setcounter{definition}{0}%
  \renewcommand{\thefigure}{S\arabic{figure}}%
  \renewcommand{\thefootnote}{\arabic{footnote}}%
  \pagenumbering{arabic}\pagestyle{plain}%
  \let\equation\NestAMSEquation\let\endequation\NestAMSEndEquation
  \let\NestRefs\thebibliography
  \def\thebibliography##1{\section*{References}\NestRefs{##1}}%
  \normalsize
}
\newcommand{\SupplementTitle}[1]{\begin{center}\LARGE #1\par\end{center}}
\makeatother
\usepackage[hidelinks,hypertexnames=false]{hyperref}

\DontPrintSemicolon
\SetAlgoCaptionSeparator{.}
\SetKwInput{KwInput}{Input}
\SetKwInput{KwOutput}{Output}

\providecommand{\DoNotMakeWarningsErrors}{}

\newtheorem{theorem}{Theorem}

\begin{document}
\pdfbookmark[0]{Manuscript}{manuscript-start}
% Main manuscript
\title[Nested Local Optimization of Tensor-Network Contraction Trees]{Nested Local Optimization of Tensor-Network Contraction Trees for Quantum Simulation}

\author{Chao Wang$^{1}$, Shao-Jun Dong$^{1}$, Yu-Chun Wu$^{1,2,3}$ and Guo-Ping Guo$^{1,2,3,4}$}

\address{$^1$Institute of Artificial Intelligence, Hefei Comprehensive National Science Center, Hefei, P.R. China}
\address{$^2$Laboratory of Quantum Information, University of Science and Technology of China, Hefei, P.R. China}
\address{$^3$Anhui Province Key Laboratory of Quantum Network, Anhui, P.R. China}
\address{$^4$Origin Quantum Computing Technology (Hefei) Co., Ltd., Chengdu, P.R. China}

\eads{Shao-Jun Dong: \mailto{sj.dong@iai.ustc.edu.cn}; Yu-Chun Wu: \mailto{wuyuchun@ustc.edu.cn}}

\begin{abstract}
Exact contraction of finite tensor networks is a central task in the classical simulation of quantum many-body systems and quantum circuits, but its arithmetic cost is determined by the contraction tree used to organize the binary contractions. Local optimization improves the tree one window at a time, but the exponential cost of exact search limits the window size. Simulated annealing (SA) can escape local minima by accepting cost increases, yet on some networks few runs approach the best cost it finds. We introduce nested local optimization (NLO), a structure-agnostic optimizer that can reorganize windows with hundreds of leaves in a single update. Within each selected window, NLO generates a candidate contraction tree with a randomized builder and refines it with an inner solver that optionally runs high-temperature SA and then performs a sequence of small-window local updates. We benchmark NLO on 20 networks spanning square and cubic projected entangled-pair state (PEPS) lattices and circuits from Sycamore-53 and Zuchongzhi-83, using random, Cotengra/KaHyPar, and greedy initial trees for each network. Among these cases, NLO generally finds low-cost contraction trees more consistently than either local optimization or SA alone. On some difficult networks, SA followed by NLO reaches a low-cost target in most runs, whereas SA alone rarely succeeds within the same total search time. When we enlarged the outer window and strengthened its inner solver, independent runs on some networks concentrated near the same low cost. This provides numerical evidence that these trees may be close to optimal. Building on NLO, we developed NestOpt, a single-core solver that constructs and optimizes contraction trees within a prescribed search time. In matched-time comparisons on four benchmark networks, NestOpt reaches the target costs more often than the tested configurations of Cotengra and Google's Tensor Network Contraction Optimizer (TNCO) at most budgets. Finally, we show that NLO is compatible with slicing and can reduce the work per subtask in distributed exact contraction by reoptimizing the tree after each cut. These results make NLO a practical route to finding low-cost contraction trees reliably and efficiently in large-scale tensor-network simulations of quantum systems.
\end{abstract}

% todo :: review one more time 

\section{Introduction}

Tensor networks have become a powerful framework across multiple scientific and technological domains. In condensed matter physics, they represent quantum many-body states. Tensor-network state ansatzes\cite{Orus14} provide central numerical tools for simulating many-body quantum systems\cite{buerschaper2009explicit,liao2017gapless,LWY18,liu2025accurate}. Tensor networks are also widely used in the classical simulation of quantum circuits\cite{berezutskii2025tensor,markov2008simulating,ibrahim2022contraction,burgholzer2023guidelines}, where quantum gates are naturally encoded as tensors whose indices correspond to qubit Hilbert spaces. In this context, estimating physical observables reduces to contracting the resulting tensor network. In particular, since Google's quantum supremacy experiment\cite{arute2019}, random-circuit sampling has become a prominent test bed for comparing quantum computation with classical simulation. On the one hand, advances in quantum processors have strengthened evidence for quantum advantage\cite{wu2021strong,zhu2022quantum,morvan2024phase,gao2025}. On the other hand, classical simulations based on tensor-network contraction\cite{Pan21,Pan22} continue to challenge these claims by pushing the limits of efficient simulation. In both quantum many-body and quantum-circuit applications, the usefulness of exact tensor-network contraction depends on whether the contractions can be organized efficiently.

Tensor-network contraction also appears in discrete computational problems such as constraint satisfaction problems (CSPs). Certain CSPs can be mapped to tensor networks whose contraction yields the number of solutions\cite{biamonte2015tensor}; for some such problems, tensor-network contraction has been shown to outperform the traditional miniC2D algorithm\cite{kourtis2019}.

For an exact contraction, the order of the binary contractions determines how much arithmetic is required, even though the result is independent of that order (Sec.~\ref{sect:statement}). Approaches to finding a low-cost order include exact search~\cite{pfeifer14}, heuristic optimization~\cite{Gray21,Alibaba,huang2021efficient,Gogate04,boixo17,schutski20,wahl2023}, and generative methods~\cite{meirom2022optimizing}.

For highly structured tensor networks, simple geometry-aware contraction orders can already provide strong reference points. For example, square or cubic projected-entangled-pair-state tensor networks (PEPS)\cite{verstraete2004} can be contracted by natural row-, column-, or layer-based orders that directly use the lattice geometry. Such constructions are valuable baselines, but they are not general contraction-tree optimizers: they do not by themselves solve the discrete search problem for arbitrary tensor networks, nor do they indicate whether a given contraction cost (number of scalar multiplications) is close to the best possible one.

The more general task is to find a low-cost contraction tree without assuming a particular lattice or circuit geometry. A tree we find gives an upper bound on the minimum contraction cost, but a single good result tells us little about whether substantially cheaper trees remain undiscovered. We therefore ask not only how low a cost the search can reach, but also whether independent searches return to the same cost when we allow larger changes to the tree.

Local optimization (LO)~\cite{Alibaba,huang2021efficient} improves an existing tree by choosing a window and treating the subtrees at its boundary as the inputs of an auxiliary tensor network. An exact solver determines how to contract these inputs, and the resulting order replaces the old one inside the window. A larger window allows more branches to be rearranged together, but the cost of exact search grows exponentially with the number of inputs. In our experiments, this limits repeated exact updates to windows of about 16 inputs.

Simulated annealing (SA) offers a different way to improve a contraction tree~\cite{schindler2020ordering}. By allowing moves that temporarily increase the cost, it can escape local minima~\cite{kirkpatrick1983}. This strategy has been used to optimize contraction orders for quantum circuits~\cite{google2025ergodicity}. In the rotation scheme considered here, however, each move changes only which two of three existing subtrees are contracted first. On difficult networks, rearranging several branches together may lower the cost even when the first rotations needed to do so raise it. A larger window would allow the combined change to be tested in a single update.

In this work, we propose nested local optimization (NLO), a general-purpose large-window improvement algorithm for tensor-network contraction trees. To enlarge the window, it is not necessary to solve the auxiliary network exactly: a sufficiently good contraction tree within a much larger window can be more valuable than the exact optimum within a small one. In each NLO update, we select a window in the current tree and generate a candidate tree for it with a randomized builder. We can first optimize the candidate with high-temperature SA to increase the chance of finding a lower-cost replacement. We then refine it by applying local optimization to smaller windows. With this inner search in place of the exact solver, we can reorganize windows with hundreds of frontier nodes in a single update using only the network connectivity and a contraction-cost function. We can also run SA on the full contraction tree to give NLO a better starting point and reach a target cost sooner.

Across the four network families and three initial-tree generators, NLO generally finds low-cost trees more consistently than LO or SA alone. Even from random trees, it can recover low-cost orders without a prescribed geometric rule. To investigate convergence, we allow larger windows and give the inner solver more scope to optimize each replacement. On some networks the resulting costs concentrate near the best values already found; on others the runs remain in distinct cost bands. We examine how the trees in those bands group the tensors. We also develop NestOpt, a single-core solver that builds the initial tree, selects a window size, and allocates the available search time. In matched-time comparisons on four networks, it generally reaches the target cost more often than the tested configurations of Cotengra HyperOptimizer~\cite{Gray21} and Google's Tensor Network Contraction Optimizer (TNCO)~\cite{google2025ergodicity}. Finally, we show how NLO can reoptimize a contraction tree after slicing to reduce the work per subtask in distributed exact contraction.

The remainder of this paper is organized as follows. We introduce tensor networks and contraction trees in Sec.~\ref{sect:statement}. Sec.~\ref{sect:existing} reviews existing methods for finding contraction trees, and Sec.~\ref{sect:new_method} presents nested local optimization. Sec.~\ref{sect:experiment} reports numerical comparisons with local optimization and simulated annealing. Sec.~\ref{sect:end-to-end} introduces NestOpt, a solver that combines tree construction and parameter selection with NLO. Finally, Sec.~\ref{sect:parallelization} examines the compatibility of the optimized trees with slicing.

\section{Tensor Networks and Their Contraction Trees}\label{sect:statement}

In this section, we introduce tensor networks and their contraction trees. See Ref.~\cite{evenbly2022practical} for a more comprehensive discussion.

\subsection{Tensor networks and benchmark structures}

A tensor is a multidimensional array of numbers: vectors and matrices are tensors with one and two indices, respectively. Tensor contraction means summing over shared indices, generalizing matrix multiplication; for instance, $(AB)_{ik}=\sum_j A_{ij}B_{jk}$ contracts the shared index $j$. A tensor network is a collection of tensors whose indices may be paired and summed over. It admits a graph representation, which uses a node for each tensor and a leg for each index of that tensor. Connecting two legs means that the corresponding indices are contracted, while dangling legs are allowed and become open indices of the resulting tensor.

\begin{figure}[h!]
	\centering
	\begin{tikzpicture}[
		scale=0.95,
		tensor/.style={circle,draw=black,fill=white,line width=0.5pt,inner sep=0pt,minimum size=4.6mm},
		boundary/.style={circle,draw=black,fill=white,line width=0.5pt,inner sep=0pt,minimum size=4.6mm},
		gate/.style={rectangle,draw=black,fill=white,line width=0.5pt,inner sep=0pt,minimum size=4.5mm},
		twogate/.style={rectangle,draw=black,fill=white,line width=0.5pt,inner sep=0pt,minimum width=4.8mm,minimum height=9.2mm},
		bond/.style={line width=0.5pt}
	]
		\begin{scope}[xshift=-3.55cm]
			\node[figure panel] at (-0.65,0.55) {(a)};
		\foreach \x in {0,1,2,3} {
			\foreach \y in {0,1,2,3} {
				\node[tensor] (p\x\y) at ({0.72*\x},{-0.72*\y}) {};
			}
		}
		\foreach \x/\xx in {0/1,1/2,2/3} {
			\foreach \y in {0,1,2,3} {
				\draw[bond] (p\x\y) -- (p\xx\y);
			}
		}
		\foreach \x in {0,1,2,3} {
			\foreach \y/\yy in {0/1,1/2,2/3} {
				\draw[bond] (p\x\y) -- (p\x\yy);
			}
		}
		\end{scope}
			\begin{scope}[xshift=0.25cm]
				\node[figure panel] at (-0.65,0.55) {(b)};
				\foreach \q in {0,1,2,3} {
					\draw[bond] (0,{-0.72*\q}) -- (5.0,{-0.72*\q});
				}
				\node[gate] at (0.85,0) {};
				\node[gate] at (0.85,-2.16) {};
				\node[twogate,minimum height=11.2mm] at (1.70,-0.36) {};
				\node[twogate,minimum height=11.2mm] at (2.55,-1.80) {};
				\node[twogate,minimum height=11.2mm] at (3.40,-1.08) {};
				\node[gate] at (4.25,-0.72) {};
				\node[gate] at (4.25,-1.44) {};
				\foreach \q in {0,1,2,3} {
					\node[boundary] at (0,{-0.72*\q}) {};
					\node[boundary] at (5.0,{-0.72*\q}) {};
				}
			\end{scope}
	\end{tikzpicture}
	\caption{Schematic tensor-network structures used in the benchmarks. (a) Square PEPS networks have tensors on a regular lattice connected by virtual bonds. (b) Quantum-circuit tensor networks follow qubit worldlines, with one- and two-qubit gate tensors inserted along the worldlines.}
	\label{fig:benchmark_tn}
\end{figure}
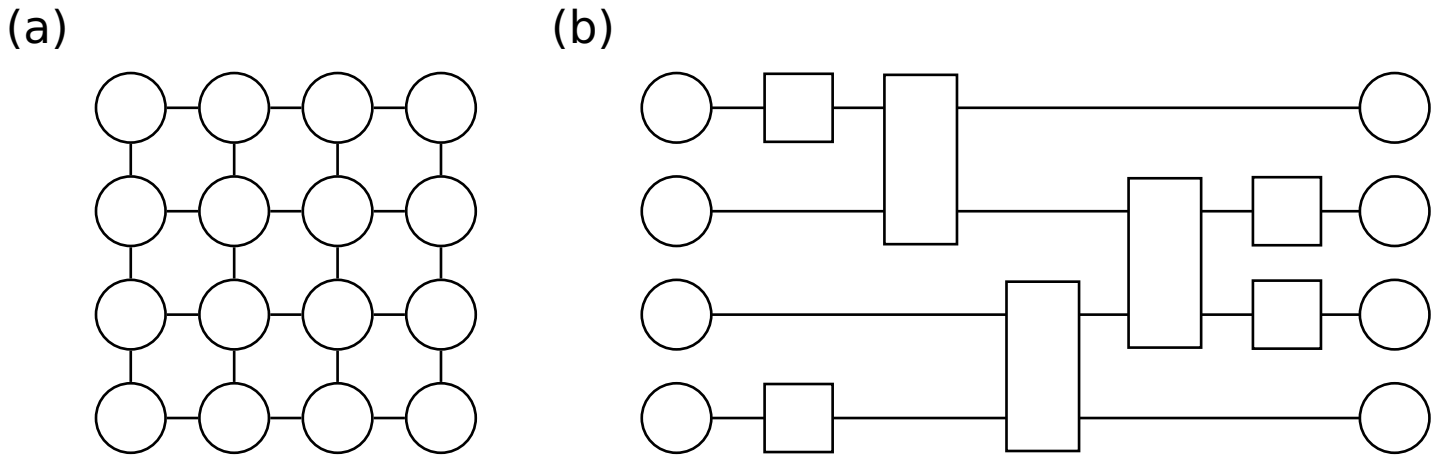

The tensor networks used in our benchmarks come from two common settings. Projected entangled-pair-state (PEPS) networks\cite{verstraete2004}, sketched in Fig.~\ref{fig:benchmark_tn}(a), are built on regular lattices: tensors sit on the sites, and neighboring sites are connected by virtual bonds. In this work, we use square and cubic PEPS-like lattices with open boundary conditions (OBC) and no physical legs. These are single-layer closed networks of the form arising from classical statistical-mechanics partition functions. For our reference sweep, we start at one corner and contract each successive lattice tensor into the accumulated tensor. We visit the sites in lexicographic order, traversing every row in the same direction and, on a cubic lattice, completing each layer before starting the next. The quantum-circuit benchmarks, sketched in Fig.~\ref{fig:benchmark_tn}(b), have a different structure. They are tensor networks obtained by mapping random quantum circuits to tensor networks; examples include circuits on the Sycamore-53\cite{arute2019} and Zuchongzhi-83\cite{gao2025} processor layouts. In the single-amplitude setting, fixing the input state and output bit string removes the boundary legs and leaves a closed tensor network to be contracted. Tensor legs connect gates along qubit worldlines, and two-qubit gates couple neighboring worldlines according to the processor connectivity. The resulting networks have a space-time structure set by the processor connectivity and the circuit depth, rather than a simple row-by-row lattice structure.

\subsection{Contraction trees and contraction cost}

\begin{figure}[tb!]
	\centering
	\begin{tikzpicture}[every node/.style={minimum size=7mm},tensor/.style={circle,draw,fill=white}]
    \begin{scope}[xshift=-3cm]
    \node[figure panel] at (-2,2.3)  {(a)};
    \draw  (-1,-1) -- (-1,1) -- (1,1) -- (1,-1) -- (-1,-1) -- (1,1);
    \draw  (-1,1) -- (1,-1);
    \draw  (-1,1) -- (-1.6,1.6);
    \draw  (1,-1) -- (1.6,-1.6);
    \node[tensor]  at (0,0)   {E};
    \node[tensor]  at (1,1)   {B};
    \node[tensor]  at (-1,1)   {A};
    \node[tensor]  at (1,-1)   {C};
    \node[tensor]  at (-1,-1)   {D};
    \node[figure index]  at (0,1.3) {a};
    \node[figure index]  at (0,-1.3) {d};
    \node[figure index]  at (-1.3,0) {b};
    \node[figure index]  at (1.3,0) {c};
    \node[figure index]  at (-0.3,0.7) {e};
    \node[figure index]  at (0.3,0.7) {f};
    \node[figure index]  at (-0.3,-0.7) {g};
    \node[figure index]  at (0.3,-0.7) {h};
    \node[figure index]  at (-1.7,1.7) {i};
    \node[figure index]  at (1.7,-1.7) {j};
    \end{scope}
    \begin{scope}[xshift=3cm, yshift = 1.4cm, scale = 1.5]
    \node[figure panel] at (-2,0.6)  {(b)};
    \node[tensor] (ROOT)  at (0,0)  {ABCDE};
    \node[tensor] (L)  at (-1,-1)  {ADE};
    \node[tensor] (R)  at (1,-1)  {BC};
    \node[tensor] (LL)  at (-1.5,-2)  {AD};
    \node[tensor] (LR)  at (-0.5,-2)  {E};
    \node[tensor] (RL)  at (0.5,-2)  {B};
    \node[tensor] (RR)  at (1.5,-2)  {C};
    \node[tensor] (LLL)  at (-2,-3)  {A};
    \node[tensor] (LLR)  at (-1,-3)  {D};
    \draw (ROOT) -- (L);
    \draw (ROOT) -- (R);
    \draw (L) -- (LL);
    \draw (L) -- (LR);
    \draw (R) -- (RL);
    \draw (R) -- (RR);
    \draw (LL) -- (LLL);
    \draw (LL) -- (LLR);
    \end{scope}
    \end{tikzpicture}
	\caption{(a) A tensor network of five tensors: $A_{iaeb}$, $B_{afc}$, $C_{jchd}$, $D_{bgd}$, and $E_{efgh}$. (b) An example contraction tree for this tensor network.}
	\label{fig:contract_tree}
\end{figure}
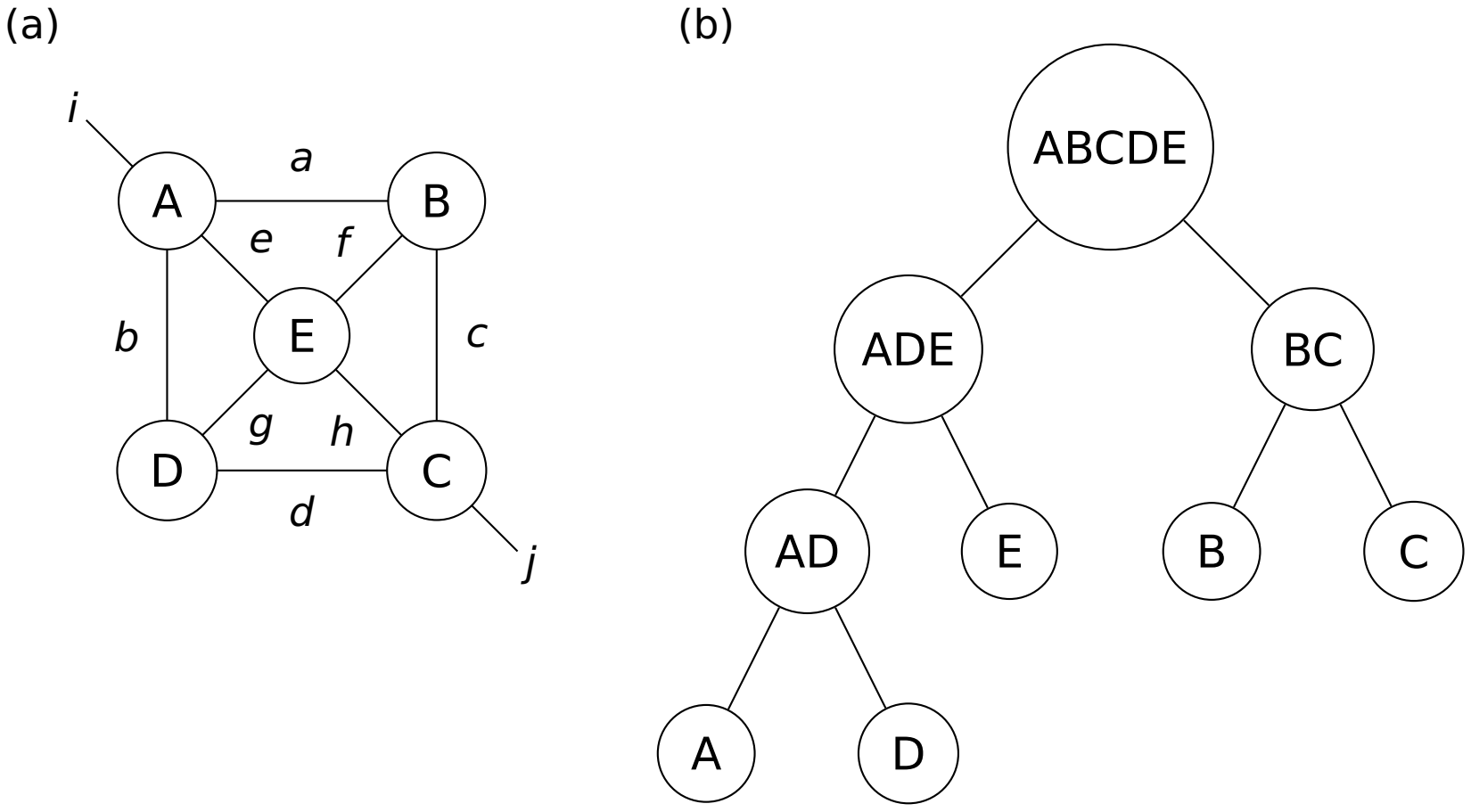

With the tensors and connected legs fixed, contracting a tensor network means forming the tensor product of all tensors and summing over all paired indices. For the example in Fig.~\ref{fig:contract_tree}(a), its contraction yields
\begin{equation}
	T_{ij} =\sum_{abcdefgh} A_{iaeb} B_{afc} C_{jchd} D_{bgd} E_{efgh}\,.
\end{equation}
The benchmark problems described above require such full contractions: partition functions for closed lattice networks and circuit amplitudes for quantum-circuit tensor networks. Similar contraction problems arise in several settings: classical lattice partition functions can be written as tensor-network contractions\cite{levin2007trg}, many-body tensor-network methods require contractions to evaluate norms, expectation values, and correlation functions\cite{Orus14}, and quantum-circuit amplitudes and observables can be represented as circuit tensor-network contractions\cite{boixo17,Pan21,Pan22}. In quantum many-body calculations, approximate contraction is often needed to reach large systems~\cite{verstraete2004,levin2007trg,pan2020mps,orus2009corner}, whereas quantum-circuit simulation often uses exact contraction to compute amplitudes or estimate physical quantities, including random-circuit and variational-circuit simulations~\cite{Pan21,huang2021efficient,villalonga2019qflex,lykov2021qtensor,zhang2023tensorcircuit}. In the following, we focus on the exact evaluation of a fixed finite tensor network, where the task is to compute the scalar or tensor defined by its full contraction.

A full contraction can be evaluated through many algebraically equivalent orders. In practice, it is usually organized as a sequence of binary contractions, each involving two tensors. For example, one may first contract $A$ and $D$ to obtain $AD$, then contract $AD$ with $E$ to obtain $ADE$, contract $B$ and $C$ to obtain $BC$, and finally contract $ADE$ with $BC$. This process is shown in Fig.~\ref{fig:contract_tree}(b).

Such a sequence of binary contractions can be encoded as a contraction tree: a full binary tree whose leaves correspond to the input tensors. Each internal node represents the tensor obtained by contracting all tensors in its descendant leaves, and the root represents the final contraction result.

In this paper, we measure the contraction cost of a tree by the total number of scalar multiplications $F=\sum_v f_v$, where $f_v$ is the number needed to contract the two child tensors at internal node $v$. When comparing LO, NLO, and SA, we restrict the search within each connected component to contractions between tensors that share a bond. If the network is disconnected, we contract each component separately before taking the outer product of the results (Sec.~\ref{sec:supp-outer-products} of the Supplemental Material).

A tree that requires fewer multiplications need not use less memory. For each tree selected by $F$, we report the size $S_{\max}$ of its largest contraction output, measured in elements~\cite{ogorman2019parameterization}. During execution, several tensors may need to remain in memory at once, and reordering their indices may require temporary copies. We therefore also report the minimum peak storage $P_{\min}$ for the tree's execution plan (Sec.~\ref{sect:experiment}).

\section{Existing Methods for Finding Contraction Trees}\label{sect:existing}

Even before imposing connectivity restrictions, $n$ labeled input tensors have $(2n-3)!!$ rooted binary contraction trees for $n\ge2$, counting a swap of the two children as the same tree. Exact solvers avoid enumerating them all by reusing solutions for subsets and pruning candidates above a cost bound~\cite{pfeifer14}. Their worst-case cost is still exponential; the sizes they can solve in practice depend on the network.

For larger tensor networks, practical methods developed in the literature have largely converged on a constructive phase followed by post-processing optimization: first build a scalable initial contraction tree, then rearrange that tree to further reduce the contraction cost.

\subsection{Contraction-tree generation}

Several families of algorithms are used to generate initial contraction trees for large tensor networks:
\begin{itemize}
\item \emph{Greedy methods}\cite{smith2018opteinsum,Gray21} build a contraction tree by repeatedly choosing a tensor pair according to a local score. A common choice, used in \texttt{opt\_einsum}, favors the largest reduction in the total size of the remaining tensors. Randomized variants perturb the selection to generate different trees; in this work, we use a randomized size-based Greedy builder following Cotengra.
\item \emph{Partition-based methods}\cite{kourtis2019,Gray21,huang2021efficient} recursively divide the tensor network into subgraphs and build a tree from the resulting hierarchy. They are commonly used with graph partitioners such as KaHyPar\cite{KaHyPar}, hMetis\cite{hMetis}, PaToH\cite{PaToH}, Zoltan\cite{Zotan}, and HYPE\cite{HYPE}, and can also reuse intermediate tensors during contraction\cite{kalachev21}. In this work, Cotengra with KaHyPar serves as the representative high-performance partition-based baseline.
\item \emph{Graph-elimination methods}\cite{Gogate04,boixo17,schutski20} use the dual graph representation and search for an elimination order, or equivalently a tree decomposition, of small treewidth.
\item \emph{Linear-order-based methods}\cite{ibrahim2022contraction,stoian2024linear} first arrange the tensors in a sequence and then use dynamic programming to find the lowest-cost parenthesization consistent with that sequence. For tree tensor networks, TensorIKKBZ provides optimal linear contraction orders without outer products, which LinDP further improves by optimizing the parenthesization. Spanning-tree heuristics extend this approach to networks with loops. Mukherjee and Akiyama~\cite{mukherjee2025congestion} use the graph Laplacian to order the tensors and choose the parenthesization of that order to minimize the size of the largest intermediate tensor rather than the total number of scalar multiplications.
\item \emph{Sphere-separator methods}\cite{wahl2023} exploit geometric locality in tensor networks embeddable in $d$-dimensional space and provide both cost bounds and practical construction algorithms.
\item \emph{Generative methods}\cite{meirom2022optimizing} directly sample contraction trees, for example using generative neural networks.
\end{itemize}
%\subsubsection{Naive algorithm}
%
%For some tensor network that has regular shape, we can build a contraction tree of good quality from naive ideas. In most practice, we first give a linear order on the tensors, then the whole tensor network is contracted along this order as follows
%\begin{enumerate}
%	\item Firstly we contract first two tensors
%	\item Then we contract the result with the 3rd tensor
%	\item Then we contract the result with the 4th tensor...
%\end{enumerate}
%
%For example, for a square PEPS of open boundary condition and identical bond dimension, we may construct a contraction tree based on the lexicographic ordering of the position of the tensors. 
%
%Take another example. If we want to perform a single amplitude calculation of a deep quantum circuit where the depth is far more than the number of qubits, we need to convert the quantum circuit into a tensor network whose tensors are the gates and contract this tensor network. The shape of this tensor network is quasi-1D. Therefore, we may construct a good contraction tree based on the implementing order of the gates.

For a starting tree that does not use a geometric contraction rule, we also use a Random builder. Within each connected component, we select one current tensor uniformly, select one of its neighbors uniformly, and merge the pair. We repeat until one tensor remains in each component, then combine the component outputs.

\subsection{Contraction-tree optimization}\label{sect:optimization}

A builder produces a complete contraction tree. The optimizers below start from that tree and change the order of its contractions.

\subsubsection{Local optimization}\label{sect:lo}

\begin{figure}[tb]
	\centering
	\begin{tikzpicture}[every node/.style={minimum size=2mm, inner sep=0.6mm},tensor/.style={circle,draw,fill = white}]
		\begin{scope}[scale=0.6]
	\begin{scope}
    \fill[gray!28, draw=gray!55]  (-4,-0.5) [rounded corners=10pt] -- (0,-0.5) [rounded corners=10pt] -- (0,-3.5) [rounded corners=10pt] -- (-4,-3.5) [rounded corners=10pt] -- cycle;
    \node[tensor] (ROOT)  at (0,0) {};
    \node[tensor] (L)  at (-2,-1) {};
    \node[tensor] (R)  at (2,-1) {};
    \node[tensor] (LL)  at (-3,-2) {};
    \node[tensor] (LR)  at (-1,-2) {};
    \node[tensor] (RL)  at (1,-2) {};
    \node[tensor] (RR)  at (3,-2) {};
    \node[tensor] (LLL)  at (-3.5,-3) {A};
    \node[tensor] (LLR)  at (-2.5,-3) {B};
    \node[tensor] (LRL)  at (-1.5,-3) {C};
    \node[tensor] (LRR)  at (-0.5,-3) {D};
    \node[tensor] (RLL)  at (0.5,-3) {};
    \node[tensor] (RLR)  at (1.5,-3) {};
    \node[tensor] (RRL)  at (2.5,-3) {};
    \node[tensor] (RRR)  at (3.5,-3) {};
    \node[tensor] (LLLL)  at (-3.75,-4) {};
    \node[tensor] (LLLR)  at (-3.25,-4) {};
    \node[tensor] (LLRL)  at (-2.75,-4) {};
    \node[tensor] (LLRR)  at (-2.25,-4) {};
    \node[tensor] (LRLL)  at (-1.75,-4) {};
    \node[tensor] (LRLR)  at (-1.25,-4) {};
    \node[tensor] (LRRL)  at (-0.75,-4) {};
    \node[tensor] (LRRR)  at (-0.25,-4) {};
    \node[tensor] (RLLL)  at (0.25,-4) {};
    \node[tensor] (RLLR)  at (0.75,-4) {};
    \node[tensor] (RLRL)  at (1.25,-4) {};
    \node[tensor] (RLRR)  at (1.75,-4) {};
    \node[tensor] (RRLL)  at (2.25,-4) {};
    \node[tensor] (RRLR)  at (2.75,-4) {};
    \node[tensor] (RRRL)  at (3.25,-4) {};
    \node[tensor] (RRRR)  at (3.75,-4) {};
    \draw (ROOT) -- (L);
    \draw (ROOT) -- (R);
    \draw (L) -- (LL);
    \draw (L) -- (LR);
    \draw (R) -- (RL);
    \draw (R) -- (RR);
    \draw (LL) -- (LLL);
    \draw (LL) -- (LLR);
    \draw (LR) -- (LRL);
    \draw (LR) -- (LRR);
    \draw (RL) -- (RLL);
    \draw (RL) -- (RLR);
    \draw (RR) -- (RRL);
    \draw (RR) -- (RRR);
    \draw (LLL) -- (LLLL);
    \draw (LLL) -- (LLLR);
    \draw (LLR) -- (LLRL);
    \draw (LLR) -- (LLRR);
    \draw (LRL) -- (LRLL);
    \draw (LRL) -- (LRLR);
    \draw (LRR) -- (LRRL);
    \draw (LRR) -- (LRRR);
    \draw (RLL) -- (RLLL);
    \draw (RLL) -- (RLLR);
    \draw (RLR) -- (RLRL);
    \draw (RLR) -- (RLRR);
    \draw (RRL) -- (RRLL);
    \draw (RRL) -- (RRLR);
    \draw (RRR) -- (RRRL);
    \draw (RRR) -- (RRRR);
    \end{scope}
    \begin{scope}[yshift=4cm, xshift=0cm]
    \node at (0,2.42) {original tensor network};
    \fill[gray!28, draw=gray!55, rounded corners=7pt] (-2.86,0.30) rectangle (-1.20,1.55);
    \fill[gray!28, draw=gray!55, rounded corners=7pt] (1.20,0.30) rectangle (2.86,1.55);
    \fill[gray!28, draw=gray!55, rounded corners=7pt] (-2.86,-1.55) rectangle (-1.20,-0.30);
    \fill[gray!28, draw=gray!55, rounded corners=7pt] (1.20,-1.55) rectangle (2.86,-0.30);
    \node at (-3.22,0.91) {A};
    \node at (3.22,0.91) {C};
    \node at (3.22,-0.91) {B};
    \node at (-3.22,-0.91) {D};
    \coordinate (OA1) at (-2.45,1.12);
    \coordinate (OA2) at (-1.62,0.70);
    \coordinate (OC1) at (1.62,0.70);
    \coordinate (OC2) at (2.45,1.12);
    \coordinate (OD1) at (-2.45,-1.12);
    \coordinate (OD2) at (-1.62,-0.70);
    \coordinate (OB1) at (1.62,-0.70);
    \coordinate (OB2) at (2.45,-1.12);
    \coordinate (O1) at (-0.72,1.42);
    \coordinate (O2) at (0,1.72);
    \coordinate (O3) at (0.72,1.42);
    \coordinate (O4) at (-0.48,0.48);
    \coordinate (O5) at (0.48,0.48);
    \coordinate (O6) at (-0.48,-0.48);
    \coordinate (O7) at (0.48,-0.48);
    \coordinate (O8) at (0,-1.72);
    \draw (OA1) -- (OA2);
    \draw (OC1) -- (OC2);
    \draw (OD1) -- (OD2);
    \draw (OB1) -- (OB2);
    \draw (O1) -- (O2) -- (O3) -- (O5) -- (O7) -- (O8) -- (O6) -- (O4) -- (O1);
    \draw (O4) -- (O5);
    \draw (O6) -- (O7);
    \draw (O4) -- (O6);
    \draw (O5) -- (O7);
    \draw (OA2) -- (O4);
    \draw (OC1) -- (O5);
    \draw (OD2) -- (O6);
    \draw (OB1) -- (O7);
    \draw (OA2) -- (OD2);
    \draw (OC1) -- (OB1);
    \draw (OA2) -- (OC1);
    \draw (OD2) -- (OB1);
    \draw (OD2) -- (OC1);
    \node[tensor] at (OA1) {};
    \node[tensor] at (OA2) {};
    \node[tensor] at (OC1) {};
    \node[tensor] at (OC2) {};
    \node[tensor] at (OD1) {};
    \node[tensor] at (OD2) {};
    \node[tensor] at (OB1) {};
    \node[tensor] at (OB2) {};
    \node[tensor] at (O1) {};
    \node[tensor] at (O2) {};
    \node[tensor] at (O3) {};
    \node[tensor] at (O4) {};
    \node[tensor] at (O5) {};
    \node[tensor] at (O6) {};
    \node[tensor] at (O7) {};
    \node[tensor] at (O8) {};
    \end{scope}
    \begin{scope}[yshift=4cm, xshift=11cm]
    \node at (0,2.42) {isolated regions};
    \fill[gray!28, draw=gray!55, rounded corners=7pt] (-2.86,0.30) rectangle (-1.20,1.55);
    \fill[gray!28, draw=gray!55, rounded corners=7pt] (1.20,0.30) rectangle (2.86,1.55);
    \fill[gray!28, draw=gray!55, rounded corners=7pt] (-2.86,-1.55) rectangle (-1.20,-0.30);
    \fill[gray!28, draw=gray!55, rounded corners=7pt] (1.20,-1.55) rectangle (2.86,-0.30);
    \node at (-3.22,0.91) {A};
    \node at (3.22,0.91) {C};
    \node at (3.22,-0.91) {B};
    \node at (-3.22,-0.91) {D};
    \coordinate (IA1) at (-2.45,1.12);
    \coordinate (IA2) at (-1.62,0.70);
    \coordinate (IC1) at (1.62,0.70);
    \coordinate (IC2) at (2.45,1.12);
    \coordinate (ID1) at (-2.45,-1.12);
    \coordinate (ID2) at (-1.62,-0.70);
    \coordinate (IB1) at (1.62,-0.70);
    \coordinate (IB2) at (2.45,-1.12);
    \draw (IA1) -- (IA2);
    \draw (IC1) -- (IC2);
    \draw (ID1) -- (ID2);
    \draw (IB1) -- (IB2);
    \draw (IA2) -- (ID2);
    \draw (IC1) -- (IB1);
    \draw (IA2) -- (IC1);
    \draw (ID2) -- (IB1);
    \draw (ID2) -- (IC1);
    \draw (IA2) -- (-1.14,1.08);
    \draw (IC1) -- (1.14,1.08);
    \draw (ID2) -- (-1.14,-1.08);
    \draw (IB1) -- (1.14,-1.08);
    \node[tensor] at (IA1) {};
    \node[tensor] at (IA2) {};
    \node[tensor] at (IC1) {};
    \node[tensor] at (IC2) {};
    \node[tensor] at (ID1) {};
    \node[tensor] at (ID2) {};
    \node[tensor] at (IB1) {};
    \node[tensor] at (IB2) {};
    \end{scope}
    \begin{scope}[yshift=-2cm, xshift=11cm]
    \draw  (-1,-1) -- (-1,1) -- (1,1) -- (1,-1) -- (-1,-1) -- (1,1);
    \draw (-1,1) -- (-1.8,1.8);
    \draw (1,1) -- (1.8,1.8);
    \draw (-1,-1) -- (-1.8,-1.8);
    \draw (1,-1) -- (1.8,-1.8);
    \node[tensor]  at (1,1)   {C};
    \node[tensor]  at (-1,1)   {A};
    \node[tensor]  at (1,-1)   {B};
    \node[tensor]  at (-1,-1)   {D};
    \end{scope}
	\begin{scope}[yshift=-6cm]
    \fill[gray!28, draw=gray!55]  (-4,-0.5) [rounded corners=10pt] -- (0,-0.5) [rounded corners=10pt] -- (0,-2.5) [rounded corners=10pt] -- (-1,-2.5) [rounded corners=10pt] -- (-1,-3.5) [rounded corners=10pt] -- (-2,-3.5) [rounded corners=10pt] -- (-2,-4.5) [rounded corners=10pt] -- (-4,-4.5) [rounded corners=10pt] -- cycle;
    \node[tensor] (ROOT)  at (0,0) {};
    \node[tensor] (L)  at (-2,-1) {};
    \node[tensor] (R)  at (2,-1) {};
    \node[tensor] (NEW1)  at (-2.5,-2) {};
    \node[tensor] (LL)  at (-3,-3) {};
    \node[tensor] (RL)  at (1,-2) {};
    \node[tensor] (RR)  at (3,-2) {};
    \node[tensor] (LLL)  at (-3.5,-4) {A};
    \node[tensor] (LLR)  at (-2.5,-4) {D};
    \node[tensor] (LRL)  at (-1.5,-3) {C};
    \node[tensor] (LRR)  at (-0.5,-2) {B};
    \node[tensor] (RLL)  at (0.5,-3) {};
    \node[tensor] (RLR)  at (1.5,-3) {};
    \node[tensor] (RRL)  at (2.5,-3) {};
    \node[tensor] (RRR)  at (3.5,-3) {};
    \node[tensor] (LLLL)  at (-3.75,-5) {};
    \node[tensor] (LLLR)  at (-3.25,-5) {};
    \node[tensor] (LLRL)  at (-2.75,-5) {};
    \node[tensor] (LLRR)  at (-2.25,-5) {};
    \node[tensor] (LRLL)  at (-1.75,-4) {};
    \node[tensor] (LRLR)  at (-1.25,-4) {};
    \node[tensor] (LRRL)  at (-0.75,-3) {};
    \node[tensor] (LRRR)  at (-0.25,-3) {};
    \node[tensor] (RLLL)  at (0.25,-4) {};
    \node[tensor] (RLLR)  at (0.75,-4) {};
    \node[tensor] (RLRL)  at (1.25,-4) {};
    \node[tensor] (RLRR)  at (1.75,-4) {};
    \node[tensor] (RRLL)  at (2.25,-4) {};
    \node[tensor] (RRLR)  at (2.75,-4) {};
    \node[tensor] (RRRL)  at (3.25,-4) {};
    \node[tensor] (RRRR)  at (3.75,-4) {};
    \draw (ROOT) -- (L);
    \draw (ROOT) -- (R);
    \draw (L) -- (NEW1);
    \draw (NEW1) -- (LL);
    \draw (NEW1) -- (LRL);
    \draw (L) -- (LRR);
    \draw (R) -- (RL);
    \draw (R) -- (RR);
    \draw (LL) -- (LLL);
    \draw (LL) -- (LLR);
    \draw (RL) -- (RLL);
    \draw (RL) -- (RLR);
    \draw (RR) -- (RRL);
    \draw (RR) -- (RRR);
    \draw (LLL) -- (LLLL);
    \draw (LLL) -- (LLLR);
    \draw (LLR) -- (LLRL);
    \draw (LLR) -- (LLRR);
    \draw (LRL) -- (LRLL);
    \draw (LRL) -- (LRLR);
    \draw (LRR) -- (LRRL);
    \draw (LRR) -- (LRRR);
    \draw (RLL) -- (RLLL);
    \draw (RLL) -- (RLLR);
    \draw (RLR) -- (RLRL);
    \draw (RLR) -- (RLRR);
    \draw (RRL) -- (RRLL);
    \draw (RRL) -- (RRLR);
    \draw (RRR) -- (RRRL);
    \draw (RRR) -- (RRRR);
    \end{scope}
	\begin{scope}[yshift=-5.5cm, xshift = 13cm]
    \node[tensor] (L)  at (-2,-1) {};
    \node[tensor] (NEW1)  at (-2.5,-2) {};
    \node[tensor] (LL)  at (-3,-3) {};
    \node[tensor] (LLL)  at (-3.5,-4) {A};
    \node[tensor] (LLR)  at (-2.4,-4) {D};
    \node[tensor] (LRL)  at (-1.5,-3) {C};
    \node[tensor] (LRR)  at (-0.6,-2) {B};
    \draw (L) -- (NEW1);
    \draw (NEW1) -- (LL);
    \draw (NEW1) -- (LRL);
    \draw (L) -- (LRR);
    \draw (LL) -- (LLL);
    \draw (LL) -- (LLR);
    \end{scope}
    
	\draw[->, dash pattern=on 1.2pt off 1.2pt,line width=0.6pt] (4,4) to (7,4);
	\draw[->, dash pattern=on 1.2pt off 1.2pt,line width=0.6pt] (0,0.6) to (0,1.8);
	\draw[->, dash pattern=on 1.2pt off 1.2pt,line width=0.6pt] (11,1.8) to (11,0.6);
    
	\node[anchor=south east] at (-0.45,-0.22) {(i) Select window};
	\draw[->,line width=0.6pt] (4,-2) to node[above,align=center] {(ii) Form auxiliary\\network} (9,-2);
	\draw[->,line width=0.6pt] (11,-4) to node[left,align=right] {(iii) Solve\\exactly} (11,-6);
	\draw[->,line width=0.6pt] (9,-8) to node[above] {(iv) Replace window} (4,-8);

    \end{scope}
    \end{tikzpicture}
	\caption{One iteration of local optimization $\mathrm{LO}(4)$. First, a connected window with four frontier nodes is chosen from the contraction tree. These frontier nodes define an auxiliary tensor network of four tensors, with edges inherited from the original tensor network. We then obtain a contraction tree for the auxiliary tensor network using an exact solver and replace the contraction tree inside the selected window by this tree.}
	\label{fig:local}
\end{figure}
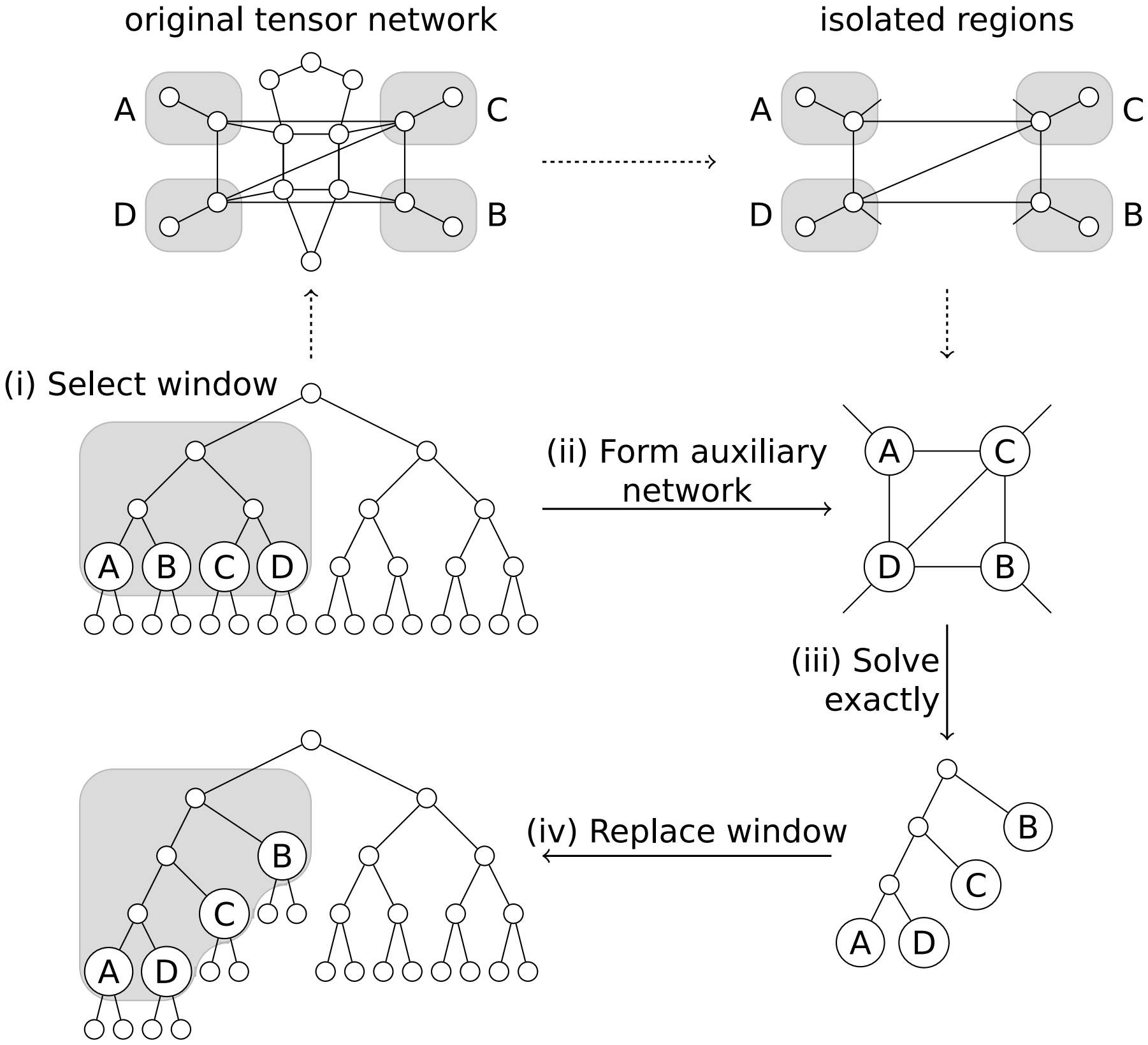

Local optimization, denoted by $\mathrm{LO}(N)$ for target window size $N$, improves a tree by repeating the following update~\cite{Alibaba,huang2021efficient}:
\begin{enumerate}
\item We randomly select a connected, rooted window with up to $N$ frontier nodes. These nodes are leaves of the window but may be internal nodes of the full tree.
\item We treat the output of each frontier subtree as one effective tensor. Its uncontracted indices and their dimensions define its legs in the auxiliary network; no numerical tensor entries are needed.
\item We use an exact subset solver~\cite{pfeifer14} to find a minimum-cost admissible contraction order for the auxiliary network.
\item We replace the contraction tree inside the selected window by the resulting tree.
\end{enumerate} 
An example of an iteration of $\mathrm{LO}(4)$ is shown in Fig.~\ref{fig:local}.
Cotengra~\cite{Gray21} also implements LO through \href{https://cotengra.readthedocs.io/en/stable/trees.html#subtree-reconfiguration}{subtree reconfiguration}, a form of local tree surgery that reoptimizes the contraction order within a selected subtree while leaving the rest of the tree unchanged.

The replacement changes only how the frontier tensors are contracted. It leaves both the subtrees below the frontier and the tensor produced at the window root unchanged. For repeated searches we also use a randomized version of the subset solver: it perturbs the scores of candidate splits, allowing LO to choose among trees of similar cost (Sec.~\ref{sec:supp-randomized-sampling} of the Supplemental Material). With this perturbation, the selected tree need not be the exact minimum of the unperturbed cost.

The target size $N$ controls how many branches can be rearranged together. If the window covers the whole tree, the unperturbed solver finds the minimum within the allowed class of contractions. A smaller window can miss an improvement that requires changes in several branches at once.

The bottleneck of $\mathrm{LO}(N)$ lies in step~(iii): the auxiliary tensor network of size $N$ must be solved exactly. The cost of this exact solver grows exponentially with $N$, and it is invoked repeatedly during the optimization. In practice, this restricts the feasible window size to about $N=16$. For large or complicated tensor networks, $\mathrm{LO}(16)$ may still be too local, because improving the contraction tree can require reorganizing structures larger than the available exact window.

\begin{figure}[tb]
	\centering
	\includegraphics[width=\linewidth]{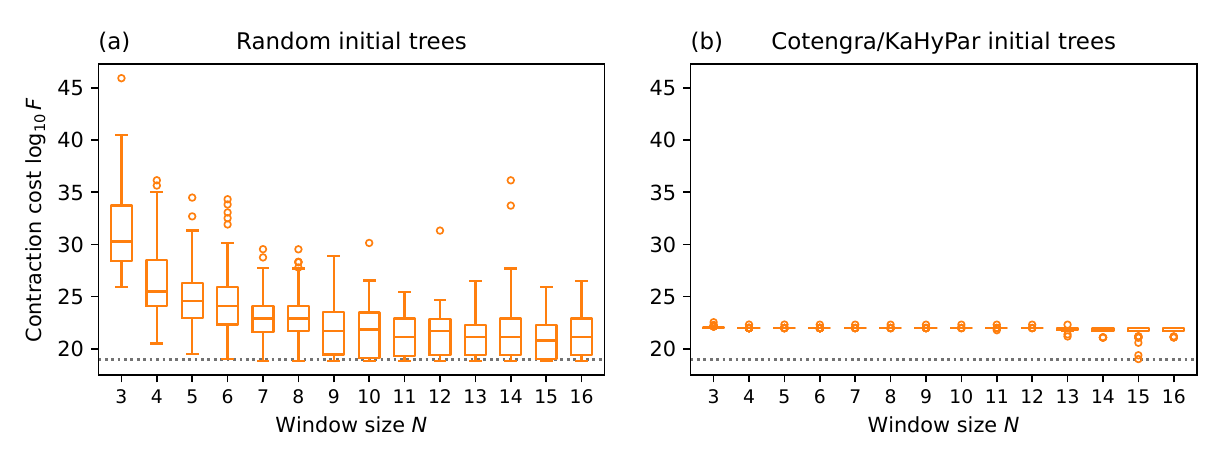}
	\caption{Effect of the LO window size $N$ on a $24\times24$ square PEPS with bond dimension $\chi=4$. Each panel uses the same 96 initial trees at every $N$: (a) random and (b) Cotengra/KaHyPar. For each tree we plot the lowest cost reached in 600 seconds of LO, measured as $\log_{10}F$, where $F$ is the total number of scalar multiplications. Boxes span the middle 50\% of the runs, with a line at the median. The gray dotted line marks the PEPS sweep-order cost.}
	\label{fig:lo-size-sweep}
\end{figure}

We examine this limitation by varying the LO window size on a $24\times24$ square PEPS. For random initial trees, increasing the window size generally lowers the contraction cost (Fig.~\ref{fig:lo-size-sweep}(a)). Even at $N=16$, the costs still vary considerably across runs. With Cotengra/KaHyPar initial trees, the distributions are much narrower (Fig.~\ref{fig:lo-size-sweep}(b)). Their medians stay near $\log_{10}F=21.98$ through $N=13$ and reach $21.70$ at $N=16$. Nevertheless, at every tested $N\geq4$, the best random-start tree costs less than the best tree obtained from a Cotengra/KaHyPar start. These results motivate testing updates that can reorganize a larger part of the tree without requiring an exact solution at every update.

\subsubsection{Simulated annealing}\label{sect:sa}

Simulated annealing (SA)\cite{kirkpatrick1983} searches by repeatedly proposing a small random change to a current solution and deciding whether to accept it. For contraction-tree optimization, the current solution is a tree, and a proposed change gives a candidate tree. An accepted candidate becomes the current tree for the next step; otherwise, the current tree is retained. SA can accept a higher-cost candidate, allowing the search to leave local minima. This approach has been used to optimize contraction trees in quantum-circuit simulations\cite{google2025ergodicity}.

\begin{figure}[tb]
    \centering
    \includegraphics[width=\textwidth]{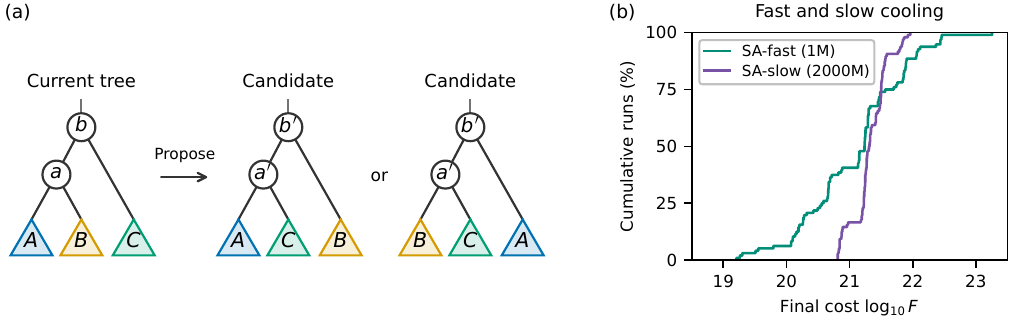}
    \caption{(a) An SA rotation proposes one of two alternative orders for contracting subtrees $A$, $B$, and $C$. Nodes $a,b$ are the two contractions before the rotation and $a',b'$ are their replacements. (b) Cumulative distributions of the current contraction cost at the end of fast or slow cooling on a $24\times24$ square PEPS of bond dimension 4. Both schedules use the same 96 warmup trees and end at $T=0.05$, without a final-temperature hold.}
    \label{fig:sa-update-cooling}
\end{figure}

To propose a move, we choose an edge joining two internal nodes of the current tree uniformly at random. The lower node contracts subtrees $A$ and $B$, and its parent contracts their result with a third subtree $C$. Together they form a window of size three. Its three configurations differ only in which pair is contracted first (see Fig.~\ref{fig:sa-update-cooling}(a)). Instead of solving this window exactly as in $\mathrm{LO}(3)$, we propose one of the two alternatives to the current configuration with equal probability. The probability of accepting it depends on the current temperature and on the change in the combined cost of the two contractions in the window. We repeat this update at a fixed high temperature during warmup, then lower the temperature by a fixed fraction after each attempt and may continue updating the tree at the final temperature (see Sec.~\ref{sec:supp-sa} of the Supplemental Material for the acceptance rule and cooling schedules).

The number of attempts allocated to cooling determines how much the tree can evolve while passing through intermediate temperatures. We compare two schedules, \emph{SA-fast} and \emph{SA-slow}, on a $24\times24$ square PEPS with bond dimension 4. Starting from 96 random trees, we first perform $300\times10^6$ warmup rotations per tree at $T=1$. From each warmup tree, we cool to $T=0.05$ in $10^6$ attempts for SA-fast or $2\times10^9$ for SA-slow. Slow cooling gives a narrower final-cost distribution, but 22 of the 96 runs reach $\log_{10}F<20.5$ with fast cooling and none do so with slow cooling (Fig.~\ref{fig:sa-update-cooling}(b)). In Sec.~\ref{sec:supp-sa-relaxation} of the Supplemental Material, we investigate the mechanism behind this contrast by tracking the same warmup trees after an abrupt temperature drop from $T=1$ to $T=0.5$; costs then fall within $10^4$--$10^5$ attempts but the distribution narrows over roughly $10^8$ attempts.

As Fig.~\ref{fig:sa-update-cooling}(b) shows, neither schedule consistently reaches the lowest costs in this example. We attribute this difficulty in part to the three-subtree window used by both schemes. Reordering contractions across several branches requires a sequence of rotations, and even a sequence leading to a cheaper tree may pass through higher-cost trees. As the temperature falls, these uphill moves become less likely to be accepted, limiting the range of tree structures the ensemble can explore.

LO and SA thus face a common limit on how much of the tree they can change in one update. With LO, larger windows generally give cheaper trees from random starts (Fig.~\ref{fig:lo-size-sweep}(a)), but the cost of solving a window exactly grows exponentially with its size. SA avoids this exact search, but a rearrangement spanning several branches requires a sequence of three-subtree rotations, each accepted or rejected on its own. Can we instead test the entire rearrangement in a single update, even when the window is too large to solve exactly?

\section{Nested Local Optimization for Contraction Trees}\label{sect:new_method}
To improve a contraction tree, the auxiliary network inside a selected window need not be solved exactly. Instead, an inner-window builder and optimizer can be used to obtain a sufficiently good contraction tree to replace the original tree within the selected window and thereby improve the full contraction tree. Following this idea, we propose nested local optimization $\mathrm{NLO}(N,M)$, where $N$ is the target outer window size and $M$ denotes the inner solving method. The method is described below.

\subsection{Optimization strategy}\label{sect:nlo-window}

We start from a contraction tree of the given tensor network, generated by a chosen builder. Before applying NLO, we may evolve this tree with high-temperature SA and use its terminal state as the starting tree. As suggested by the rapid refinement observed in Sec.~\ref{sect:sa}, this preparation may reduce the subsequent NLO optimization time.

NLO then repeatedly updates the current tree, reconstructing one selected region at a time while keeping the rest fixed. An outer update begins with a randomly selected internal node, which serves as the window root. We place this root in a frontier set, then repeatedly choose an expandable node from the set uniformly at random and replace it by its two children. Expansion stops when the frontier contains $N$ nodes or no frontier node can be expanded. The region between the root and the final frontier is the selected window (Secs.~\ref{sec:supp-window-selection} and~\ref{sec:supp-window-expansion} of the Supplemental Material).

Each frontier node is itself the root of a subtree. We keep these subtrees fixed and treat their contracted outputs as effective tensors. These tensors form an auxiliary tensor network, with bonds inherited from the original network and open legs connecting it to the rest of the contraction. Contracting this auxiliary network produces the tensor at the window root. Its contraction order can be changed without altering the contractions below the frontier or above the root.

We apply the inner solving method $M$ to this auxiliary network to obtain a candidate contraction tree. Once the inner solve is complete, we compare the candidate with the original window tree using the randomized acceptance rule defined in Sec.~\ref{sec:supp-nlo-acceptance} of the Supplemental Material. If accepted, the candidate replaces the original window tree. Otherwise, the original tree is retained, and $M$ may be applied again to the same auxiliary network to obtain another candidate. The outer update ends at the first acceptance or after $r$ candidate trials.

\begin{figure}[tb]
	\centering
	\begin{tikzpicture}[every node/.style={minimum size=2mm, inner sep=0.6mm},tensor/.style={circle,draw,fill = white}]
		\begin{scope}[scale=0.6]
	\begin{scope}
    \fill[gray!28, draw=gray!55]  (-4,-0.5) [rounded corners=10pt] -- (0,-0.5) [rounded corners=10pt] -- (0,-4.5) [rounded corners=10pt] -- (-4,-4.5) [rounded corners=10pt] -- cycle;
    \node[tensor] (ROOT)  at (0,0) {};
    \node[tensor] (L)  at (-2,-1) {};
    \node[tensor] (R)  at (2,-1) {};
    \node[tensor] (LL)  at (-3,-2) {};
    \node[tensor] (LR)  at (-1,-2) {};
    \node[tensor] (RL)  at (1,-2) {};
    \node[tensor] (RR)  at (3,-2) {};
    \node[tensor] (LLL)  at (-3.5,-3) {};
    \node[tensor] (LLR)  at (-2.5,-3) {};
    \node[tensor] (LRL)  at (-1.5,-3) {};
    \node[tensor] (LRR)  at (-0.5,-3) {};
    \node[tensor] (RLL)  at (0.5,-3) {};
    \node[tensor] (RLR)  at (1.5,-3) {};
    \node[tensor] (RRL)  at (2.5,-3) {};
    \node[tensor] (RRR)  at (3.5,-3) {};
    \node (LLLL)  at (-3.75,-4) {};
    \node (LLLR)  at (-3.25,-4) {};
    \node (LLRL)  at (-2.75,-4) {};
    \node (LLRR)  at (-2.25,-4) {};
    \node (LRLL)  at (-1.75,-4) {};
    \node (LRLR)  at (-1.25,-4) {};
    \node (LRRL)  at (-0.75,-4) {};
    \node (LRRR)  at (-0.25,-4) {};
    \node at (-3.5,-4) {\textellipsis};
    \node at (-2.5,-4) {\textellipsis};
    \node at (-1.5,-4) {\textellipsis};
    \node at (-0.5,-4) {\textellipsis};
    \node at (-3.5,-5) {\textellipsis};
    \node at (-2.5,-5) {\textellipsis};
    \node at (-1.5,-5) {\textellipsis};
    \node at (-0.5,-5) {\textellipsis};
    \node[tensor] (RLLL)  at (0.25,-4) {};
    \node[tensor] (RLLR)  at (0.75,-4) {};
    \node[tensor] (RLRL)  at (1.25,-4) {};
    \node[tensor] (RLRR)  at (1.75,-4) {};
    \node[tensor] (RRLL)  at (2.25,-4) {};
    \node[tensor] (RRLR)  at (2.75,-4) {};
    \node[tensor] (RRRL)  at (3.25,-4) {};
    \node[tensor] (RRRR)  at (3.75,-4) {};
    \draw (ROOT) -- (L);
    \draw (ROOT) -- (R);
    \draw (L) -- (LL);
    \draw (L) -- (LR);
    \draw (R) -- (RL);
    \draw (R) -- (RR);
    \draw (LL) -- (LLL);
    \draw (LL) -- (LLR);
    \draw (LR) -- (LRL);
    \draw (LR) -- (LRR);
    \draw (RL) -- (RLL);
    \draw (RL) -- (RLR);
    \draw (RR) -- (RRL);
    \draw (RR) -- (RRR);
    \draw (LLL) -- (LLLL);
    \draw (LLL) -- (LLLR);
    \draw (LLR) -- (LLRL);
    \draw (LLR) -- (LLRR);
    \draw (LRL) -- (LRLL);
    \draw (LRL) -- (LRLR);
    \draw (LRR) -- (LRRL);
    \draw (LRR) -- (LRRR);
    \draw (RLL) -- (RLLL);
    \draw (RLL) -- (RLLR);
    \draw (RLR) -- (RLRL);
    \draw (RLR) -- (RLRR);
    \draw (RRL) -- (RRLL);
    \draw (RRL) -- (RRLR);
    \draw (RRR) -- (RRRL);
    \draw (RRR) -- (RRRR);
    \end{scope}
    \begin{scope}[yshift=-2cm, xshift=11cm]
    \draw  (-1,-1) -- (-1,1) -- (1,1) -- (1,-1) -- (-1,-1) -- (1,1);
    \draw  (-1,-1) -- (-1,-1.5) ;
    \draw  (1,-1) -- (1,-1.5) ;
    \draw  (1,-1) -- (1.5,-1) ;
    \draw  (1,1) -- (1.5,1) ;
    \node[tensor] at (1,1) {};
    \node[tensor] at (-1,1) {};
    \node[tensor] at (1,-1) {};
    \node[tensor] at (-1,-1) {};
    \node at (-1,-2) {\textellipsis};
    \node at (1,-2) {\textellipsis};
    \node at (2.4,-1) {\textellipsis};
    \node at (2.4,1) {\textellipsis};
    \end{scope}
	\begin{scope}[yshift=-8cm]
    \fill[gray!28, draw=gray!55]  (-4,-0.5) [rounded corners=10pt] -- (0,-0.5) [rounded corners=10pt] -- (0,-3.5) [rounded corners=10pt] -- (-1,-3.5) [rounded corners=10pt] -- (-1,-4.5) [rounded corners=10pt] -- (-2,-4.5) [rounded corners=10pt] -- (-2,-5.5) [rounded corners=10pt] -- (-4,-5.5) [rounded corners=10pt] -- cycle;
    \node[tensor] (ROOT)  at (0,0) {};
    \node[tensor] (L)  at (-2,-1) {};
    \node[tensor] (R)  at (2,-1) {};
    \node[tensor] (NEW1)  at (-2.5,-2) {};
    \node[tensor] (LL)  at (-3,-3) {};
    \node[tensor] (RL)  at (1,-2) {};
    \node[tensor] (RR)  at (3,-2) {};
    \node[tensor] (LLL)  at (-3.5,-4) {};
    \node[tensor] (LLR)  at (-2.5,-4) {};
    \node[tensor] (LRL)  at (-1.5,-3) {};
    \node[tensor] (LRR)  at (-0.5,-2) {};
    \node[tensor] (RLL)  at (0.5,-3) {};
    \node[tensor] (RLR)  at (1.5,-3) {};
    \node[tensor] (RRL)  at (2.5,-3) {};
    \node[tensor] (RRR)  at (3.5,-3) {};
    \node (LLLL)  at (-3.75,-5) {};
    \node (LLLR)  at (-3.25,-5) {};
    \node (LLRL)  at (-2.75,-5) {};
    \node (LLRR)  at (-2.25,-5) {};
    \node (LRLL)  at (-1.75,-4) {};
    \node (LRLR)  at (-1.25,-4) {};
    \node (LRRL)  at (-0.75,-3) {};
    \node (LRRR)  at (-0.25,-3) {};
    \node at (-3.5,-5) {\textellipsis};
    \node at (-2.5,-5) {\textellipsis};
    \node at (-1.5,-4) {\textellipsis};
    \node at (-0.5,-3) {\textellipsis};
    \node at (-3.5,-6) {\textellipsis};
    \node at (-2.5,-6) {\textellipsis};
    \node at (-1.5,-5) {\textellipsis};
    \node at (-0.5,-4) {\textellipsis};
    \node[tensor] (RLLL)  at (0.25,-4) {};
    \node[tensor] (RLLR)  at (0.75,-4) {};
    \node[tensor] (RLRL)  at (1.25,-4) {};
    \node[tensor] (RLRR)  at (1.75,-4) {};
    \node[tensor] (RRLL)  at (2.25,-4) {};
    \node[tensor] (RRLR)  at (2.75,-4) {};
    \node[tensor] (RRRL)  at (3.25,-4) {};
    \node[tensor] (RRRR)  at (3.75,-4) {};
    \draw (ROOT) -- (L);
    \draw (ROOT) -- (R);
    \draw (L) -- (NEW1);
    \draw (NEW1) -- (LL);
    \draw (NEW1) -- (LRL);
    \draw (L) -- (LRR);
    \draw (R) -- (RL);
    \draw (R) -- (RR);
    \draw (LL) -- (LLL);
    \draw (LL) -- (LLR);
    \draw (RL) -- (RLL);
    \draw (RL) -- (RLR);
    \draw (RR) -- (RRL);
    \draw (RR) -- (RRR);
    \draw (LLL) -- (LLLL);
    \draw (LLL) -- (LLLR);
    \draw (LLR) -- (LLRL);
    \draw (LLR) -- (LLRR);
    \draw (LRL) -- (LRLL);
    \draw (LRL) -- (LRLR);
    \draw (LRR) -- (LRRL);
    \draw (LRR) -- (LRRR);
    \draw (RLL) -- (RLLL);
    \draw (RLL) -- (RLLR);
    \draw (RLR) -- (RLRL);
    \draw (RLR) -- (RLRR);
    \draw (RRL) -- (RRLL);
    \draw (RRL) -- (RRLR);
    \draw (RRR) -- (RRRL);
    \draw (RRR) -- (RRRR);
    \end{scope}
	\begin{scope}[yshift=-7.5cm, xshift = 13cm]
    \node[tensor] (L)  at (-2,-1) {};
    \node[tensor] (NEW1)  at (-2.5,-2) {};
    \node[tensor] (LL)  at (-3,-3) {};
    \node[tensor] (LLL)  at (-3.5,-4) {};
    \node[tensor] (LLR)  at (-2.5,-4) {};
    \node[tensor] (LRL)  at (-1.5,-3) {};
    \node[tensor] (LRR)  at (-0.5,-2) {};
    \node (LLLL)  at (-3.75,-5) {};
    \node (LLLR)  at (-3.25,-5) {};
    \node (LLRL)  at (-2.75,-5) {};
    \node (LLRR)  at (-2.25,-5) {};
    \node (LRLL)  at (-1.75,-4) {};
    \node (LRLR)  at (-1.25,-4) {};
    \node (LRRL)  at (-0.75,-3) {};
    \node (LRRR)  at (-0.25,-3) {};
    \node at (-3.5,-5) {\textellipsis};
    \node at (-2.5,-5) {\textellipsis};
    \node at (-1.5,-4) {\textellipsis};
    \node at (-0.5,-3) {\textellipsis};
    \draw (L) -- (NEW1);
    \draw (NEW1) -- (LL);
    \draw (NEW1) -- (LRL);
    \draw (L) -- (LRR);
    \draw (LL) -- (LLL);
    \draw (LL) -- (LLR);
    \draw (LLL) -- (LLLL);
    \draw (LLL) -- (LLLR);
    \draw (LLR) -- (LLRL);
    \draw (LLR) -- (LLRR);
    \draw (LRL) -- (LRLL);
    \draw (LRL) -- (LRLR);
    \draw (LRR) -- (LRRL);
    \draw (LRR) -- (LRRR);
    \end{scope}
    \draw[rounded corners=2pt] (4.1,-4.4) rectangle (13.5,-13.5);
    \node at (9,-14) {repeat for at most $\nestfigvar{r}$ times};

	\draw[->,line width=0.6pt] (4.5,-2.5) to node[above]{get tensor network} node[below]{of size $\nestfigvar{N}$} (9,-2.5);
	\draw[->,line width=0.6pt] (11,-4.8) to node[left, align=right, xshift=-1.5mm] {generate a candidate\\ contraction tree\\ using inner solving\\ method $\nestfigvar{M}$} (11,-7.5);
	\draw[->,line width=0.6pt] (9,-10) to[edge label = replace or not] (4.5,-10);

    \end{scope}
    \end{tikzpicture}
	\caption{One window update of $\mathrm{NLO}(N,M)$, where $N$ is the target outer window size and $M$ is the inner solving method. The frontier nodes of a randomly selected rooted window define an auxiliary tensor network whose bonds are inherited from the original network. The inner solving method $M$ produces a candidate contraction tree for this network. The candidate replaces the selected window if it passes the randomized acceptance test; otherwise, another candidate may be tried for the same window, up to $r$ trials.}
	\label{fig:rec}
\end{figure}
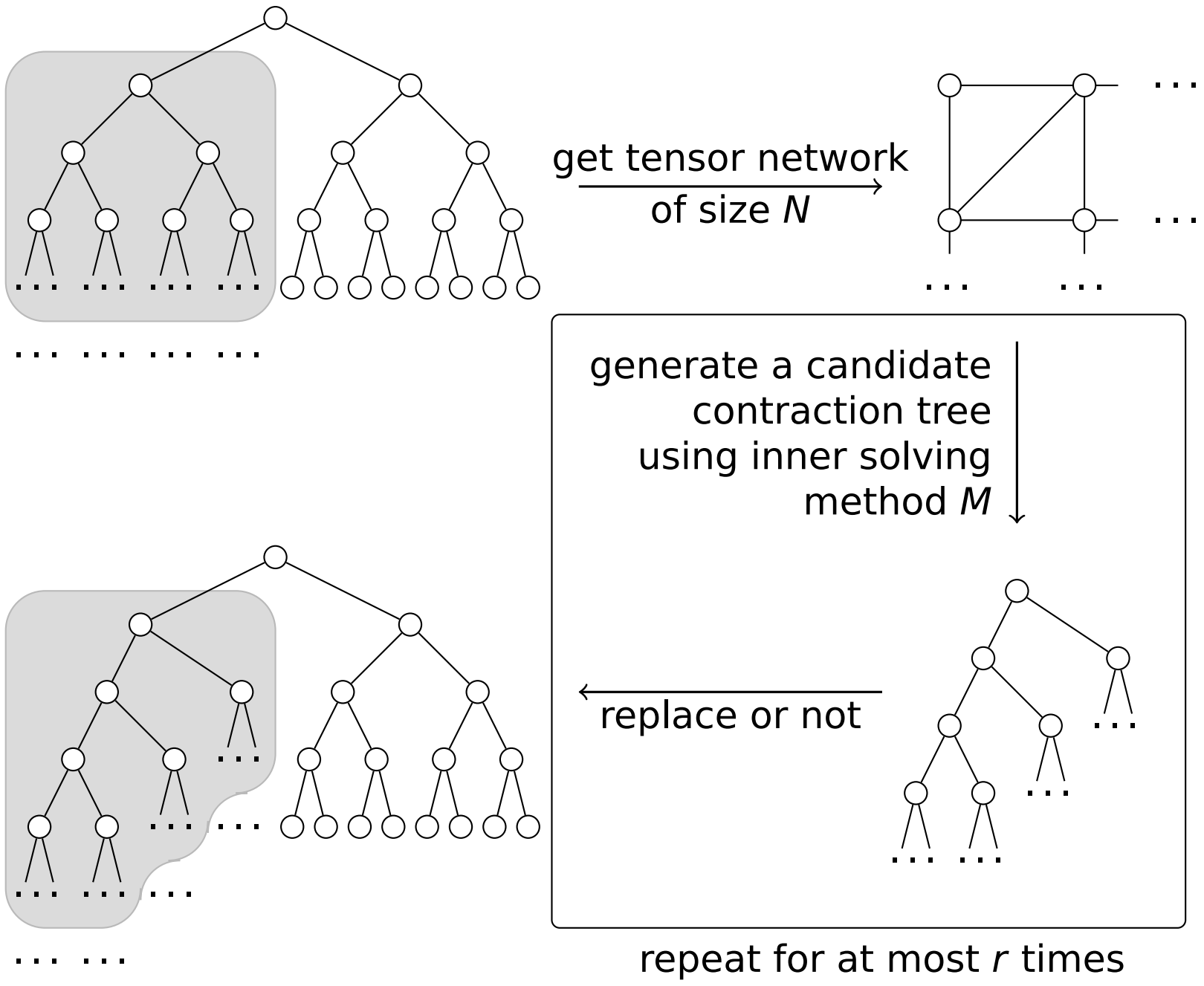

The next outer update selects a new window from the current full tree and repeats the same procedure. Fig.~\ref{fig:rec} illustrates one outer update, and Algorithm~\ref{alg:rec} summarizes its steps.

\begin{algorithm}[bp]
    \caption{One $\mathrm{NLO}(N,M)$ window update}
    \label{alg:rec}
    \KwInput{A contraction tree $T$, target window size $N$, inner solving method $M$, and trial limit $r$}
    \KwOutput{An updated contraction tree $T$}
    Select a rooted window with target size $N$ by random root selection and expansion\;
    Form the auxiliary tensor network from its frontier tensors\;
    \For{$i=1,\ldots,r$}{
        Apply inner solving method $M$ to obtain a candidate tree for the auxiliary network\;
        \If{the candidate passes the randomized outer acceptance test}{
            Replace the contraction tree inside the window by this candidate and stop\;
        }
        Discard the candidate and retain the original window\;
    }
\end{algorithm}

Reconstructing larger regions in this way can move beyond local minima associated with a small update window, improving both the best trees found and the distribution over repeated runs. Because the auxiliary network is rebuilt from its connectivity and bond dimensions, no geometry-specific contraction order is required. With Random initialization of the full tree as well, both the initial construction and the subsequent updates are structure-agnostic. Increasing the outer window size while checking the strength of the inner solving method also gives a way to inspect convergence. Stabilization under these changes provides numerical evidence that the search has approached a stable low-cost region.

\subsection{Inner optimization}\label{sect:inner-optimization}

\subsubsection{Candidate construction and optimization}\label{sect:inner-modules}\label{sect:sa-combination}

Every candidate requires a new tree to be built and optimized, so the speed of both operations determines how many large-window updates can be attempted. We first construct a candidate tree for the auxiliary network using the random builder, which is inexpensive and does not impose a problem-specific contraction order.

We may run SA on the newly built tree. With or without this step, we refine the candidate with $\mathrm{LO}(m)$. Increasing $m$ makes the inner search less local, but also makes each exact update more expensive. An unperturbed LO update covering the entire auxiliary network would solve that outer window exactly. At smaller $m$, repeated updates can still yield a good approximate solution while remaining much cheaper. The useful regime is therefore $m\ll N$, with enough inner updates to obtain good candidates. The inner LO uses small random perturbations when comparing nearly degenerate partial trees, as described in Sec.~\ref{sec:supp-randomized-sampling} of the Supplemental Material.

These modules together form the inner solving method $M$. With the random builder understood, we write $\mathrm{NLO}(N,m)$ for LO-only refinement and $\mathrm{NLO}(N,\mathrm{SA}{+}m)$ for SA followed by LO. The SA stage may include cooling. Here lowercase $m$ denotes the inner LO window size, whereas $M$ denotes the complete inner solving method. For example, $\mathrm{NLO}(100,6)$ uses a random builder followed by $\mathrm{LO}(6)$ inside an outer window of target size 100; $\mathrm{NLO}(100,\mathrm{SA}{+}6)$ inserts SA between the builder and $\mathrm{LO}(6)$. NLO itself can also serve as the inner solver.

\subsubsection{Window benchmark}\label{sect:window-benchmark}\label{sect:inner-benchmark-results}

For a given outer window size $N$, we need to choose the inner LO window size $m$ and decide how many SA attempts to spend on warmup and cooling before LO. We test these choices on 100 windows of size $N=100$, drawn at random from one slow-cooled tree for the $24\times24$ square PEPS in Fig.~\ref{fig:sa-update-cooling}(b) ($\log_{10}F=20.9763$). For each window we build 96 random candidate trees. From each candidate, we vary the lengths of warmup at $T=1$ and cooling to $T=0.05$ independently from zero to two million attempts, then test each LO size on the same prepared tree. Let $F$ be the original full-tree cost and $F'$ the cost with only the selected window replaced. We measure the fraction of strict improvements $p_{\rm imp}$ and the mean gain $G$ over all trials by
\begin{equation}
    \Delta=\log_{10}(F'/F), \qquad
    p_{\rm imp}=\Pr(\Delta<0), \qquad
    G=\langle\max(-\Delta,0)\rangle .
    \label{eq:nlo-window-delta}
    \label{eq:nlo-window-global-delta}
\end{equation}
A candidate that does not improve the original window contributes zero to $G$. Thus $G$ measures the gain per attempted replacement, not just among the successful ones.

\begin{figure}[tb]
    \centering
    \includegraphics[width=\textwidth]{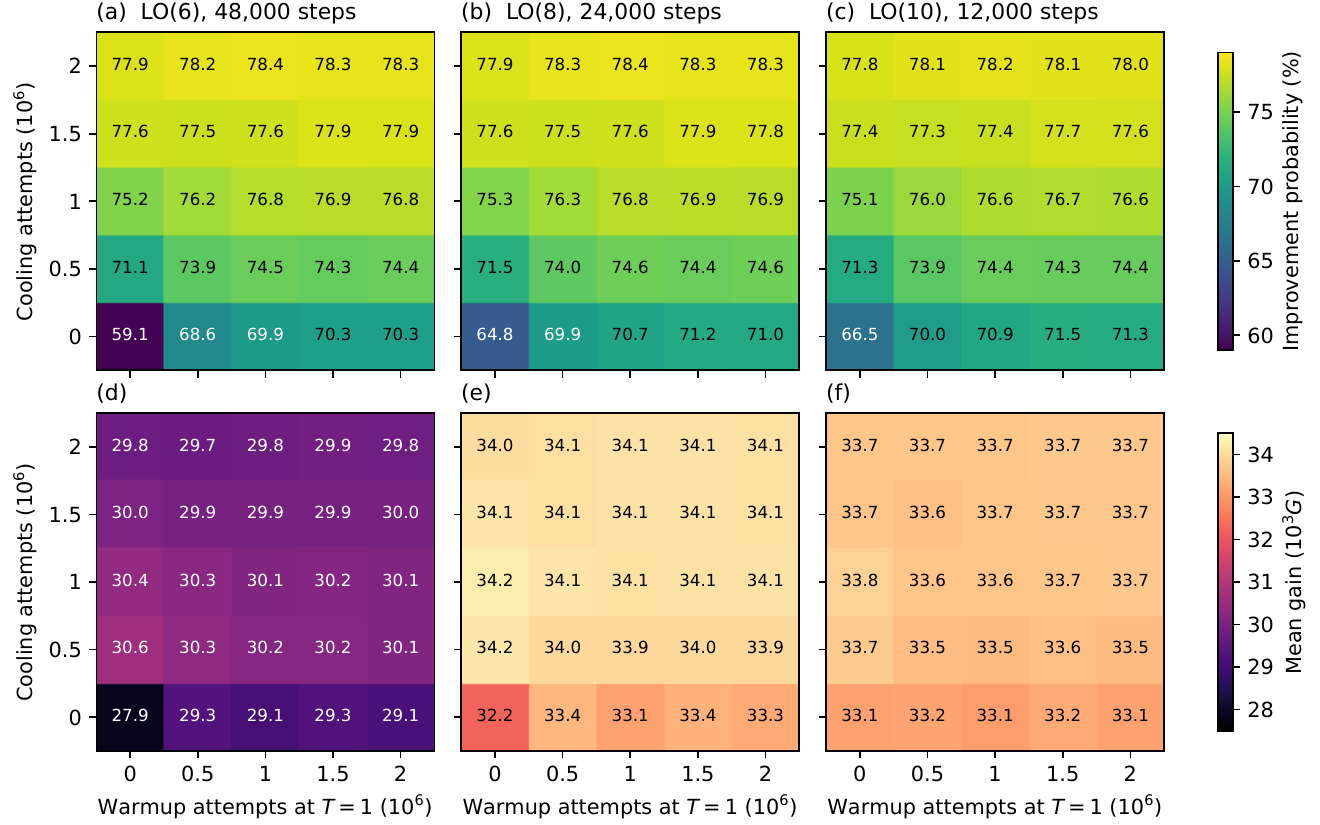}
    \caption{SA preparation followed by LO on square-PEPS windows. Each cell reports the improvement probability $p_{\rm imp}$ in percent (top) or the mean gain $10^3G$ (bottom) over the same 100 windows and 96 seeds per window. The horizontal and vertical axes give the numbers of warmup and cooling attempts in millions; the lower-left cell in each panel is direct LO. From left to right, we use 48,000 updates of $\mathrm{LO}(6)$, 24,000 of $\mathrm{LO}(8)$, and 12,000 of $\mathrm{LO}(10)$.}
    \label{fig:inner-window-benchmark}
\end{figure}

Even without SA, $\mathrm{LO}(6)$ finds a cheaper replacement in $59.1\%$ of trials on these windows (Fig.~\ref{fig:inner-window-benchmark}). Enlarging the LO window to $m=8$ raises this fraction to $64.8\%$ and increases the mean gain. Preparing the candidate with SA before $\mathrm{LO}(8)$ improves both measures further. At the LO step counts tested, increasing $m$ from 8 to 10 adds little without SA and gives no further improvement after cooling.

For $\mathrm{LO}(8)$, allocating half of a two-million-attempt SA budget to cooling instead of keeping $T=1$ throughout raises $p_{\rm imp}$ from $71.0\%$ to $76.8\%$. With no separate warmup, $0.5$ million cooling attempts already give a mean gain of about $0.034$. If the aim is to improve more candidates, cooling for $1.5$ million attempts gives $p_{\rm imp}=77.6\%$, close to the $77.9\%$ reached at two million.

\subsection{Effect of window sizes on full-tree optimization}\label{sect:nlo-basic}

The window benchmark compares individual replacements. To see how the inner and outer window sizes affect the cost reached after repeated updates of a full tree, we test the LO-only method $\mathrm{NLO}(N,m)$ on a $24\times24$ square PEPS with OBC, no physical indices, and bond dimension $\chi=4$. We start from random trees so that the initial contraction order uses no lattice information.

\begin{figure}[tb]
	\centering
		\includegraphics[width=0.43\textwidth]{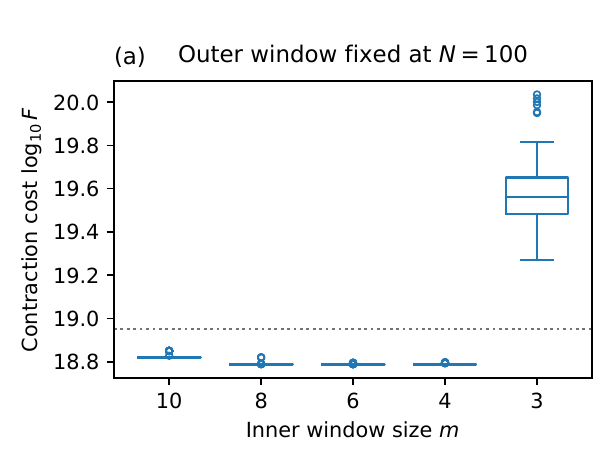}
		\includegraphics[width=0.43\textwidth]{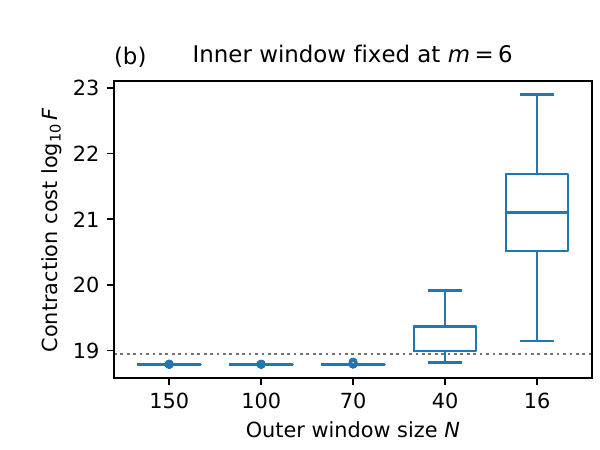}
	\caption{Performance of $\mathrm{NLO}(N,m)$, with inner solving method $M=\mathrm{LO}(m)$, from random initial trees on a square PEPS of size $24\times24$ with OBC and bond dimension $\chi=4$. Each box summarizes 100 runs from random initial trees. In panel (a), $N=100$ is fixed and $m$ varies from 3 to 10. In panel (b), $m=6$ is fixed and $N$ varies from 16 to 150. The gray dotted line shows the PEPS sweep-order cost. The contraction cost is measured by $\log_{10}$ of the total number of scalar multiplications.}
	\label{fig:test1}
\end{figure}

We first ask whether increasing the inner LO window still changes the quality of the full tree. With the outer window fixed at $N=100$, we vary $m$ from 3 to 10 (Fig.~\ref{fig:test1}(a)). The distribution of full-tree costs changes little once $m$ reaches 4. Thus enlarging the inner LO window further brings little benefit in this test; the comparison does not require knowing the exact optimum of a 100-input window.

Our second test asks whether enlarging the outer window lets us find low-cost trees consistently from random starts. In the exact LO sweep on this PEPS, larger windows lowered the final costs, but the costs still varied widely at the largest feasible window size (Fig.~\ref{fig:lo-size-sweep}(a)). In SA, slow cooling gave a narrower distribution than fast cooling, but the lowest costs were reached only with fast cooling (Fig.~\ref{fig:sa-update-cooling}(b)).

With NLO, we can enlarge the region rebuilt in one update without increasing the size of the windows we solve exactly. We therefore fix the inner window at $m=6$ and vary the outer window size $N$ from 16 to 150 (Fig.~\ref{fig:test1}(b)). As $N$ increases, the final costs fall and their spread across runs narrows. At the largest window sizes, the runs cluster near the same low cost, with little further change in the distribution.

\subsection{Relation to forest reconfiguration}\label{sect:forest-relation}

In Fig.~\ref{fig:test1}(b), we obtained lower costs by enlarging the window rebuilt in one NLO update. Even at a fixed window size, however, different sequences of local updates can lead from the same starting tree to different costs. Cotengra's forest reconfiguration~\cite{Gray21,cotengraForestDocs} explores these alternatives on several copies of the tree and starts each new generation from copies of the lower-cost trees. We use this selection strategy with our randomized LO updates and call the resulting method Forest-LO (see Sec.~\ref{sec:supp-forest-lo} of the Supplemental Material).

Consider a rearrangement that does not fit within a single 16-leaf window. With Forest-LO$(16)$, keeping more trees gives us more chances to find such a rearrangement, but it must still build up through successive updates to a tree. With $\mathrm{NLO}(100,6)$, we build a new contraction order for a window of up to 100 leaves and refine it with $\mathrm{LO}(6)$ before comparing it with the original order. A rearrangement spanning several small windows can therefore enter the full tree in a single accepted update. Since forest selection acts on complete trees, we could in principle also use NLO to update each tree in a forest.

\begin{figure}[htb!]
    \centering
    \includegraphics[width=.94\textwidth]{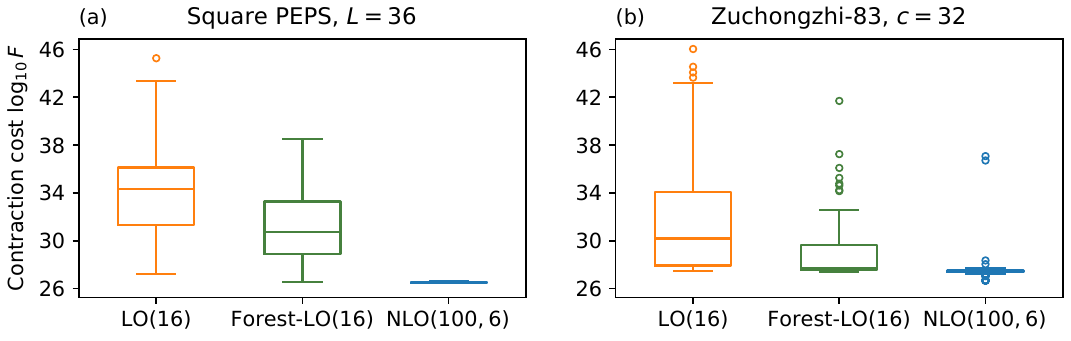}
    \caption{Best contraction cost per starting tree for single-tree $\mathrm{LO}(16)$, Forest-LO$(16)$, and $\mathrm{NLO}(100,6)$ on (a) square PEPS at $L=36$ and (b) Zuchongzhi-83 at $c=32$. Each box summarizes 96 paired random starts. For each start, Forest-LO retains the best tree across all eight copies and all generations. NLO uses 40,000 outer candidate attempts in (a) and 8,000 in (b).}
    \label{fig:forest-lo}
\end{figure}

We test the two strategies separately by comparing single-tree $\mathrm{LO}(16)$, Forest-LO$(16)$, and $\mathrm{NLO}(100,6)$ on a $36\times36$ square PEPS and on Zuchongzhi-83 at $c=32$, using the same 96 random starting trees for all three methods on each network.
Fig.~\ref{fig:forest-lo} shows that Forest-LO improves both the best and the median cost over single-tree LO on both networks. On the square PEPS, the median $\log_{10}F$ falls from 34.32 for single-tree LO to 30.73 for Forest-LO. The best Forest-LO run reaches 26.52, close to the NLO median of 26.46. On Zuchongzhi-83, the 90th percentile is 32.20 for Forest-LO and 27.60 for NLO. On each network, the median contraction cost for $\mathrm{NLO}(100,6)$ is close to the lowest cost that Forest-LO$(16)$ finds across all 96 starting trees.

\section{Numerical Experiments}\label{sect:experiment}

We benchmark NLO on 20 PEPS and quantum-circuit networks, using three initial-tree generators for each network. Before building any trees, we apply the same connected reduction to each network and retain its fixed contractions in every reported cost (Sec.~\ref{sec:supp-reduction} of the Supplemental Material). We first compare the cost distributions obtained with LO, SA, and NLO. We then increase the NLO window size to examine convergence and compare the structures of trees whose costs remain in distinct bands. Finally, we ask how often SA alone and SA followed by NLO reach a common target within a given time budget.

For each configuration, we perform 96 independent runs and record the cost of each resulting tree as $\log_{10}F$, where $F$ is the total number of scalar multiplications. We summarize the distribution of these costs by its median and its 10th and 90th percentiles (p10 and p90). From the same runs, we select the tree with the lowest $F$ and convert it into an execution plan as described in Sec.~\ref{sec:supp-execution-plan} of the Supplemental Material, where we have used the tree algorithm of Kayaaslan et al.~\cite{Kayaaslan2018}. In the accompanying tables, we report the size of this tree's largest intermediate tensor ($S_{\max}$), the minimum peak storage of its execution plan ($P_{\min}$), and the total number of elements written by contractions and permutation copies ($W$). In Sec.~\ref{sec:supp-gpu} of the Supplemental Material, we compare measured contraction time with $F$ and measured peak GPU memory with $P_{\min}$. We also show a case in which reducing data movement shortens the measured contraction time even though $F$ increases.

\begin{figure}[tb!]
	\centering
	\includegraphics[width=\textwidth]{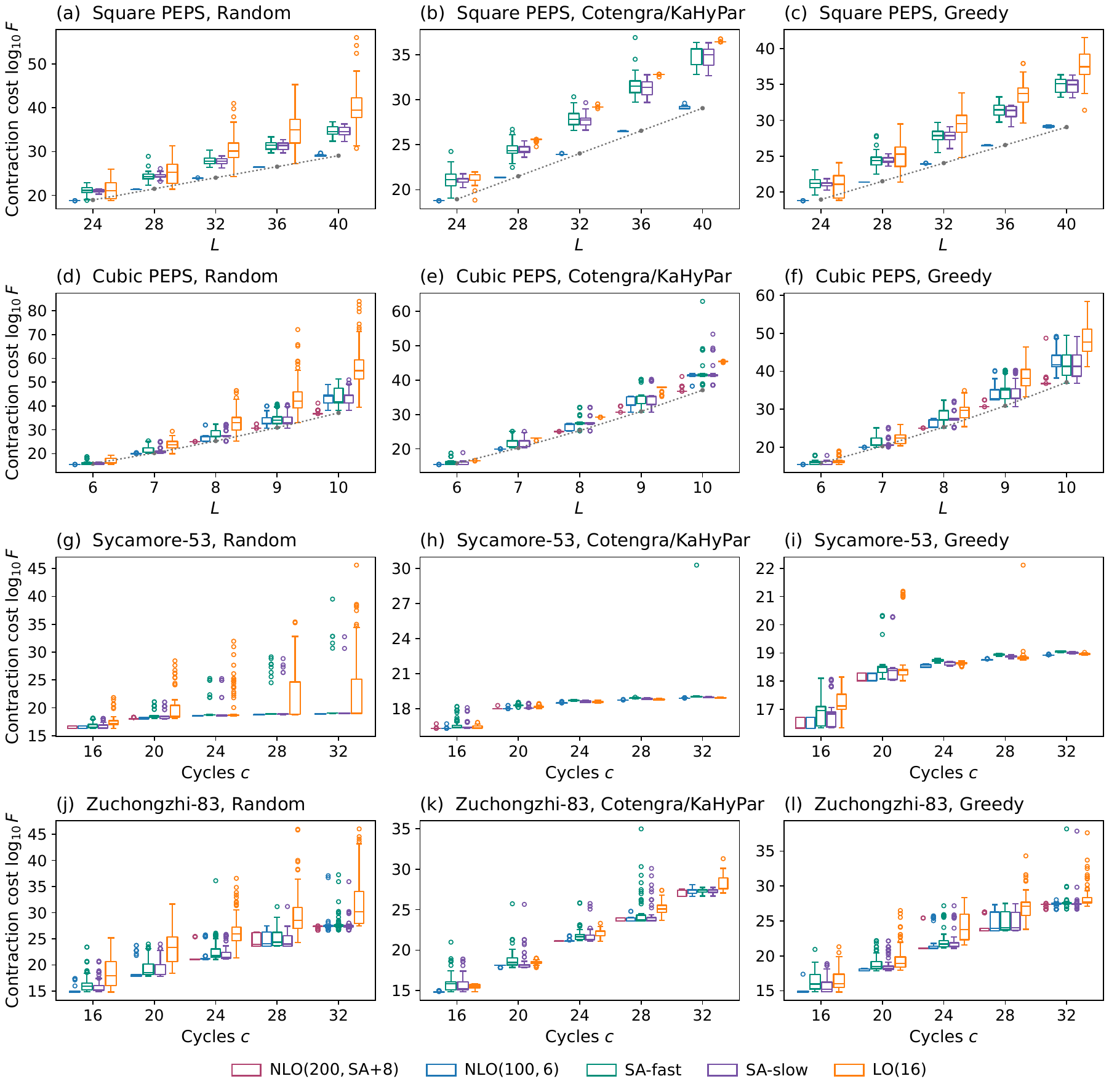}
	\caption{Comparison of $\mathrm{NLO}(100,6)$, SA-fast, SA-slow, and $\mathrm{LO}(16)$ on 20 networks from paired initial trees. Rows show square PEPS with $\chi=4$, cubic PEPS with $\chi=2$, Sycamore-53 circuits, and Zuchongzhi-83 circuits. Columns use Random, Cotengra/KaHyPar, and randomized Greedy initialization. Each box shows 96 runs. SA-fast and SA-slow start their cooling stages from the same warmup trees and retain the best tree only during the final low-temperature stage. For cubic PEPS $L=8,9,10$, Sycamore-53 $c=16,20$, and Zuchongzhi-83 $c=24,28,32$, the leftmost boxes in each group show $\mathrm{NLO}(200,\mathrm{SA}{+}8)$ after two hours from the same initial trees. Gray dotted curves show the PEPS sweep-order costs. The vertical axis is $\log_{10}F$, where $F$ is the total number of scalar multiplications.}
	\label{fig:main}
\end{figure}

\subsection{Comparison with LO and SA across tensor networks}\label{sect:nlo-comparison}

We compare $\mathrm{LO}(16)$, SA-fast, SA-slow, and $\mathrm{NLO}(100,6)$ on square and cubic PEPS with open boundaries and on single-amplitude networks from Sycamore-53~\cite{arute2019} and Zuchongzhi-83~\cite{gao2025}. For square PEPS we use linear sizes $L=24,28,32,36,40$ and bond dimension 4; for cubic PEPS we use $L=6,7,8,9,10$ and bond dimension 2. For both circuit families, $c$ denotes the circuit depth in cycles, and we use $c=16,20,24,28,32$. To distinguish the effect of the optimizer from that of the starting tree, we give all four methods the same saved tree for each network and seed, repeating the comparison with Random, Cotengra/KaHyPar, and randomized Greedy initialization. For the two SA schedules, we cool from the same warmup tree and return the best tree visited during the final low-temperature stage; only the cooling duration differs. We compare the resulting cost distributions in Fig.~\ref{fig:main}. Tab.~\ref{tab:main} gives representative costs and search times, and Sec.~\ref{sec:supp-protocol} of the Supplemental Material gives the full protocol and results.

For all three initial-tree families, the median and 90th percentile of the NLO cost distribution lie below those of LO across the benchmarks in Fig.~\ref{fig:main}. The comparison with SA depends on the network.

\begin{table}[tb!]
	\centering
	\caption{Representative results from Fig.~\ref{fig:main}, with 96 paired seeds per row. For the tree attaining the best cost, we report the largest intermediate $S_{\max}$, the plan peak $P_{\min}$, and total writes $W$, all in tensor elements. Both $P_{\min}$ and $W$ include permutation copies. The last column gives the median optimization time. Bold cost entries are column minima within each tensor network, including ties at the displayed precision. For $\mathrm{NLO}(200,\mathrm{SA}{+}8)$, the search time is 7,200 s per seed. Full results are given in Sec.~\ref{sec:supp-full-table} of the Supplemental Material.}
	\label{tab:main}
	\begingroup
	\footnotesize
	\setlength{\tabcolsep}{3pt}
	\begin{tabular}{@{}llrrrrrrrr@{}}
\toprule
 & & \multicolumn{4}{c}{Cost ($\log_{10}F$)} & \multicolumn{3}{c}{Best tree ($\log_{10}$)} & \\
\cmidrule(lr){3-6}\cmidrule(lr){7-9}
Initial tree & Optimizer & Best & Median & p90 & Worst & $S_{\max}$ & $P_{\min}$ & $W$ & $t_{\mathrm{opt}}\,(\mathrm{s})$ \\
\midrule
\multicolumn{10}{@{}l}{\textbf{Square PEPS, $L=40$}} \\*
Random & $\mathrm{LO}(16)$ & 30.72 & 39.49 & 46.12 & 56.00 & 24.68 & 24.99 & 27.89 & 1063.3 \\*
 & SA-fast & 32.38 & 34.50 & 36.17 & 36.81 & 29.50 & 29.80 & 30.94 & 2229.4 \\*
 & SA-slow & 32.33 & 34.51 & 35.64 & 36.29 & 29.50 & 29.80 & 30.77 & 4183.7 \\*
 & $\mathrm{NLO}(100,6)$ & \textbf{28.96} & \textbf{29.02} & \textbf{29.24} & 29.67 & 24.68 & 24.99 & 28.02 & 3026.3 \\*
Cotengra/KaHyPar & $\mathrm{LO}(16)$ & 36.42 & 36.42 & 36.42 & 36.75 & 24.08 & 24.56 & 26.41 & 1067.0 \\*
 & SA-fast & 32.81 & 35.58 & 36.02 & 36.34 & 30.10 & 30.40 & 31.45 & 2227.1 \\*
 & SA-slow & 32.68 & 34.98 & 35.69 & 36.32 & 29.50 & 29.80 & 30.91 & 4179.3 \\*
 & $\mathrm{NLO}(100,6)$ & \textbf{28.96} & 29.06 & \textbf{29.24} & \textbf{29.61} & 24.68 & 24.99 & 28.02 & 2995.7 \\
\midrule
\multicolumn{10}{@{}l}{\textbf{Cubic PEPS, $L=10$}} \\*
Greedy & $\mathrm{LO}(16)$ & 41.23 & 47.63 & 53.28 & 58.40 & 39.13 & 39.43 & 40.63 & 1510.6 \\*
 & SA-fast & 36.83 & 41.26 & 48.33 & 49.50 & 34.02 & 34.32 & 36.22 & 658.8 \\*
 & SA-slow & 36.82 & 41.28 & 48.32 & 49.12 & 34.32 & 34.62 & 36.20 & 1237.6 \\*
 & $\mathrm{NLO}(100,6)$ & 38.19 & 41.65 & 44.66 & 49.18 & 35.82 & 36.12 & 37.58 & 1013.5 \\*
 & $\mathrm{NLO}(200,\mathrm{SA}{+}8)$ & \textbf{36.76} & \textbf{36.76} & \textbf{38.18} & \textbf{48.71} & 33.72 & 34.02 & 36.16 & 7200.0 \\
\midrule
\multicolumn{10}{@{}l}{\textbf{Sycamore-53, $c=32$}} \\*
Greedy & $\mathrm{LO}(16)$ & 18.92 & 18.96 & 18.99 & 19.02 & 15.95 & 16.43 & 18.36 & 2103.1 \\*
 & SA-fast & 19.02 & 19.05 & 19.07 & 19.08 & 15.95 & 16.26 & 18.47 & 145.9 \\*
 & SA-slow & 18.97 & 19.01 & 19.04 & 19.05 & 15.95 & 16.26 & 18.42 & 286.6 \\*
 & $\mathrm{NLO}(100,6)$ & \textbf{18.91} & \textbf{18.92} & \textbf{18.94} & \textbf{18.97} & 15.95 & 16.26 & 18.35 & 1086.1 \\
\midrule
\multicolumn{10}{@{}l}{\textbf{Zuchongzhi-83, $c=32$}} \\*
Random & $\mathrm{LO}(16)$ & 27.46 & 30.18 & 39.07 & 46.04 & 24.99 & 25.29 & 26.94 & 2463.6 \\*
 & SA-fast & 26.70 & 27.48 & 28.16 & 37.26 & 24.68 & 24.99 & 26.11 & 669.1 \\*
 & SA-slow & 26.69 & 27.45 & 27.66 & 35.95 & 24.68 & 24.99 & 26.10 & 1252.8 \\*
 & $\mathrm{NLO}(100,6)$ & \textbf{26.67} & 27.42 & 27.60 & 37.08 & 24.68 & 24.99 & 26.13 & 886.6 \\*
 & $\mathrm{NLO}(200,\mathrm{SA}{+}8)$ & \textbf{26.67} & \textbf{27.39} & \textbf{27.41} & \textbf{27.45} & 24.68 & 24.99 & 26.17 & 7200.0 \\*
Cotengra/KaHyPar & $\mathrm{LO}(16)$ & 27.06 & 27.64 & 29.50 & 31.31 & 24.99 & 25.29 & 26.53 & 2408.5 \\*
 & SA-fast & 26.68 & 27.45 & 27.53 & 27.76 & 24.68 & 24.99 & 26.09 & 639.7 \\*
 & SA-slow & 26.69 & 27.42 & 27.48 & 27.76 & 24.68 & 24.99 & 26.15 & 1229.7 \\*
 & $\mathrm{NLO}(100,6)$ & \textbf{26.67} & \textbf{27.39} & 27.53 & 28.08 & 24.68 & 24.99 & 26.09 & 440.9 \\*
 & $\mathrm{NLO}(200,\mathrm{SA}{+}8)$ & \textbf{26.67} & \textbf{27.39} & 27.42 & 27.52 & 24.68 & 24.99 & 26.15 & 7200.0 \\
\bottomrule
\end{tabular}
	\endgroup
\end{table}

For each square PEPS in Fig.~\ref{fig:main}, NLO finds much the same narrow range of low costs from all three initializations. Most LO and SA runs finish above this range. Even on the largest lattice, trees in the NLO range are close in cost to a row-by-row sweep, although we do not supply the sweep order (see Sec.~\ref{sec:supp-peps-sweep} and Fig.~\ref{fig:supp-peps-paths} of the Supplemental Material).

\begin{figure}[tb!]
    \centering
    \includegraphics[width=\textwidth]{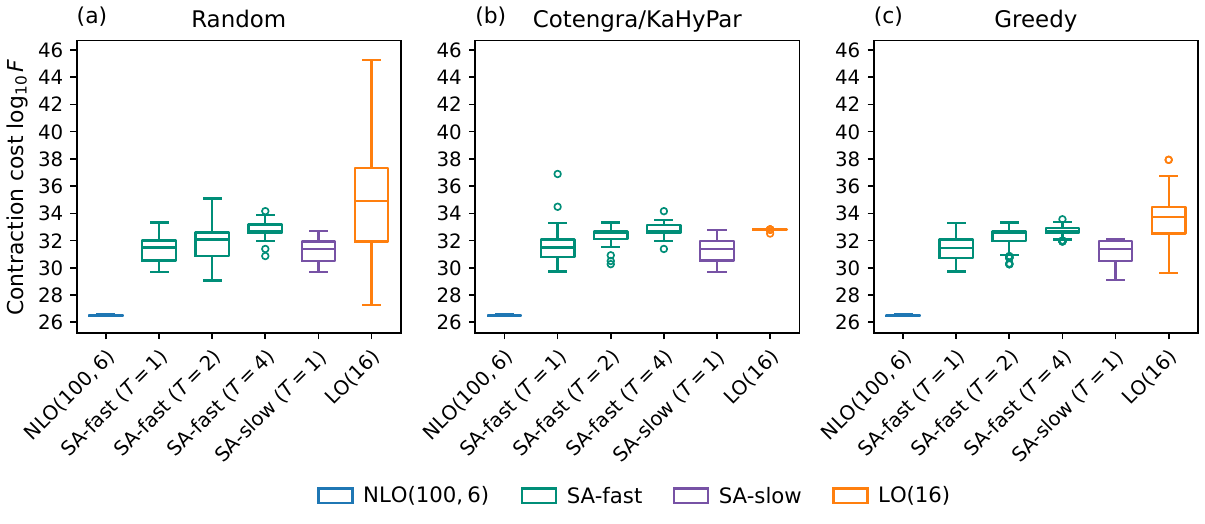}
    \caption{Effect of the SA-fast starting temperature on the $36\times36$ square PEPS, using 96 paired seeds per panel. All three SA-fast schedules warm up at the indicated $T$ and cool to $0.05$, with the same number of attempts in each stage. The $T=1$ SA-fast and SA-slow results and the LO and NLO results are from Fig.~\ref{fig:main}.}
    \label{fig:peps36-sa-temperature}
\end{figure}

We asked whether a hotter warmup could bring the SA results closer to this low-cost range. In the $24\times24$ experiment, fewer runs reached low costs after fast cooling when we first held the trees at $T=0.5$ for longer (Fig.~\ref{fig:supp-sa-after-cooling} of the Supplemental Material). This prompted us to try a hotter start for SA-fast on the $36\times36$ lattice without changing the number of rotation attempts in any stage. Raising the starting temperature improved the best result from Random starts, but most SA runs still finished well above the NLO range for each initialization (Fig.~\ref{fig:peps36-sa-temperature}).

NLO runs on the smaller cubic PEPS concentrate at lower costs than LO or SA runs, regardless of the initial-tree generator (Fig.~\ref{fig:main}). Only the advantage over LO remains clear on the larger cubes, where the NLO and SA distributions largely overlap.

LO is particularly sensitive to the starting tree on the deeper Sycamore-53 circuits (Fig.~\ref{fig:main}). Random starts leave a long tail of expensive trees in the LO results that is largely absent when NLO or SA starts from the same trees. Switching to Greedy starts shortens this tail for LO as well. With this initialization, all four methods typically return trees of similar cost on the deepest circuit (Tab.~\ref{tab:main}).

For the shallower Zuchongzhi-83 circuits, NLO runs cluster in a narrow band of low costs, while the SA results extend well above that band (Fig.~\ref{fig:main}). The distinction is less pronounced at the greatest circuit depth. There the NLO and SA distributions largely overlap, although both methods still avoid many of the expensive outcomes seen with Random-start LO.

For some of the harder instances in Fig.~\ref{fig:main}, the cost distributions from $\mathrm{NLO}(100,6)$ remain broad. The 100-leaf window may be too small to include the contractions that need to be rearranged together to lower the cost further. As a final test, we repeat the search from the same initial trees with $\mathrm{NLO}(200,\mathrm{SA}{+}8)$, running SA at $T=1$ before inner LO in this comparison.
With this configuration, the cubic PEPS distributions narrow and shift to lower costs for all three initializations. Even on the largest cube, most runs now find a tree cheaper than a layer-by-layer sweep.
For the deepest Zuchongzhi-83 circuit, the main effect of this change in the search is to shorten the high-cost tail. Most runs still finish above the cheapest trees found. We next examine whether increasing the window further brings independent runs closer to a common cost.

\subsection{Convergence of the contraction-tree search}\label{sect:convergence}

\begin{figure}[tb!]
	\centering
	\includegraphics[width=\textwidth]{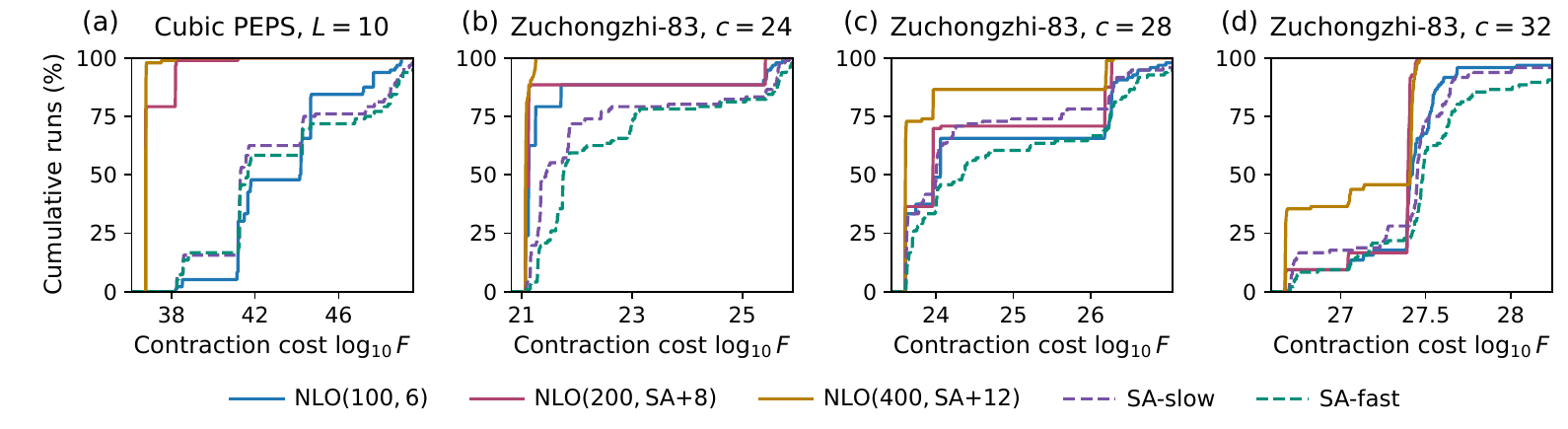}
	\caption{Cumulative distributions of the contraction cost $\log_{10}F$ from 96 paired Random initial trees per network. The 200- and 400-leaf searches run for two and six hours per seed, respectively; the remaining curves are from Fig.~\ref{fig:main}. The horizontal axes focus on the low-cost region; percentages include all 96 runs.}
	\label{fig:converge}
\end{figure}

Even with a 200-leaf window, independent runs on cubic PEPS at $L=10$ and Zuchongzhi-83 at $c=24,28,32$ do not all reach the low-cost band. We test whether these distributions persist under a more extensive search. From the same 96 Random starting trees per network, we enlarge the window to 400 leaves, use a longer SA stage followed by $\mathrm{LO}(12)$, and extend the search from two to six hours per seed (Fig.~\ref{fig:converge}(a--d)). The corresponding distributions from Cotengra/KaHyPar and Greedy starts are given in Sec.~\ref{sec:supp-large-convergence} of the Supplemental Material.

For cubic PEPS, the larger-window search in Fig.~\ref{fig:converge}(a) narrows the distribution around the best cost already reached with the smaller window. The 24-cycle Zuchongzhi runs likewise concentrate near a common low cost. For these two networks, we see numerical evidence of convergence, suggesting that the best costs found may be close to the minimum costs for connected contraction trees on these networks. At 28 cycles the runs show a trend toward convergence, but some still finish well above the low-cost band. The 32-cycle runs remain split into distinct cost groups, so we cannot identify a common limiting cost.

\subsection{Global pattern locking}\label{sect:pattern-locking}

\begin{figure}[tb!]
	\centering
	\includegraphics[width=\textwidth]{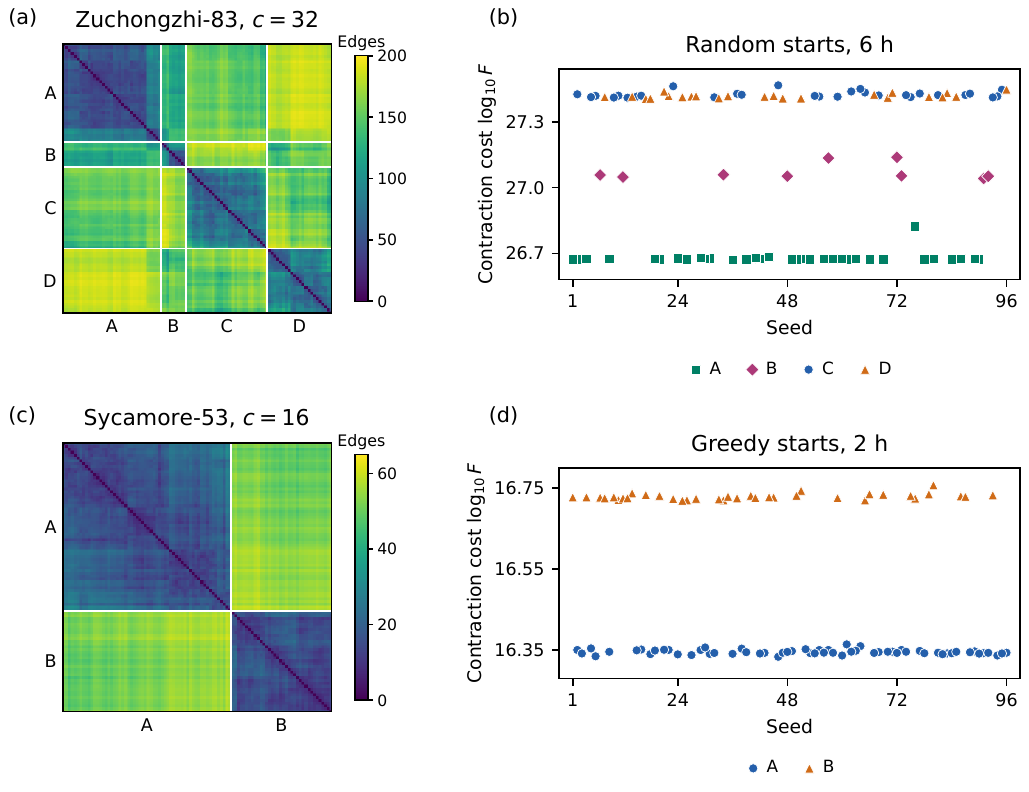}
	\caption{Tree structure and contraction cost for 96 seeds on each circuit. (a,\,b) Zuchongzhi-83 at $c=32$: the best tree from each six-hour $\mathrm{NLO}(400,\mathrm{SA}{+}12)$ run from a Random start. A and B are space cuts; C and D are time cuts. (c,\,d) Sycamore-53 at $c=16$: terminal trees after two hours of $\mathrm{NLO}(200,\mathrm{SA}{+}8)$ from Greedy starts. A and B have opposite diagonal tilts. In (a,\,c) each row and column represents one tree, ordered by cluster; color gives the distance in Eq.~\ref{eq:tree-path-distance} in tree edges. In (b,\,d) each point is the cost of that seed's tree, colored by cluster.}
	\label{fig:pattern-locking}
\end{figure}

On the 32-cycle Zuchongzhi-83 circuit, the final contraction costs fall into three bands (Fig.~\ref{fig:converge}(d)). This observation prompted us to ask whether the contraction trees also form distinct structural clusters. We cluster the trees by structure alone and repeat the analysis on Sycamore-53 at $c=16$, where the final costs fall into two bands. For a tree $T$ on $n$ labeled input tensors, let $\ell_T(i,j)$ be the number of tree edges on the path between leaves $i$ and $j$, counting both edges at the root if the path passes through it. Exchanging the left and right children at a node leaves every such distance unchanged. We compare two trees by the root-mean-square difference of their path lengths, a normalized form of the path-difference metric~\cite{SteelPenny1993},
\begin{equation}
    d(T,U)=\left[\frac{2}{n(n-1)}\sum_{i<j}\bigl(\ell_T(i,j)-\ell_U(i,j)\bigr)^2\right]^{1/2}.
    \label{eq:tree-path-distance}
\end{equation}
For each circuit, we start with one group per tree and repeatedly merge the two groups with the smallest mean distance between their members, averaging over all pairs with one tree in each group. Fig.~\ref{fig:pattern-locking} shows the resulting hierarchy at the four-group level for Zuchongzhi and the two-group level for Sycamore. We then compare the costs by seed.

On Zuchongzhi, four structural groups occupy just three cost bands (Fig.~\ref{fig:pattern-locking}(a,\,b)). The two space-cut groups keep gates in the same region of the chip together across circuit cycles. Group A (35 trees) has a median $\log_{10}F$ of 26.67, and group B (9 trees) accounts for the intermediate band near 27.05. The two time-cut groups instead separate early from late gates. Their cuts tilt in opposite directions along the chip rows, yet their costs overlap: the median is 27.42 for C (29 trees) and 27.41 for D (23 trees).

On Sycamore, the two structural groups coincide with the two cost bands (Fig.~\ref{fig:pattern-locking}(c,\,d)). Both groups separate earlier from later gates, but the cut tilts in opposite directions across the chip. The branch containing the earlier gates lies preferentially to the left in group A (60 trees) and to the right in group B (36 trees). Every tree in A costs less than every tree in B; their median $\log_{10}F$ values are 16.34 and 16.73, respectively.

The association between the persistent cost bands and the structural clusters in Fig.~\ref{fig:pattern-locking} motivates our hypothesis of \emph{global pattern locking}. In this picture, once a contraction tree settles into a cluster, local updates can continue to improve its contraction order but rarely carry it into a different cluster. Independent runs that settle into clusters with different characteristic costs can therefore remain in distinct cost bands even after prolonged optimization.
In Sec.~\ref{sec:supp-circuit-cuts} of the Supplemental Material, we identify the circuit cuts from the tensors on either side of a balanced tree edge and show the fitted planes for both circuits in three dimensions.

This hypothesis would explain why NLO struggles to produce a narrow distribution of low costs on these two circuits. Further local refinement may narrow each cost band without bringing more runs into the lowest one. This suggests complementing local refinement with a broader search over global contraction patterns.

\subsection{Numerical efficiency}\label{sect:efficiency}

In Fig.~\ref{fig:main} we compared the contraction costs reached at the end of searches of different lengths. We now compare how often SA-fast alone and SA-fast followed by NLO reach the same target within a given search time. For each network, a run succeeds if its $\log_{10}F$ is no more than $0.15$ above the lowest value we have found. We denote the success fraction at budget $t$ by $p(t)$. A short run can be worth repeating even if it rarely succeeds. If independent runs each use the full budget $t$, the estimated mean time to obtain one successful tree is $t/p(t)$.

For each SA-fast budget we run a complete cooling schedule, rather than reading an intermediate cost from a longer run. To vary the search budget, we use a different set of lengths from the paired fast/slow comparison in Fig.~\ref{fig:main}. Starting from a Greedy tree without warmup, we cool from $T=1$ to $0.05$, varying the number of rotation attempts by successive halvings of the full length $q=0.2n^3$ down to $q/16$, where $n$ is the number of tensors after reduction. For longer budgets we keep the full cooling schedule and add warmup at $T=1$ in blocks of $q$ attempts. Each schedule returns the best tree from the final 10,000 low-temperature attempts. We continue two of these schedules with NLO, using the outputs of quarter- and full-length cooling without warmup. For the cubic PEPS we use $\mathrm{NLO}(400,\mathrm{SA}{+}12)$; for the other three networks we use $\mathrm{NLO}(100,6)$. Both continuations include the time spent on SA.

\begin{figure}[tb!]
	\centering
	\includegraphics[width=\textwidth]{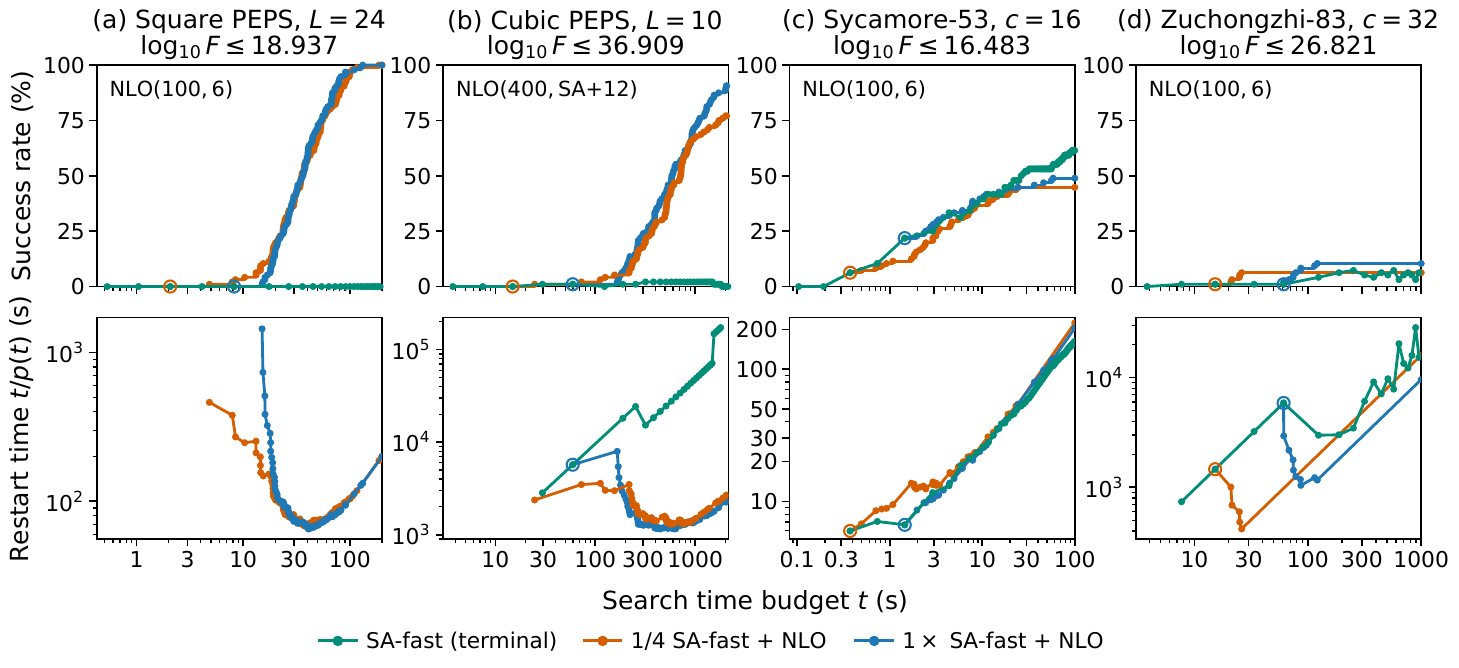}
	\caption{Success probability $p(t)$ (top) and estimated time $t/p(t)$ for independent restarts (bottom), from 96 paired Greedy starts per network. Each SA-fast point gives the fraction of trees meeting the target at the end of that schedule; the NLO curves count runs that have reached the target by time $t$. Open circles mark the SA outputs passed to NLO. For these continuations, $t$ includes the mean duration of the SA schedule plus the elapsed NLO time. No restart estimate is plotted when none of the 96 runs reaches the target.}
	\label{fig:efficiency}
\end{figure}

For square PEPS (Fig.~\ref{fig:efficiency}(a)), none of the SA-fast schedules reaches the target in our sample. After either cooling length, NLO reaches the target from every initial tree. SA-fast does occasionally reach the target on cubic PEPS (Fig.~\ref{fig:efficiency}(b)), but increasing its budget does not make success common. With NLO refinement, most runs succeed at the longer budgets, and the lowest estimated time per success is shorter than for SA-fast alone.

The Sycamore-53 target is already within reach of a short SA-fast run (Fig.~\ref{fig:efficiency}(c)). Although only a minority of the quarter-length runs succeed, they are short enough to give the smallest estimate of $t/p(t)$ without NLO. NLO raises the success rate above that of the SA trees it receives, but SA-fast with a longer warmup reaches the target most often at the upper end of the budgets tested.

Only the lowest of the three Zuchongzhi-83 cost bands seen in Sec.~\ref{sect:pattern-locking} meets the target in Fig.~\ref{fig:efficiency}(d). Improving a tree within either of the higher bands would therefore still count as a miss. At the longest budget tested, continuing full-length SA-fast with NLO brings more runs below the target than SA-fast alone, but even with NLO these low costs remain uncommon. With so few successes, we cannot reliably distinguish the two approaches by their estimated time per success.

\section{From NLO to the NestOpt Contraction-Tree Solver}\label{sect:end-to-end}

Building on NLO, we introduce NestOpt, a single-core solver for finding low-cost contraction trees. Given a tensor network and a time budget, it constructs a tree, sets the outer window size and inner optimization parameters, and decides how much time to spend at each stage of the search.

NestOpt starts by applying the connected reduction of Sec.~\ref{sec:supp-reduction} of the Supplemental Material. It fixes eligible contractions of tensors with one or two neighbors, then chooses a search according to the number $n$ of tensors left. For $n<20$, we find a contraction tree for the reduced network by exact search. For $n\ge20$, we construct the initial tree with the same randomized Greedy builder as in Fig.~\ref{fig:efficiency} and run SA-fast from that tree. On smaller networks we refine its output with $\mathrm{LO}(16)$ or with NLO using a small outer window. For $n\ge240$, we use larger outer windows to rearrange more of the tree in each update. We list the search stages in Tab.~\ref{tab:solver-policy} and give the time allocation and optimizer settings for each stage in Sec.~\ref{sec:supp-nestopt-budget} of the Supplemental Material.

\begin{table}[htbp]
	\centering
	\caption{Default single-core search by reduced network size. Greedy denotes the randomized initial-tree builder.}
	\label{tab:solver-policy}
	\begin{tabular}{@{}ll@{}}
		\toprule
		Tensors after reduction & Search sequence \\
		\midrule
		$n<20$        & Exact tree search \\
		$20\le n<60$  & Greedy $\to$ SA-fast $\to \mathrm{LO}(16)$ \\
		$60\le n<120$ & Greedy $\to$ SA-fast $\to \mathrm{NLO}(50,6)$ \\
		$120\le n<240$ & Greedy $\to$ SA-fast $\to \mathrm{NLO}(100,6)$ \\
		$240\le n<360$ & Greedy $\to$ SA-fast $\to \mathrm{NLO}(200,\mathrm{SA}{+}8)$ \\
		$360\le n<480$ & Greedy $\to$ SA-fast $\to \mathrm{NLO}(100,6) \to \mathrm{NLO}(300,\mathrm{SA}{+}10)$ \\
		$n\ge 480$     & Greedy $\to$ SA-fast $\to \mathrm{NLO}(100,6) \to \mathrm{NLO}(400,\mathrm{SA}{+}12)$ \\
		\bottomrule
	\end{tabular}
\end{table}

\begin{figure}[htbp!]
    \centering
    \includegraphics[width=\textwidth]{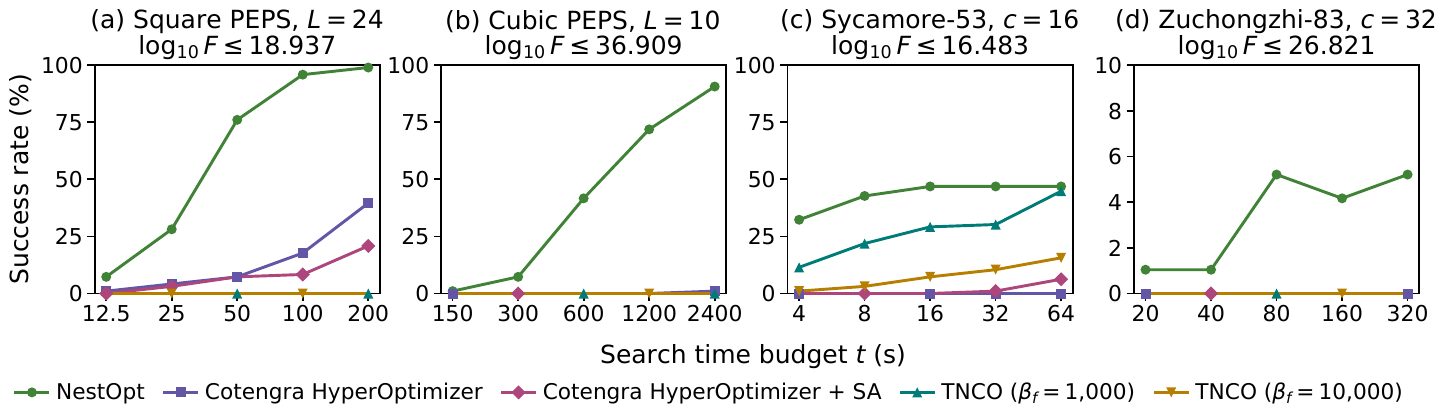}
    \caption{Fraction of 96 runs per solver and budget that return a tree meeting the target by the deadline. The four networks and their cost targets are the same as in Fig.~\ref{fig:efficiency}.}
    \label{fig:solver-success}
\end{figure}

We benchmark NestOpt against four baselines. We run Cotengra HyperOptimizer~\cite{Gray21} (accelerated by \texttt{cotengrust}) with and without SA, and Google's Tensor Network Contraction Optimizer (TNCO)~\cite{google2025ergodicity} at final inverse temperatures $\beta_f=1{,}000$ and $10{,}000$. We give each solver the same total time on one core. Fig.~\ref{fig:solver-success} shows the fraction of runs that reach each network's target cost (Sec.~\ref{sect:efficiency}).

On square PEPS at $L=24$ (Fig.~\ref{fig:solver-success}(a)), NestOpt reaches the target more often than any of the four baselines at every budget tested. At 200~s it succeeds in 95 of 96 runs, compared with 38 for Cotengra HyperOptimizer. On Sycamore-53 at $c=16$ (Fig.~\ref{fig:solver-success}(c)), NestOpt reaches the target in 31 of 96 runs at 4~s and in 45 at each of the three budgets from 16 to 64~s. At 64~s, TNCO with $\beta_f=1{,}000$ comes close, with 43 successes.

NestOpt's advantage over the baselines is more evident on the two harder benchmarks. On cubic PEPS at $L=10$ (Fig.~\ref{fig:solver-success}(b)), NestOpt reaches the target in 40 of 96 runs at 600~s, 69 at 1,200~s, and 87 at 2,400~s. Among the four baselines, only Cotengra HyperOptimizer finds such a tree, in one of 96 runs at 2,400~s. On Zuchongzhi-83 at $c=32$ (Fig.~\ref{fig:solver-success}(d)), none of the four baselines reaches the target. NestOpt does so at every budget tested, but in only one to five of 96 runs per budget.

\section{Slicing for Distributed Contraction}\label{sect:parallelization}

Slicing divides a contraction into independent subtasks that can run on different workers. Choosing which bonds to slice matters for both the work and the storage required by each worker. We examine how to make this choice when the contraction order can also be optimized by NLO.

Slicing fixes the indices on a set $\mathcal S$ of bonds and expresses the full contraction as a sum over their index assignments. Each of the $D_{\mathrm{slice}}=\prod_{b\in\mathcal S}d_b$ assignments defines a subtask. Slicing can reduce its arithmetic and storage requirements. However, with $F_{\mathrm{slice}}$ multiplications per subtask, the total cost $D_{\mathrm{slice}}F_{\mathrm{slice}}$ may exceed that of the unsliced contraction.

\begin{algorithm}[tb!]
	\caption{Slicing Step}
	\label{alg:slicing}
	\KwInput{A tree with $n$ sliced bonds}
	\KwOutput{A tree with $n+1$ sliced bonds}
	Choose the bond that gives the largest contraction-cost reduction when its dimension is reduced to 1\;
	Slice this bond by setting its dimension to 1\;
	Optimize the contraction tree until convergence\;
\end{algorithm}

Following a slight adaptation of the approach in Ref.~\cite{huang2021efficient}, we select sliced bonds one at a time using Algorithm~\ref{alg:slicing}. A bond chosen on one tree may no longer be a good choice after NLO changes the contraction order. We therefore adjust the set of sliced bonds by looking for a lower-cost alternative to each bond in turn (Algorithm~\ref{alg:slicing_adjustment}). A low-cost configuration at one slice count may transfer to neighboring counts because most of its sliced bonds can be retained. We use such a configuration with $n$ sliced bonds as an additional starting point for searches at $n-1$ and $n+1$.

\begin{algorithm}[tbp!]
    \caption{Slicing adjustment}
    \label{alg:slicing_adjustment}
    \KwInput{A contraction tree $T$ and its list of sliced bonds $\mathcal S=(s_1,\ldots,s_n)$}
    \KwOutput{The adjusted sliced bonds and their contraction tree}
    \Repeat{convergence}{
        \For{$i=1,\ldots,n$}{
            On a trial copy of $T$, unslice $s_i$ by restoring its original dimension\;
            For each unsliced bond $b\ne s_i$, evaluate the total contraction cost on the trial tree with $b$ sliced\;
            Sort the candidates by increasing cost and keep the first ten\;
            For each retained candidate, start from the trial tree, slice that bond, and run LO with the sliced bonds fixed\;
            Refine the lowest-cost tree found by LO with NLO, keeping its sliced bonds fixed\;
            \If{the best total cost found is lower than that of $(T,\mathcal S)$}{
                Set $T$ to the improved tree and $s_i$ to its replacement bond\;
            }
        }
    }
\end{algorithm}

\begin{figure}[tbp!]
	\centering
	\includegraphics[width=\textwidth]{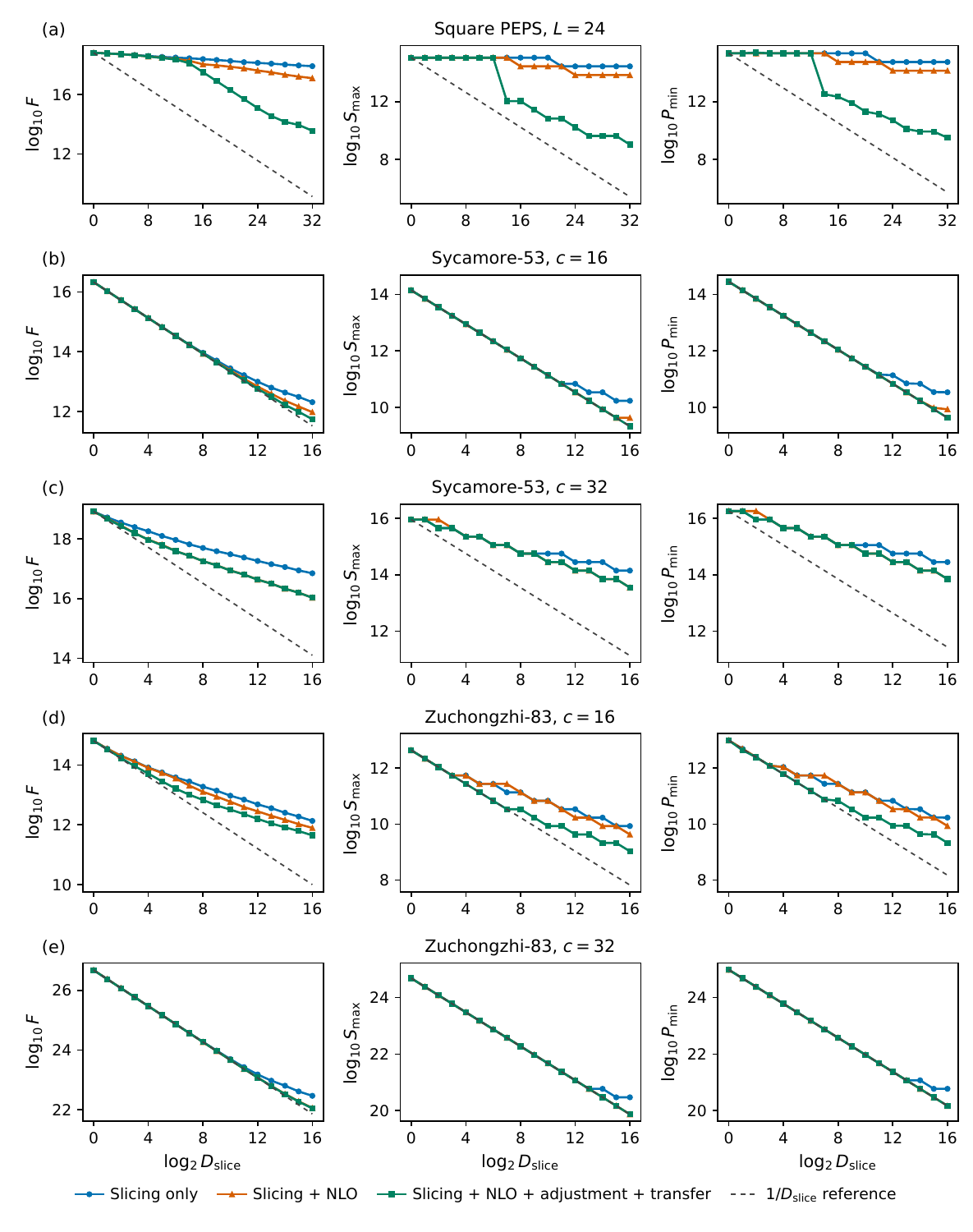}
	\caption{Per-subtask contraction cost $F_{\mathrm{slice}}$ (left), largest intermediate size $S_{\max}$ (middle), and peak storage $P_{\min}$ (right). Both storage measures are in tensor elements. At each slice count, the green squares show all three quantities for the tree with the lowest total cost across all runs, including those started from a neighboring slice count. In each panel the dashed line shows the unsliced value divided by $D_{\mathrm{slice}}$.}
	\label{fig:slicing}
\end{figure}

To evaluate our slicing algorithm, we compare three methods: sequential slicing with a fixed contraction order, sequential slicing with NLO after each cut, and our full procedure, which combines NLO with bond adjustment and transfer between neighboring slice counts. For each test network, all three methods start from the same low-cost tree obtained in the Random-start $\mathrm{NLO}(100,6)$ runs of Fig.~\ref{fig:main}. In the sequential NLO comparison we retain the best tree from 600 candidate attempts of $\mathrm{NLO}(100,6)$ after each cut. We plot the per-subtask contraction cost $F_{\mathrm{slice}}$, largest intermediate size $S_{\max}$, and peak storage $P_{\min}$ (see Sec.~\ref{sec:supp-execution-plan} of the Supplemental Material) against $\log_2 D_{\mathrm{slice}}$ (Fig.~\ref{fig:slicing}).

As shown in the left column of Fig.~\ref{fig:slicing}, reoptimizing the tree after each cut generally reduces the work per subtask compared with keeping the contraction order fixed. Adjusting the sliced bonds and transferring configurations between neighboring slice counts can reduce it further. For example, with sixteen bonds sliced on Zuchongzhi-83 at $c=16$, the total work is 135.8 times the unsliced cost with a fixed order, 79.0 times with NLO, and 44.5 times with the full procedure (Fig.~\ref{fig:slicing}(d)). At the same slice count, adjustment and transfer reduce the work by less than $1\%$ on Sycamore-53 at $c=32$ but by a factor of about $3{,}300$ on square PEPS at $L=24$, compared with slicing with NLO alone.

With the full procedure, we find nearly ideal slicing on Sycamore-53 at $c=16$ and Zuchongzhi-83 at $c=32$ over the range tested (Fig.~\ref{fig:slicing}(b,\,e)). At sixteen cuts, the $2^{16}$ subtasks together require only 1.67 and 1.54 times as much work as the respective unsliced contractions. On both circuits, the largest intermediate and the peak storage per subtask fall by a factor of approximately $2^{16}$.

On Zuchongzhi-83 at $c=16$, only the first few cuts are close to ideal (Fig.~\ref{fig:slicing}(d)). The total work is 1.61 times the unsliced cost at six cuts but 9.93 times that cost at twelve. On Sycamore-53 at $c=32$, the gap from ideal scaling widens from the outset (Fig.~\ref{fig:slicing}(c)). By sixteen cuts, peak storage has fallen by a factor of 256, but total work has risen by a factor of 84.2.

On square PEPS at $L=24$, the early cuts are expensive, but an intermediate range of cuts divides the work almost ideally (Fig.~\ref{fig:slicing}(a)). After six cuts, neither the largest intermediate nor the peak storage is smaller than before slicing, yet the total work is already $1.46\times10^3$ times the unsliced cost. Going from seven to twelve cuts then produces $1{,}024$ times as many subtasks for just $0.6\%$ more total work. At sixteen cuts, peak storage has fallen from $2.25\times10^{15}$ to $3.22\times10^9$ elements per subtask, but the total work is $2.56\times10^4$ times the unsliced cost.

\section{Conclusion and Outlook}

To improve a contraction tree, it is enough to find a better contraction order within a window, even when the best order in that window is out of reach. We used this observation to develop nested local optimization (NLO). Keeping the subtrees at the window boundary intact, we build a new tree for their contraction and refine it by LO on smaller windows, optionally using SA before this refinement. We can thus rearrange hundreds of subtrees in a single update without solving the entire window exactly.

Across the PEPS and quantum-circuit benchmarks, NLO generally found low-cost trees more consistently than LO or SA alone, including from random starts with no prescribed geometric contraction order. On the $10\times10\times10$ cubic PEPS, for example, few runs reached the target cost with SA alone, whereas most did when we used part of the same time budget for NLO refinement.

We developed NestOpt to put these methods to use under a single-core time budget. It constructs the initial tree, selects the window size, and allocates time to SA and local or nested local optimization. At matched search times, its advantage over the tested Cotengra HyperOptimizer and TNCO configurations was clearest on the largest cubic PEPS and the 32-cycle Zuchongzhi circuit, where the competing solvers seldom reached the target or did not reach it at all. When a contraction requires slicing, NLO can also reoptimize the tree for the resulting subtasks. Adjusting the sliced bonds as well as the contraction order can reduce both the work and the peak storage per subtask.

Increasing the window size also lets us test whether independent searches approach a common cost as larger rearrangements become possible. We observed such concentration on the largest cubic PEPS and the 24-cycle Zuchongzhi circuit, suggesting that the costs reached may be close to their respective global optima. On the 32-cycle circuit, however, distinct cost bands persisted even with our largest window. Some trees kept gates in the same region of the chip together across cycles, whereas others separated earlier gates from later ones (Fig.~\ref{fig:pattern-locking}). We suspect that once a tree adopts such a grouping, NLO can still improve the contraction order within its branches but rarely changes how the tree groups the circuit as a whole. We call this persistence of the overall grouping \emph{global pattern locking}. In this picture, few runs that settle into a higher-cost pattern escape it and reach the target. This may help explain why, on the two circuit benchmarks in Sec.~\ref{sect:efficiency}, the gain in success probability $p(t)$ from NLO refinement did not clearly reduce the estimated time per success $t/p(t)$ relative to SA alone. In future work, we plan to address global pattern locking by complementing NLO's local refinement with a broader search over global contraction patterns.

\section*{Acknowledgements}
This work was supported by the National Natural Science Foundation of China (Grant No.~12304552). We thank Jianxin Chen for helpful discussions.

\section*{Data and Code Availability}

We provide the numerical data for the figures and tables at \url{https://github.com/crimestop/data_for_nested_contraction_tree_opt_paper} and the NestOpt source code at \url{https://github.com/IAI-USTC-Quantum/NestOpt}.

\DoNotMakeWarningsErrors
\providecommand{\newblock}{}

\clearpage
% Supplemental Material
\StartSupplement
\pdfbookmark[0]{Supplemental Material}{supplement-start}
\SupplementTitle{Supplemental Material for\\
Nested Local Optimization of Tensor-Network Contraction Trees for Quantum Simulation}

\section{Tensor-Network Reduction}\label{sec:supp-reduction}

Absorbing some tensors into their neighbors before building a contraction tree leaves fewer tensors for the optimizer. Gray and Kourtis~\cite[Sec.~3.7]{supp-Gray21} observed that, in a network without hyperedges, rank-one and rank-two tensors can be absorbed without increasing the weight of any cut. We use tensor size to select local absorptions and prove that fixing them increases the minimum contraction cost by at most the total cost of the absorptions themselves.

Throughout this section we consider a connected tensor network in which each internal bond joins two tensors and has dimension at least two. We write $|A|$ for the number of entries in tensor $A$ and $AB$ for the contraction of neighboring tensors $A$ and $B$ over all their shared bonds.

\begin{definition}\label{def:supp-general-pair}
An ordered pair of neighboring tensors $(A,B)$ is a \emph{general reducible pair} if $|AB|\le |B|$.
\end{definition}

\begin{definition}\label{def:supp-connected-pair}
A \emph{connected reducible pair} is a general reducible pair $(A,B)$ in which $A$ has one or two distinct neighbors.
\end{definition}

We define \emph{general reduction} as follows. We scan the tensors in a fixed order. For each tensor $A$, we examine its neighbors in turn. As soon as we find a neighbor $B$ with $|AB|\le |B|$, we replace $A$ and $B$ by $AB$ and continue the scan on the updated network. We stop when we complete a full pass without contracting a pair.

For \emph{connected reduction}, we follow the same procedure but restrict the scan to tensors $A$ with one or two distinct neighbors. If both neighbors satisfy the size condition, we choose the contraction that requires fewer scalar multiplications.

During the reduction process, we record each fixed contraction. We use this record to restore the contractions in the final tree and denote their total cost by $K$.

\begin{definition}\label{def:supp-tree-classes}
A \emph{general contraction tree} is any binary contraction tree, with or without outer products. A tree is \emph{connected} if it contains no outer products, meaning that the two tensors contracted at each step share at least one bond.
\end{definition}

We compare the minimum contraction costs before and after reduction within the same class of trees. We first allow outer products and then consider only trees without them.

\begin{theorem}\label{thm:supp-unbounded-reduction}
Suppose each absorption in a sequence of total cost $K$ merges a tensor $A$ into a neighbor $B$ with $|AB|\le |B|$ at that step. Let $F^\star$ and $F_{\rm red}^\star$ be the minimum numbers of scalar multiplications over all binary contraction trees of the original and reduced networks, respectively, allowing outer products on both. Restoring the fixed absorptions to an optimal reduced tree gives an original tree of cost $F=K+F_{\rm red}^\star$. It uses at most $K$ more multiplications than an optimal original tree, i.e., $F-K\le F^\star\le F$.
\end{theorem}

\begin{proof}
Let $T$ be any contraction tree for the original network. After absorbing $A$ into $B$, we construct a tree $T'$ for the reduced network by deleting leaf $A$, putting its sibling $N$ in place of their parent $P$, and relabeling leaf $B$ as $AB$. If $P$ was the root, the subtree at $N$ becomes the whole tree. Since outer products are allowed, $T'$ is admissible. We show that its contraction cost is no greater than that of $T$.

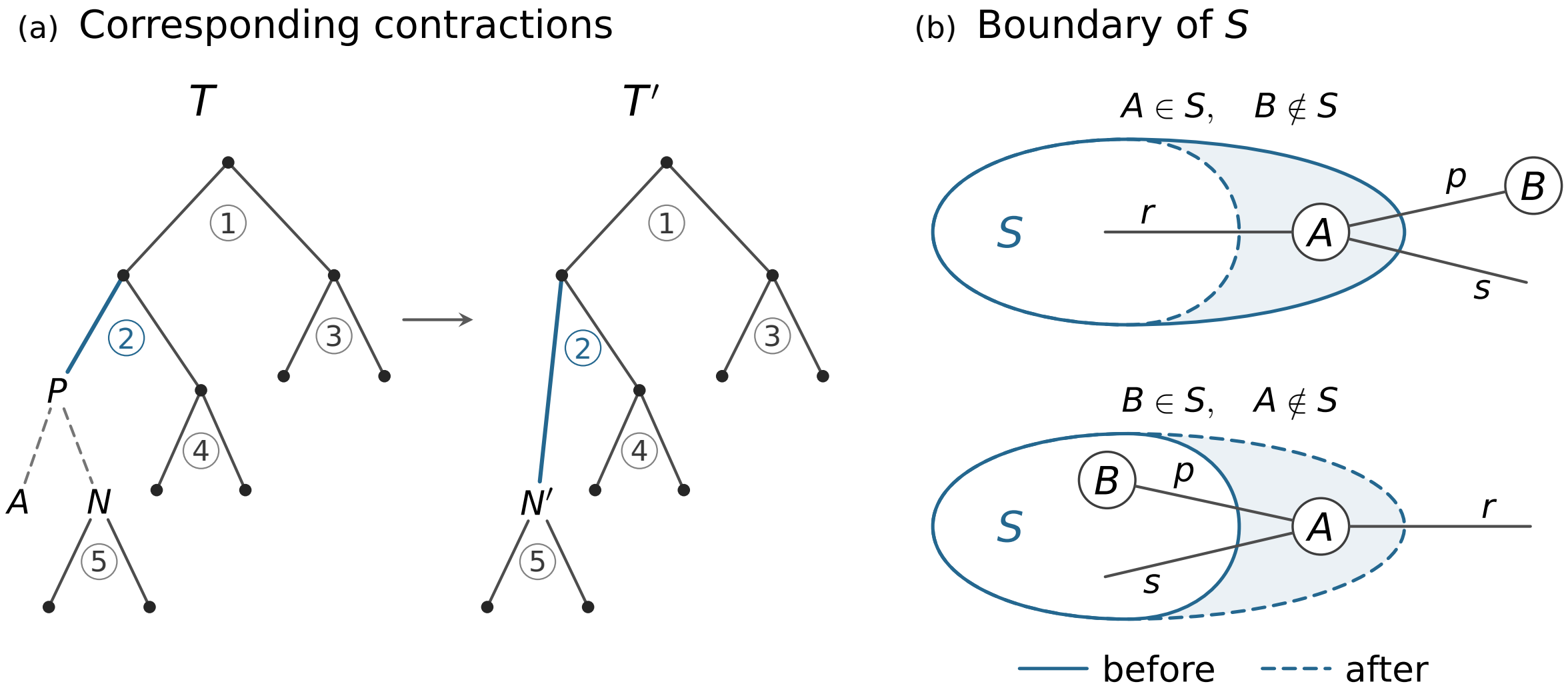
\begin{figure}[htbp]
\centering
\begin{tikzpicture}[x=1cm,y=1cm,line cap=round,line join=round,
    head/.style={anchor=west,inner sep=0pt,font=\normalsize},
    edge/.style={draw=black!70,line width=.8pt},
    graft/.style={draw=absblue,line width=1.15pt},
    removed/.style={draw=black!54,line width=.8pt,dash pattern=on 3pt off 2.2pt},
    fork number/.style={circle,draw=black!49,text=black!78,fill=white,
      line width=.42pt,minimum size=10pt,inner sep=0pt,font=\scriptsize},
    old boundary/.style={draw=absblue,line width=.95pt},
    new boundary/.style={old boundary,dash pattern=on 3.4pt off 2.5pt},
    tensor/.style={circle,draw=black!76,fill=white,line width=.65pt,
      inner sep=0pt,minimum size=5.6mm,font=\normalsize}]
  \definecolor{absblue}{HTML}{24678F}
  \node[head] at (0,0) {{\nestfiglabelsize (a)}\enspace Corresponding contractions};
  \foreach \dx/\reduced in {0/0,4.35/1}{
    \begin{scope}[xshift=\dx cm]
      \ifnum\reduced=0
        \node at (1.85,-.72) {\large $\nestfigvar{T}$};
      \else
        \node at (1.85,-.72) {\large $\nestfigvar{T}'$};
      \fi
      \coordinate (root) at (2.10,-1.34);
      \coordinate (g) at (1.06,-2.46);  \coordinate (d) at (3.15,-2.46);
      \coordinate (y) at (1.83,-3.60);
      \ifnum\reduced=0
        \node[inner sep=1.5pt] (p) at (.40,-3.60) {$\nestfigvar{P}$};
        \node[inner sep=1.5pt] (n) at (.82,-4.70) {$\nestfigvar{N}$};
      \else
        \node[inner sep=1.5pt] (n) at (.82,-4.70) {$\nestfigvar{N}'$};
      \fi
      \coordinate (dl) at (2.65,-3.46); \coordinate (dr) at (3.65,-3.46);
      \coordinate (yl) at (1.39,-4.59); \coordinate (yr) at (2.27,-4.59);
      \coordinate (nl) at (.32,-5.75);  \coordinate (nr) at (1.32,-5.75);
      \draw[edge] (g)--(root)--(d) (dl)--(d)--(dr)
                  (g)--(y) (yl)--(y)--(yr) (nl)--(n) (n)--(nr);
      \ifnum\reduced=0
        \node[inner sep=1.5pt] (a) at (.02,-4.70) {$\nestfigvar{A}$};
        \draw[removed] (a)--(p) (p)--(n);
        \draw[graft] (g)--(p);
        \node[fork number,draw=absblue,text=absblue] at (1.09,-3.08) {2};
      \else
        \draw[graft] (g)--(n);
        \node[fork number,draw=absblue,text=absblue] at (1.27,-3.18) {2};
      \fi
      \foreach \v in {root,g,d,y,dl,dr,yl,yr,nl,nr}
        \fill[black!85] (\v) circle[radius=1.75pt];
      \foreach \v/\num in {root/1,d/3,y/4,n.center/5}
        \node[fork number] at ([yshift=-6.0mm]\v) {\num};
    \end{scope}
  }
  \draw[->,>=stealth,draw=black!65,line width=.8pt] (3.84,-2.90)--(4.53,-2.90);

  \begin{scope}[xshift=8.90cm]
    \node[head] at (0,0) {{\nestfiglabelsize (b)}\enspace Boundary of $\nestfigvar{S}$};
    % The two closed contours share their left arc; only the arc beside A moves.
    \def\leftarc{.. controls (1.04,-.92) and (.19,-.54) .. (.19,0)
                 .. controls (.19,.54) and (1.04,.92) .. (2.12,.92)}
    \def\widearc{.. controls (3.62,.92) and (4.87,.53) .. (4.87,0)
                 .. controls (4.87,-.53) and (3.62,-.92) .. (2.12,-.92)}
    \def\narrowarc{.. controls (2.78,.92) and (3.23,.53) .. (3.23,0)
                   .. controls (3.23,-.53) and (2.78,-.92) .. (2.12,-.92)}
    \foreach \dy/\inside in {-2.03/1,-4.95/0}{
      \begin{scope}[yshift=\dy cm]
        \path[fill=absblue!9] (2.12,.92) \widearc \leftarc -- cycle;
        \path[fill=white] (2.12,.92) \narrowarc \leftarc -- cycle;
        \ifnum\inside=1
          \node at (3.14,1.23) {$\nestfigvar{A}\in \nestfigvar{S},\quad \nestfigvar{B}\notin \nestfigvar{S}$};
          \let\oldarc\widearc \let\newarc\narrowarc
          \coordinate (bpos) at (6.15,.46);
          \coordinate (lost) at (6.08,-.50); \coordinate (gained) at (1.90,0);
        \else
          \node at (3.14,1.23) {$\nestfigvar{B}\in \nestfigvar{S},\quad \nestfigvar{A}\notin \nestfigvar{S}$};
          \let\oldarc\narrowarc \let\newarc\widearc
          \coordinate (bpos) at (1.92,.46);
          \coordinate (lost) at (1.90,-.50); \coordinate (gained) at (6.12,0);
        \fi
        \draw[old boundary] (2.12,.92) \oldarc \leftarc -- cycle;
        \draw[new boundary] (2.12,.92) \newarc \leftarc -- cycle;
        \node[text=absblue] at (.96,0) {\large $\nestfigvar{S}$};
        \node[tensor] (ta) at (4.04,0) {$\nestfigvar{A}$};
        \node[tensor] (tb) at (bpos) {$\nestfigvar{B}$};
        \draw[edge] (ta)--node[pos=.69,above,inner sep=2pt] {$\nestfigvar{p}$} (tb);
        \draw[edge] (ta)--node[pos=.75,below,inner sep=2pt] {$\nestfigvar{s}$} (lost);
        \draw[edge] (ta)--node[pos=.77,above,inner sep=2pt] {$\nestfigvar{r}$} (gained);
      \end{scope}
    }
    \draw[old boundary] (1.05,-6.36)--(1.72,-6.36);
    \node[anchor=west,inner sep=2pt,font=\small] at (1.79,-6.36) {before};
    \draw[new boundary] (3.46,-6.36)--(4.13,-6.36);
    \node[anchor=west,inner sep=2pt,font=\small] at (4.20,-6.36) {after};
  \end{scope}
\end{tikzpicture}
\caption{Absorbing $A$ into $B$. (a) Matching numbers pair the surviving contractions. The dashed fork is removed and the blue edge is reconnected. (b) The solid and dashed contours show the boundary before and after absorption. Only $A$, in the shaded region, changes sides.}
\label{fig:supp-absorption-map}
\end{figure}

Write $X\!-\!Y\!-\!Z$ for a fork in $T$: the two child tensors $X$ and $Z$ contract to give the parent tensor $Y$. As Fig.~\ref{fig:supp-absorption-map}(a) shows, deleting the fork $A\!-\!P\!-\!N$ leaves a one-to-one correspondence between the remaining forks $X\!-\!Y\!-\!Z$ of $T$ and the forks $X'\!-\!Y'\!-\!Z'$ of $T'$. At fork~2, for example, the input $P$ in $T$ corresponds to $N'$ in $T'$. A contraction with input sizes $u,v$ and output size $w$ costs $\sqrt{uvw}$ scalar multiplications. It therefore suffices to show that, for every pair of corresponding forks, $|X'|\le |X|$, $|Y'|\le |Y|$, and $|Z'|\le |Z|$.

Fix a matched pair of forks and choose one of the three pairs $(X,X')$, $(Y,Y')$, or $(Z,Z')$. Let $S$ and $S'$ be the leaf sets of the two nodes in that pair, respectively. It can be shown that $S'$ is obtained from $S$ by removing $A$ if present and replacing $B$ by $AB$ if present. To prove all three size inequalities, it suffices to show that this change does not increase the weight of the tensor obtained by contracting the set.

Take any set $S$ of input tensors containing at least one tensor other than $A$, and form $S'$ by the rule above. Let $T_S$ and $T_{S'}$ be the tensors obtained by contracting $S$ in the original network and $S'$ in the reduced network, respectively. If $S$ contains both $A$ and $B$, or neither, then $T_{S'}=T_S$.

If $S$ contains exactly one of $A$ and $B$, divide the legs of $A$ into three groups: the bonds shared with $B$, the other legs that are indices of $T_S$, and the remaining legs. Denote their respective dimension products by $p$, $s$, and $r$. It is clear from Fig.~\ref{fig:supp-absorption-map}(b) that $|T_{S'}|=|T_S|\,r/(ps)$. The factor $r/(ps)$ is at most one since $rs/p=|AB|/|B|\le1$ and $s\ge1$. Thus no surviving contraction costs more, and $T'$ omits the contraction at $P$.

Starting with an optimal original tree and applying the construction successively for each absorption gives a reduced tree of cost at most $F^\star$, so $F_{\rm red}^\star\le F^\star$. Conversely, restoring the fixed absorptions to an optimal reduced tree gives an original tree of cost $F$, so $F^\star\le F$. With $F=K+F_{\rm red}^\star$, these two inequalities give $F-K\le F^\star\le F$.
\end{proof}

Every connected reducible pair is also a general reducible pair, so Theorem~\ref{thm:supp-unbounded-reduction} already covers connected reduction when outer products are allowed. The additional neighbor condition lets us compare the optima when outer products are excluded.

\begin{theorem}\label{thm:supp-bounded-reduction}
Suppose each absorption in a sequence of total cost $K$ merges a tensor $A$ into a neighbor $B$ with $|AB|\le |B|$, and $A$ has one or two distinct neighbors at that step. Let $F^\star$ be the minimum cost of a connected tree on the original network and $F_{\rm red}^\star$ the minimum cost of a connected tree on the reduced network, both measured in scalar multiplications. Restoring the fixed absorptions to an optimal connected reduced tree gives a connected tree on the original network of cost $F=K+F_{\rm red}^\star$. It uses at most $K$ more multiplications than the best connected tree on that network, i.e., $F-K\le F^\star\le F$.
\end{theorem}

\begin{proof}
We follow the proof of Theorem~\ref{thm:supp-unbounded-reduction} and need only check that $T'$ remains connected. Since $T$ is connected, the leaves below each node form a connected set. A set containing $B$ stays connected after absorption. In a set containing $A$ but not $B$, $A$ has at most one neighbor in the set, since $B$ is one of its at most two distinct neighbors. Removing $A$ therefore cannot disconnect the remaining tensors. Thus the two child sets at each fork of $T'$ are still joined by a bond.
\end{proof}

In each case, if we find the best tree on the reduced network, the best tree in the same class on the original network can save at most $K$ more multiplications. When $K\ll F$, the difference is negligible compared with the full contraction cost. On the $24\times24$ square PEPS, for example, connected reduction takes the network from 576 to 572 tensors at a cost of $K=1{,}024$ multiplications, whereas the best complete tree we found costs about $6.2\times10^{18}$ multiplications. On the cubic PEPS no pair qualifies for connected reduction, so $K=0$. For Zuchongzhi-83 at $c=32$, connected reduction takes the network from $1{,}139$ to 990 tensors. The 149 fixed contractions cost $K=2{,}696$ multiplications in total, compared with about $4.7\times10^{26}$ for the best complete tree we found.

\section{PEPS Sweep Order}\label{sec:supp-peps-sweep}

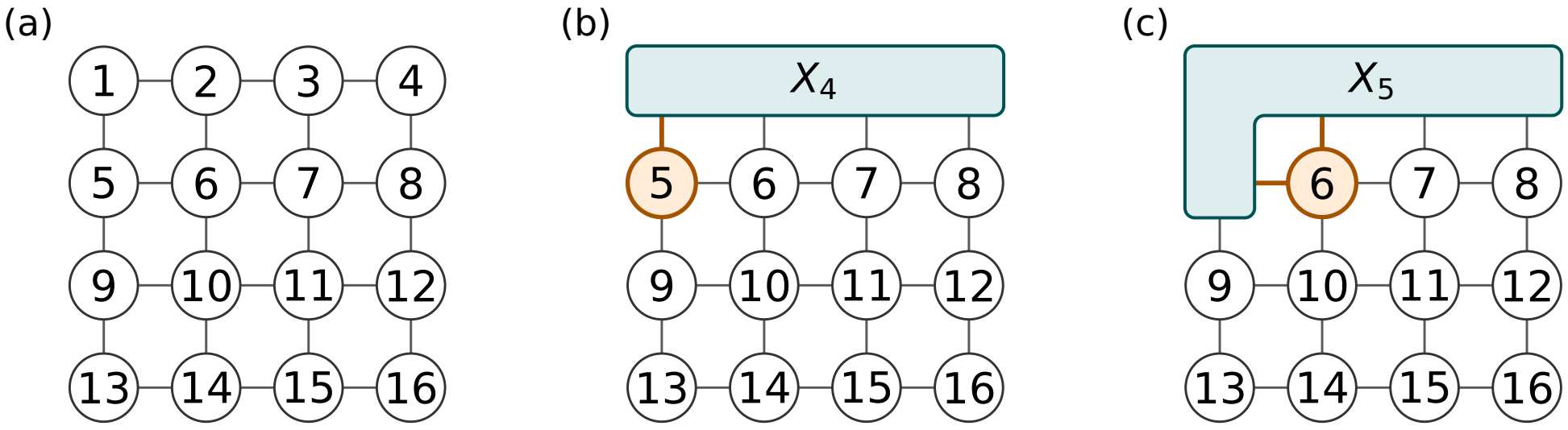
\begin{figure}[htbp]
    \centering
    \begin{tikzpicture}[
        x=8.4mm,y=-8.4mm,
        site/.style={circle,draw=black!80,fill=white,line width=.55pt,minimum size=5.6mm,inner sep=0pt,font=\small},
        incoming/.style={site,draw=orange!65!black,fill=orange!16,line width=1.0pt},
        shared/.style={draw=orange!65!black,line width=1.1pt},
        accumulated/.style={draw=teal!65!black,fill=teal!13,line width=.75pt,rounded corners=2.3pt},
        bond/.style={draw=black!65,line width=.55pt}
    ]
    \foreach \last/\offset/\panel in {0/0/a,4/5.45/b,5/10.9/c}{
        \begin{scope}[shift={(\offset,0)}]
        \node[figure panel,anchor=east,inner sep=0pt] at (-.48,-.55) {(\panel)};
        \foreach \i in {0,1,2,3}{
            \draw[bond] (\i,0) -- (\i,3);
            \draw[bond] (0,\i) -- (3,\i);
        }
        \ifnum\last=4\relax
            \draw[shared] (0,0) -- (0,1);
            \path[accumulated] (-.34,-.34) rectangle (3.34,.34);
        \fi
        \ifnum\last=5\relax
            \draw[shared] (1,0) -- (1,1) -- (0,1);
            \path[accumulated] (-.34,-.34) -- (3.34,-.34) -- (3.34,.34) -- (.34,.34) -- (.34,1.34) -- (-.34,1.34) -- cycle;
        \fi
        \ifnum\last>0\relax
            \node[inner sep=0pt] at (1.5,0) {$\nestfigvar{X}_{\nestfigupright{\last}}$};
        \fi
        \foreach \row in {0,1,2,3}{
            \foreach \col in {0,1,2,3}{
                \pgfmathtruncatemacro{\siteid}{1+\col+4*\row}
                \ifnum\siteid>\last\relax
                    \def\sitestyle{site}
                    \ifnum\last>0\relax
                        \ifnum\siteid=\numexpr\last+1\relax \def\sitestyle{incoming}\fi
                    \fi
                    \node[\sitestyle] at (\col,\row) {\siteid};
                \fi
            }
        }
        \end{scope}
    }
    \end{tikzpicture}
    \caption{Sweep on a $4\times4$ square PEPS. (a) Site numbers in sweep order. (b) Site 5 joins the first-row tensor $X_4$ through its bond to site 1. (c) Site 6 joins $X_5$ through its bonds to sites 2 and 5. The highlighted bonds are summed in each step.}
    \label{fig:supp-peps-sweep}
\end{figure}

Place the PEPS tensors on the open lattice $\{1,\ldots,L\}^d$ with nearest-neighbor bonds. On the square lattice we visit the sites in lexicographic order by $(y,x)$, taking the rows $y$ in increasing order and traversing each row from column $x=1$ to $L$. On the cubic lattice we sort by $(z,y,x)$, completing each layer $z$ before moving to the next. Numbering the sites in this order gives
\begin{equation}\label{eq:supp-peps-site-order}
    j(x,y)=x+L(y-1),\qquad
    j(x,y,z)=x+L(y-1)+L^2(z-1).
\end{equation}
Let $A_j$ be the tensor at site $j$ and set $X_1=A_1$. For $j=2,\ldots,L^d$, form $X_j$ by contracting $A_j$ with $X_{j-1}$ over every bond to a lower-numbered site. The first site of each new row or layer is absorbed into the same accumulated tensor, as illustrated in Fig.~\ref{fig:supp-peps-sweep}. Table~\ref{tab:supp-peps-sweep} reports the contraction cost ($\log_{10}F$) and the size of the largest intermediate tensor ($\log_{10}S_{\max}$) for this sweep on each benchmark lattice.

\begin{table}[htbp]
    \centering
    \caption{PEPS sweep-order results. We report the base-ten logarithms of the scalar multiplication count $F$ and the number of elements $S_{\max}$ in the largest intermediate tensor.}
    \label{tab:supp-peps-sweep}
    \begin{tabular}{rrr@{\qquad}rrr}
        \toprule
        \multicolumn{3}{c}{Square PEPS ($\chi=4$)} & \multicolumn{3}{c}{Cubic PEPS ($\chi=2$)} \\
        \cmidrule(lr){1-3}\cmidrule(lr){4-6}
        $L$ & $\log_{10}F$ & $\log_{10}S_{\max}$ & $L$ & $\log_{10}F$ & $\log_{10}S_{\max}$ \\
        \midrule
        24 & 18.950481 & 15.051500 & 6 & 15.781442 & 12.944290 \\
        28 & 21.502263 & 17.459740 & 7 & 20.258918 & 17.158710 \\
        32 & 24.033659 & 19.867980 & 8 & 25.294858 & 21.975190 \\
        36 & 26.549746 & 22.276220 & 9 & 30.901561 & 27.393730 \\
        40 & 29.053911 & 24.684460 & 10 & 37.086787 & 33.414330 \\
        \bottomrule
    \end{tabular}
\end{table}

\begin{figure}[htbp]
    \centering
    \includegraphics[width=\linewidth]{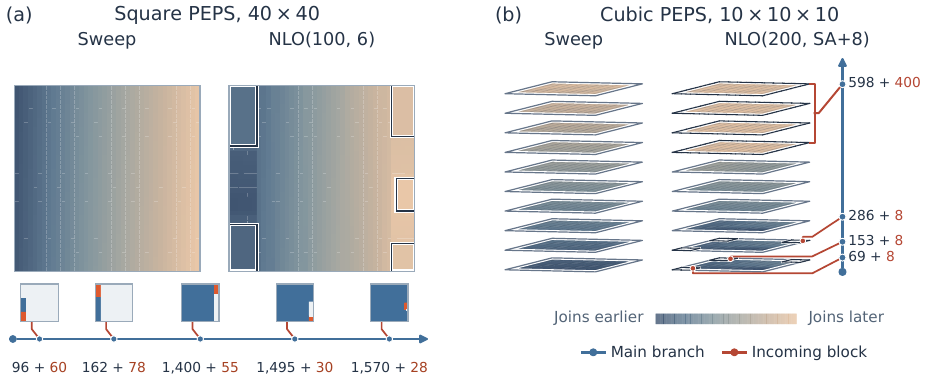}
    \caption{Sweep and NLO paths on (a) the $40\times40$ square PEPS and (b) the $10\times10\times10$ cubic PEPS. Each NLO tree is the lowest-cost tree from 96 Random starts. For Sweep and NLO, respectively, the costs $\log_{10}F$ are $29.05$ and $28.96$ in (a) and $37.09$ and $36.76$ in (b). From the root, we follow the child containing more sites at each fork to identify the main branch. Sites are colored from dark to light in the order they join it. Along each NLO arrow, $m+n$ marks a merge in which an $n$-site block joins the $m$-site main branch, shown for $n>2$. The snapshots in (a) and red lines in (b) identify the incoming blocks on the lattice.}
    \label{fig:supp-peps-paths}
\end{figure}

Fig.~\ref{fig:supp-peps-paths} compares the sweep with the paths found by NLO on the largest square and cubic PEPS. On the square lattice, NLO assembles blocks along the left and right edges but still adds sites mostly one at a time through the middle. On the cubic lattice, NLO contracts the four upper layers into a single 400-site tensor before joining it to the 598-site tensor below.

\section{Algorithmic Details of LO and NLO}\label{sec:supp-lo-nlo}

\subsection{Randomized local optimization}\label{sec:supp-randomized-sampling}

The exact solver uses dynamic programming to find a minimum-cost tree for the tensors on
the window frontier~\cite{supp-pfeifer14}. Contracting a given subset of these tensors leaves
the same indices in any order, so only the cheapest tree for that subset is needed later.
Let $F(S)$ be the minimum number of multiplications needed to contract the inputs in $S$
to one tensor. We set $F(S)=0$ for a single input and process larger subsets in order of
increasing size. For a given split of $S$ into two nonempty parts $A$ and $B$, the final
step contracts the tensor formed from $A$ with the tensor formed from $B$. If this step
takes $q$ multiplications, the cheapest tree with this split costs $F(A)+F(B)+q$.
We compare these counts over all admissible splits (Sec.~\ref{sec:supp-outer-products})
and record the smallest as $F(S)$, together with a split that achieves it.
For the full set of inputs, the stored splits specify a minimum-cost window tree.

In randomized LO, we also want to explore trees whose costs are close to the minimum.
Let ${\cal T}_W$ be the set of contraction trees for a local window
$W$, and let $C(T)$ be the logarithmic contraction cost of $T\in{\cal T}_W$. An
idealized way to introduce randomness is to assign each complete tree a
randomized score
\begin{equation}
	\widetilde C(T) = C(T) - U_T(0,\epsilon),
\end{equation}
and choose the tree with the smallest randomized score. Here $U_T(0,\epsilon)$
is an independent uniform random variable in logarithmic cost units. Under this
complete-tree rule, only trees within $\epsilon$ of the minimum logarithmic cost
can be selected. Any tree less than $\epsilon$ above that minimum has a nonzero
chance of selection.

Assigning an independent perturbation to every complete tree would require enumerating
those trees. Instead, we keep the subset recursion of the exact solver and perturb the score
of each candidate split before selecting the one to retain for that subset.
For a candidate split $S=A\cup B$, the pre-perturbation
score is
		\begin{equation}
			D_{A,B}(S)=
			\mathrm{LSE}_{10}\!\left(
				\widehat C(A),
				\widehat C(B),
				C_{\rm this}(A,B)
			\right),
		\end{equation}
where $\widehat C(A)$ and $\widehat C(B)$ are the randomized scores stored for
the selected child subtrees, $C_{\rm this}(A,B)$ is the logarithmic cost of
contracting the two child tensors, and $\mathrm{LSE}_{10}$ denotes the base-10
log-domain sum:
\begin{equation}
	\mathrm{LSE}_{10}(x,y,z)=\log_{10}(10^x+10^y+10^z).
\end{equation}
The randomized score for this split is
\begin{equation}
	\widehat C_{A,B}(S) = D_{A,B}(S) - U(0,\epsilon).
\end{equation}
For each subset $S$, we retain the split with the smallest score and store that
score as $\widehat C(S)$.

\subsection{Window selection}\label{sec:supp-window-selection}

To select a window in LO or NLO, we first choose its root. Let $N$ be the target window size, capped at the number of leaves in the tree being optimized. For an inner LO update, these leaves are the effective inputs of the outer window. For $N\ge3$, we sample the root uniformly from internal nodes with at least $\max\{3,\lfloor4N/5\rfloor\}$ descendant leaves, so that the selected subtree can supply a window close to the target size.

We can alternatively use branch balance to choose the window root. In our experience, most merges in well-optimized trees join subtrees with markedly different numbers of leaves. This tendency toward unbalanced merges was also confirmed by Huang et al.~\cite{supp-Alibaba} in their random-circuit simulations, where a large intermediate tensor repeatedly absorbed the outputs of small branches along the \emph{stem} of the contraction tree. We therefore treat a merge between similarly sized branches as a sign that this part of the tree may still be poorly optimized. To revisit such merges more often, we assign each eligible root the sampling weight $4LR/(L+R)^2$, where $L$ and $R$ count all leaves in the left and right subtrees, respectively.

\subsection{Window expansion}\label{sec:supp-window-expansion}

The root fixes the output tensor of the window. To determine its inputs, we start with the root alone on the frontier. At each expansion, we choose an internal frontier node uniformly and replace it with its two children. Each expansion adds one frontier node. We stop when the frontier contains $N$ nodes or none can be expanded. The tensors at the final frontier are the inputs to the window optimization.

We can alternatively favor expensive contractions when expanding the window. Reoptimizing an expensive contraction may save more scalar multiplications than reoptimizing a cheap one, making better use of each window update. We therefore sample an internal frontier node $v$ with weight $f_v$, the number of scalar multiplications needed to contract its two children, or with weight $\log_{10} f_v$ for a weaker preference.

\subsection{Acceptance of NLO window updates}\label{sec:supp-nlo-acceptance}

After the inner solver returns a candidate tree for the selected window, we decide
whether to replace the current window tree. Let $C_{\rm old}$ and $C_{\rm new}$ denote
the base-10 logarithms of the total contraction cost before and after the proposed
replacement. We accept the candidate when
\begin{equation}
	C_{\rm new} \leq C_{\rm old} + u, \qquad u\sim\mathrm{Uniform}(0,\epsilon).
\end{equation}
We use $\epsilon=0.01$ in the benchmarks. The rule accepts every candidate of equal
or lower cost. For a higher-cost candidate, the acceptance probability falls linearly
to zero as $C_{\rm new}-C_{\rm old}$ increases from zero to $\epsilon$, allowing the
outer search to move between trees of nearly equal cost.

\subsection{Outer products}\label{sec:supp-outer-products}

For a connected network, we can allow outer products and search over general contraction
trees, or exclude them and search only over connected contraction trees
(Definition~\ref{def:supp-tree-classes}). In the paired LO, NLO, and SA benchmarks, we
exclude outer products to limit the number of candidate merges. LO considers a split only
if a bond joins its two parts, and NLO applies the same rule when building a new window
tree. SA rejects any rotation that would introduce an outer product but still counts it
as an attempt. For a disconnected network, we optimize each component under the same
restriction and take the outer product of the component outputs at the end.

\section{Simulated Annealing}\label{sec:supp-sa}

Our simulated-annealing (SA) optimizer changes a contraction tree through three-subtree rotations. At each attempt, it samples uniformly an edge joining two internal nodes. The lower node contracts subtrees $A$ and $B$, and the upper node contracts their result with subtree $C$. To propose a rotation, we choose $A$ or $B$ with equal probability and contract the chosen subtree with $C$ first. The internal structures of $A$, $B$, and $C$ are left unchanged. We test the proposed order for connectivity as described in Sec.~\ref{sec:supp-outer-products}.

Only two binary contractions change in such a move. In the notation of Fig.~\ref{fig:sa-update-cooling}(a) of the main text, their scalar-multiplication counts are $f_a$ and $f_b$ before the rotation and $f_{a'}$ and $f_{b'}$ after it. We use the local logarithmic cost difference
\begin{equation}
    \Delta E=\log_{10}(f_{a'}+f_{b'})-\log_{10}(f_a+f_b)
\end{equation}
in the Metropolis-type acceptance rule
\begin{equation}
    p_{\rm acc}=\min\{1,\exp(-\Delta E/T)\}.
    \label{eq:supp-sa-acceptance}
\end{equation}

After $K_{\rm h}$ rotation attempts at $T_{\rm h}$, we cool to $T_{\rm l}$ over
$K_{\rm c}$ attempts, lowering the temperature by the same fraction at each attempt.
We then make $K_{\rm l}$ further attempts at $T_{\rm l}$, with $K_{\rm l}=0$ if
the final stage is omitted.
Each stage starts from the terminal tree of the preceding stage. In the main benchmarks, we return the tree with the lowest total cost $F$ seen during the final stage.

\subsection{Rapid cost relaxation and slower redistribution}\label{sec:supp-sa-relaxation}

On the $24\times24$ square PEPS, slow cooling produced a narrower distribution of final costs than fast cooling, but it did not reach the lowest costs found by fast cooling (Fig.~\ref{fig:sa-update-cooling}(b) of the main text). To study this difference, we lower the temperature of the same warmup trees directly from $T=1$ to $0.5$ and hold it there.
We use a short hold at $T=0.5$ to represent fast cooling, which leaves the tree little time to rearrange in this temperature range. We use a long hold to represent slow cooling, which allows many more rotation attempts in the same range. The narrowing seen under slow cooling suggests that the cost distribution may change shape during the hold at $T=0.5$, even before cooling resumes. We therefore track the distribution of current costs from the start of the hold.

We reuse the 96 random-start trees from Fig.~\ref{fig:sa-update-cooling}(b) of the main text, each warmed up for $300\times10^6$ attempts at $T=1$. From each tree, we vary the hold from zero to $200\times10^6$ rotation attempts, then cool to $T=0.05$ in $10^6$ attempts. We use the same cooling seed for all hold lengths from a given tree and compare the costs immediately after cooling.

\begin{figure}[htbp]
    \centering
    \includegraphics[width=\linewidth]{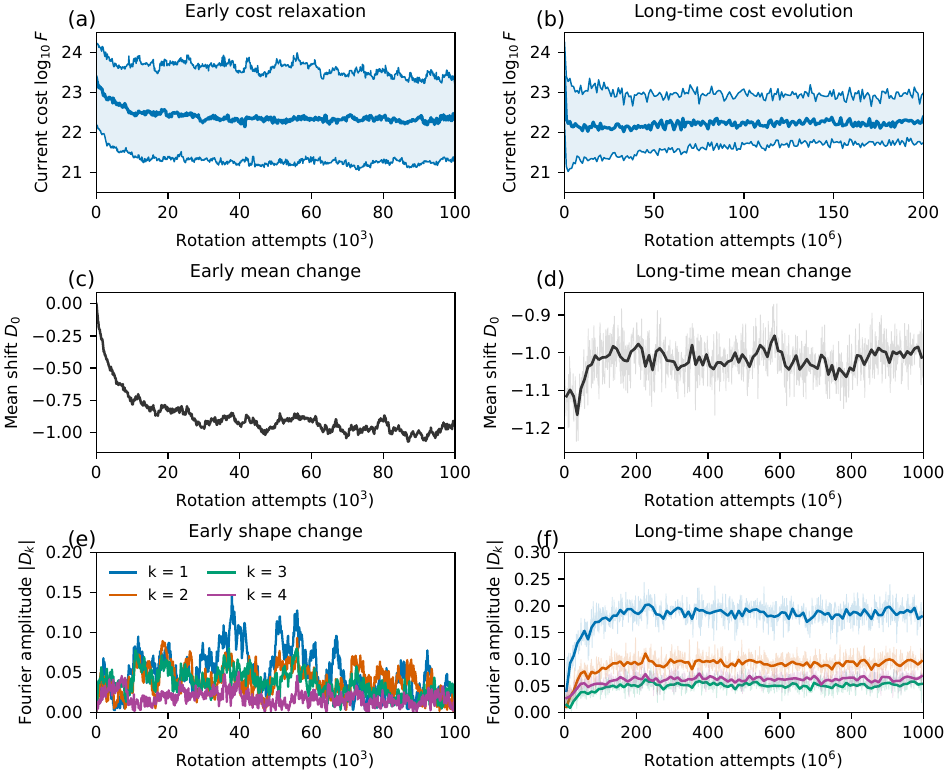}
    \caption{For the 96 warmup trees of the $24\times24$ square PEPS in Fig.~\ref{fig:sa-update-cooling}(b) of the main text, the two columns show the early (left) and long-time (right) evolution at $T=0.5$. Panels (a) and (b) show the median $\log_{10}F$, with shading between the 10th and 90th percentiles. Panels (c) and (d) show the change $D_0$ in the mean $\log_{10}F$ since warmup, while panels (e) and (f) track changes in the shape of the distribution through the Fourier amplitudes $|D_1|,\ldots,|D_4|$.}
    \label{fig:supp-sa-fixed-temperature}
\end{figure}

The current cost falls rapidly after the temperature change (Fig.~\ref{fig:supp-sa-fixed-temperature}(a)). The median $\log_{10}F$ decreases from 23.380 to 22.486 after 10,000 attempts and to 22.318 after 50,000 attempts. Much later, the median fluctuates near 22.3, while p10 rises from 21.233 at $10\times10^6$ attempts to 21.745 at $200\times10^6$ attempts (Fig.~\ref{fig:supp-sa-fixed-temperature}(b)). We thus identify two distinct relaxation time scales after the temperature drop. The typical contraction cost falls rapidly, whereas the distribution of costs across runs continues to change shape long after the median has leveled off.

This separation of time scales can also be seen in the evolution of the Fourier coefficients of the cost distribution. At each attempt count $t$, we sort the current $\log_{10}F$ values of the $R=96$ runs as $x_{(0)}(t)\leq\cdots\leq x_{(R-1)}(t)$. We subtract the warmup cost at each rank and take the Fourier transform of the differences over the ranks,
\begin{equation}
    d_j(t)=x_{(j)}(t)-x_{(j)}(0),\qquad
    D_k(t)=\frac{1}{R}\sum_{j=0}^{R-1}d_j(t)e^{-2\pi i k j/R}.
    \label{eq:supp-sa-sorted-fourier}
\end{equation}
The zero mode $D_0$ measures the change in the mean $\log_{10}F$. Like the median, the mean falls mainly within the first $10^4$--$10^5$ attempts (Fig.~\ref{fig:supp-sa-fixed-temperature}(c,\,d)). A uniform shift leaves the nonzero modes unchanged, so they track changes in shape. The first four amplitudes $|D_k|$ continue to evolve until roughly $10^8$ attempts and then fluctuate around similar levels out to $10^9$ attempts (Fig.~\ref{fig:supp-sa-fixed-temperature}(e,\,f)).

\begin{figure}[!htbp]
    \centering
    \includegraphics{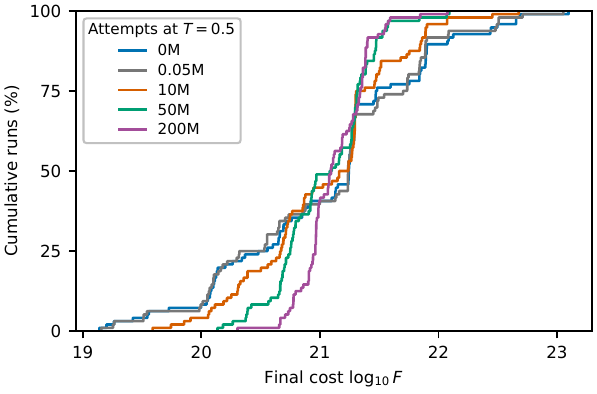}
    \caption{Final cost distributions for the same 96 square-PEPS trees as in Fig.~\ref{fig:supp-sa-fixed-temperature}. Each curve shows a different number of attempts at $T=0.5$ before the same $10^6$-attempt cooling from $0.5$ to $0.05$. Zero denotes cooling directly from the $T=1$ warmup trees. We use the current cost at the end of cooling, without a low-temperature hold or best-tree selection.}
    \label{fig:supp-sa-after-cooling}
\end{figure}

These two time scales suggest an explanation for the contrast between fast and slow cooling in Fig.~\ref{fig:sa-update-cooling}(b) of the main text. During fast cooling, local rearrangements can lower the cost while the ensemble of trees still reflects its high-temperature preparation, as in partial equilibration~\cite{supp-cugliandolo1997partial}. Slow cooling gives the trees more time to redistribute at intermediate temperatures. This theory leads naturally to the hypothesis that, for this PEPS, fast cooling from the $T=1$ equilibrium ensemble yields a broad distribution of final costs that includes the lowest values we observe, whereas the same fast cooling from the $T=0.5$ equilibrium ensemble yields a narrower distribution that does not reach those values. To test this hypothesis, we vary the duration of the $T=0.5$ hold before the same fast cooling to $T=0.05$. With no hold, we cool the $T=1$ warmup trees directly. A long hold instead lets the trees approach the $T=0.5$ equilibrium distribution before cooling begins. As Fig.~\ref{fig:supp-sa-after-cooling} shows, the final costs cluster more tightly and the low-cost tail recedes as the hold lengthens, just as predicted.

\begin{figure}[!htbp]
    \centering
    \includegraphics[width=\linewidth]{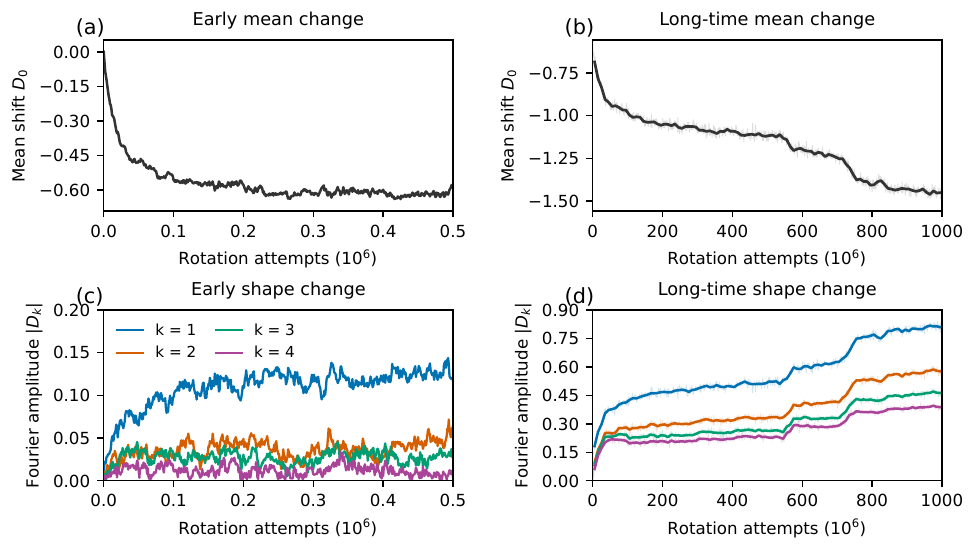}
    \caption{For the Zuchongzhi-83 circuit with $c=32$, we warmed up 96 Random initial trees at $T=1$ for $5\times10^8$ attempts each. The left and right columns show their subsequent evolution at $T=0.5$ on short and long time scales, respectively. Panels (a) and (b) show the change $D_0$ in the mean $\log_{10}F$ since warmup, while panels (c) and (d) track changes in the shape of the distribution through the Fourier amplitudes $|D_1|,\ldots,|D_4|$.}
    \label{fig:supp-sa-sorted-fourier-zuchongzhi}
\end{figure}

We also found this separation of time scales in the Zuchongzhi-83 circuit with $c=32$ (Fig.~\ref{fig:supp-sa-sorted-fourier-zuchongzhi}). After we lowered the temperature from $T=1$ to $0.5$, the median $\log_{10}F$ fell from 28.660 to 28.212 within the first $10^5$ rotation attempts, whereas the first four nonzero Fourier modes continued to evolve over $10^7$--$10^9$ attempts. Here the slower relaxation mainly affected the high-cost tail. Between $10^5$ and $10^9$ attempts, the 90th percentile fell from 31.241 to 28.863, while the median fell only slightly further, to 28.142.

\section{Forest Local Optimization}\label{sec:supp-forest-lo}

Independent runs of randomized LO can find trees with different costs from the same starting tree. We use the name Forest-LO for our implementation of Cotengra's forest optimization strategy\footnote{Cotengra documentation, \href{https://cotengra.readthedocs.io/en/latest/trees.html}{``Tree Surgery''}.}. After each round of LO, we keep the lower-cost trees and continue the search from copies of them.

In Forest-LO, the population contains eight trees. We initialize them as copies of the same input tree, each with its own random-number stream. We then update the population as follows:
\begin{enumerate}
    \item Apply 10,000 randomized $\mathrm{LO}(16)$ updates to each tree using the rule in Sec.~\ref{sec:supp-randomized-sampling} with $\epsilon=0.01$.
    \item Rank the eight resulting trees by their current total contraction cost. Retain the four lowest-cost trees and make two copies of each to form the next population. Each copy continues with a new random-number stream.
    \item Run 15 generations in total. Keep a separate record of the best tree encountered at any update across all copies, which supplies the reported result.
\end{enumerate}

After 15 generations, each surviving lineage has undergone 150,000 LO updates, and the eight copies have made 1,200,000 updates in total. In the comparison in Sec.~\ref{sect:forest-relation} of the main text, single-tree LO makes 150,000 updates from each of the same initial trees.

\section{From a Contraction Tree to an Execution Plan}\label{sec:supp-execution-plan}

A contraction tree specifies which tensors to contract together, but it does not fully determine an execution plan. For a given tree the number of scalar multiplications is fixed, whereas the number of permutation copies depends on the index orders of the tensors. Even two plans that make the same copies can have different peak memory requirements because the order of operations determines which tensors must be stored at the same time. We therefore construct the plan in two steps. First we choose how to perform each contraction, aiming to copy as few tensor elements as possible. We then schedule the required copies and contractions to minimize peak storage.

\subsection{Choosing how to perform each contraction}\label{sec:supp-plan-contractions}

We perform each binary contraction as a matrix multiplication. At an internal node $v$, the indices shared by its two child tensors form the common dimension of the matrices; the remaining indices belong to the output tensor. To carry out this multiplication, we must still specify the following:
\begin{enumerate}
\item \emph{Index order of the tensor at $v$.} For a tensor with $r$ indices, $\sigma_v=(i_1,\ldots,i_r)$ specifies which index labels each successive dimension of its array. At a leaf we start from the stored order; at an internal node we choose the order produced by the multiplication.
\item \emph{Left and right operands.} Either child of $v$ can serve as the left operand. The matrix product places the retained indices of the left operand before those of the right.
\item \emph{Input permutations.} For each operand we choose the order of its retained indices and the order of its summed indices. Both operands must use the same order for the summed indices. If we can read the input as the required matrix without moving its elements, we use it directly; otherwise we copy it into the required order.
\end{enumerate}
The output order that costs the least to produce at $v$ may require an extra copy at its parent. We therefore keep several possible output orders at $v$, together with the cost of producing each one.

We build a table $\mathcal L_v$ at each node, working from the leaves to the root. Each entry records
\begin{enumerate}
\item the index order of the output tensor at $v$;
\item the total number of elements copied for permutations in the subtree rooted at $v$; and
\item the operations that achieve this cost: the choice of left operand and the input permutations at every contraction in that subtree.
\end{enumerate}
Plans that produce the same output order present the same input to the parent, so we keep only the cheapest of them. At a leaf there is just one entry: the stored index order, omitting indices of dimension one, with no operations and zero copy cost.

At an internal node, we already have the tables $\mathcal L_A=\{A_i\}$ and $\mathcal L_B=\{B_j\}$ of its two child tensors $A$ and $B$. Let $H$ be their shared indices, which this contraction sums over, and let $R_A$ and $R_B$ be the retained indices from $A$ and $B$, respectively. Building the parent table has two parts. We first prune the possible output orders by choosing a few orders for $R_A$ and $R_B$. We then use dynamic programming to find the cheapest way to produce each resulting output order from the two child tables.

For a child plan $P$, write $c(P)$ for its cumulative copy cost and $\sigma(P)$ for its output index order. The restriction $\sigma(P)|_{R_A}$ lists only the indices in $R_A$, in the order in which they appear in $\sigma(P)$. We choose candidate orders for $R_A$ as follows:
\begin{enumerate}
\item \emph{Use the cheapest child plan.} Choose an entry $A_i$ with the smallest $c(A_i)$ and include $\sigma(A_i)|_{R_A}$.
\item \emph{Look for inputs that need no copy.} Among the entries for $A$, consider those that can supply a matrix for the present contraction without a copy. Group them by the order of their retained indices and take the cheapest entry in each group. Include the orders from the two cheapest groups, or from all such groups if there are fewer than two.
\item \emph{Look ahead to where each retained index is summed.} List first the indices of $R_A$ that remain in the final output. Then visit the ancestors of $v$ from the root down to the parent of $v$. At each ancestor, append the indices of $R_A$ that are summed there.

To order indices within each of these groups, we use the input tree to define a reference order at every node. A leaf uses its stored index order. At an internal node, delete the shared indices from both children's reference orders, then concatenate the two remaining lists in the child order recorded in the input tree. For the final-output group we use the root's reference order; for indices summed at the same ancestor we use the reference order of that ancestor's first child.
\end{enumerate}
In the first two rules we break ties by first appearance in the child table. After removing duplicates we obtain at most four orders $I_1,\ldots,I_p$ for $R_A$. Applying the same rules to $B$ gives the orders $J_1,\ldots,J_q$ for $R_B$.

For each pair $(I_\ell,J_m)$ we seek the cheapest way to produce each of the two output orders $I_\ell J_m$ and $J_m I_\ell$, where juxtaposition means concatenation. These orders specify how the retained indices appear in the product, but they do not prescribe the plans for the children. We therefore compare every pair of entries $A_i,B_j$ in the child tables. With $A$ on the left and the summed indices in a common order $K$, the total copy cost is
\[
 E_{ij\ell m}(K)=c(A_i)+c(B_j)+\delta(A_i;I_\ell,K)+\delta(B_j;K,J_m).
\]
The first two terms are the costs already incurred in the child subtrees. The last two count any copies needed at $v$: $\delta(P;U,V)$ is zero if the tensor from $P$ can be read directly as a matrix with row indices $U$ and column indices $V$ in the specified orders, and is the number of elements in that tensor otherwise.

Only two choices of $K$ need be tested for each pair of child plans. If $K$ matches neither child's order of the shared indices, both tensors must be copied; using either child's order can cost no more. The minimum for the pair $(I_\ell,J_m)$ is thus
\[
 C_{\ell m}=
 \min_{\substack{A_i\in\mathcal L_A\\ B_j\in\mathcal L_B}}
 \ \min_{K\in\{\sigma(A_i)|_H,\,\sigma(B_j)|_H\}} E_{ij\ell m}(K).
\]
Putting $A$ on the left produces $I_\ell J_m$. Putting $B$ on the left produces $J_m I_\ell$ at the same cost because both input matrices can be transposed without copying. For each output order we record the least cost found and the choices that attain it: the two child plans, $K$, and the left operand. These choices determine the input permutations at $v$. After testing all pairs $(I_\ell,J_m)$, we have the complete table $\mathcal L_v$.

For the scalar contractions studied here, the root has only one output order, the empty sequence. Its entry therefore gives the lowest total copy cost among the plans considered and specifies how to perform every contraction in the tree.

\subsection{Scheduling permutations and contractions}\label{sec:supp-plan-schedule}

Choosing the left operand of a multiplication does not determine which of its two inputs should be computed first. A tensor produced on one branch may have to stay in memory while operations on another branch are performed. A required permutation copy also has some freedom in timing: it can be made any time after its input is available and before the multiplication that uses it. We represent each such copy by a separate node on the edge from the producer to the consuming multiplication. A permutation that only changes the view needs no copy node. Inserting these nodes leaves the dependencies in the form of a tree.

For a sequential schedule $\pi$ that respects these dependencies, let $L_\pi(t)$ be the number of tensor elements in memory during operation $t$. A permutation copy requires storage for both the original tensor and its reordered copy. Once the copy is complete, the original intermediate can be released. A multiplication requires storage for both inputs and the output. In either case, $L_\pi(t)$ also includes tensors on other branches that are waiting to be used. We load input tensors as needed and keep each intermediate in memory until its last use.

We use the tree-scheduling algorithm of Kayaaslan et al.~\cite{supp-Kayaaslan2018} to find a schedule attaining $P_{\min}=\min_\pi\max_t L_\pi(t)$. Combining this schedule with the operations chosen at each node in Sec.~\ref{sec:supp-plan-contractions}, we obtain a complete execution plan for the contraction tree.

\section{Large-window convergence}\label{sec:supp-large-convergence}

\begin{figure}[htbp]
    \centering
    \includegraphics[width=\textwidth]{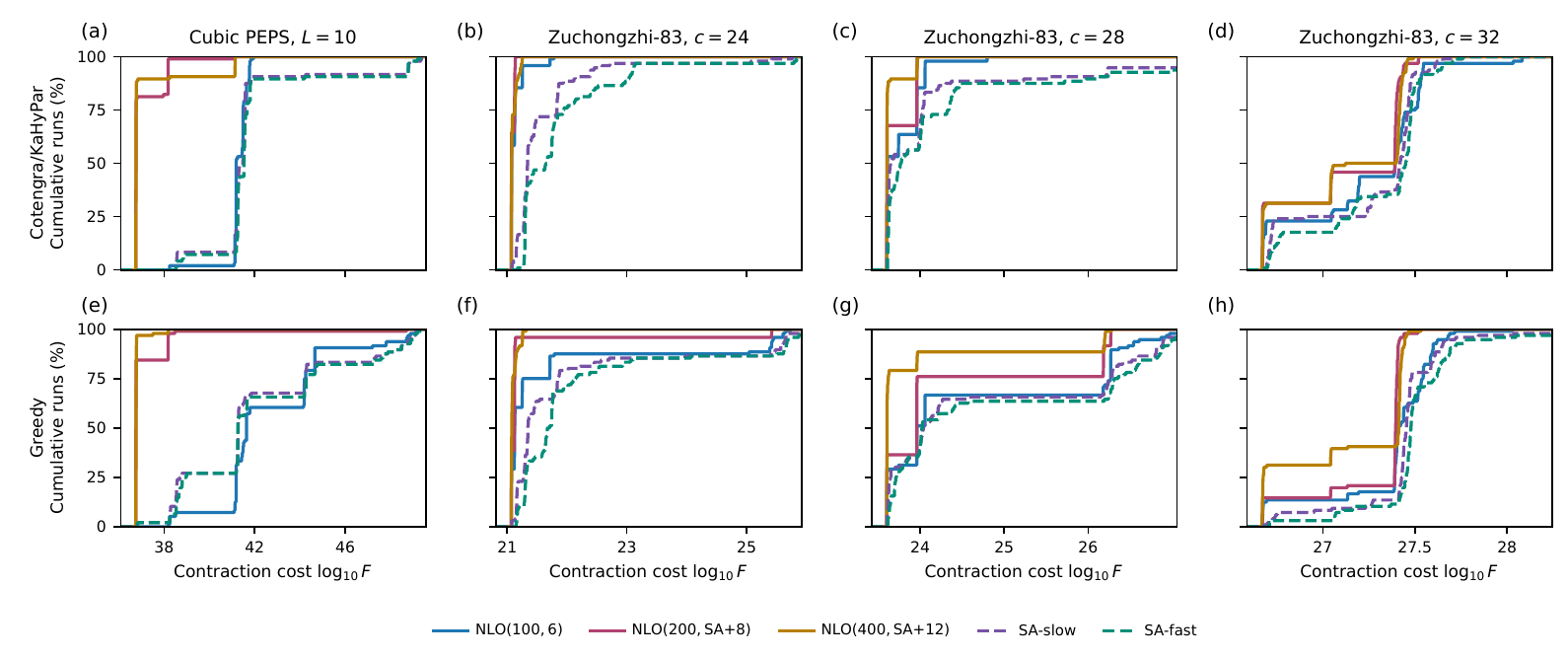}
    \caption{Cumulative contraction-cost distributions from 96 paired Cotengra/KaHyPar (top) or Greedy (bottom) initial trees per network. Each column uses the same horizontal range as the corresponding Random-start panel in the main text. Runs outside the displayed range remain in the denominator.}
    \label{fig:supp-large-convergence}
\end{figure}

Fig.~\ref{fig:supp-large-convergence} shows the two initial-tree families that complement the Random starts in Fig.~\ref{fig:converge}(a--d) of the main text. Each method starts from the same tree for a given network, initialization, and seed. For 200-leaf windows we use the protocol in Sec.~\ref{sec:supp-schedules}. For 400-leaf windows we build each candidate at random, attempt $4\times10^6$ SA rotations at $T=1$, and then apply 2,000 $\mathrm{LO}(12)$ updates.

\section{From a contraction-tree edge to a circuit cut}\label{sec:supp-circuit-cuts}

The clusters in Fig.~\ref{fig:pattern-locking} of the main text were formed from tree distances alone. To see which gates each tree groups together, we find an edge that divides the leaves as evenly as possible. For a reduced circuit with $n$ input tensors, we maximize $\min(|S|,n-|S|)$, where $S$ is the set of leaves on one side. Each gate is assigned to the same group as the reduced tensor that contains it. This defines a partition of the tensors in the original network.

To visualize this partition, we place each two-qubit gate at the midpoint between its two qubits on the chip and use its circuit cycle as the time coordinate. A reduced tensor containing several such gates is plotted at their mean position. This gives 300 tensor positions on Sycamore and 990 on Zuchongzhi. For each cluster, we fit a plane to the tensor partitions to visualize their common boundary. We use logistic regression with a linear predictor in the chip coordinates $x,y$ and the circuit cycle $t$, giving each reduced tensor equal weight. The fitted boundary is the plane where the two sides are equally probable.

\begin{figure}[htbp]
    \centering
    \includegraphics[width=0.495\linewidth]{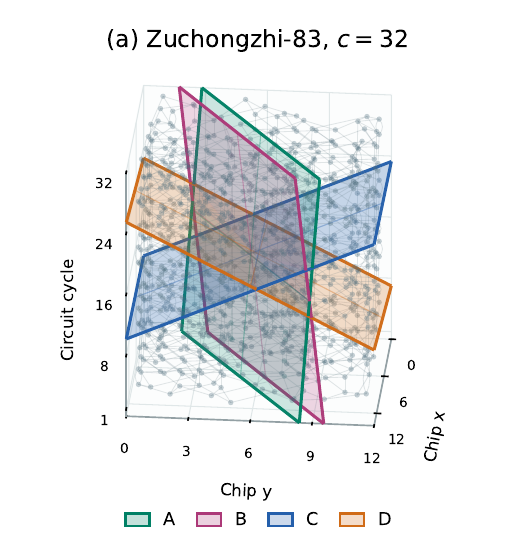}\hfill
    \includegraphics[width=0.495\linewidth]{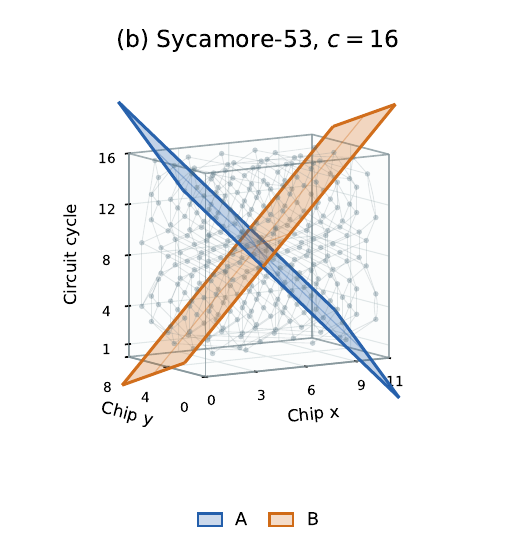}
    \caption{Circuit cuts for the clusters in Fig.~\ref{fig:pattern-locking} of the main text. Points and lines denote reduced tensors and their internal bonds. (a) Zuchongzhi-83, $c=32$ (990 tensors): the spatial cuts A and B nearly coincide near the middle of the circuit, whereas the time cuts C and D cross. (b) Sycamore-53, $c=16$ (300 tensors): A and B tilt in opposite directions. The rectangles extend beyond the circuit frame to show their orientations.}
    \label{fig:supp-circuit-cut-planes}
\end{figure}

On Zuchongzhi, the space cuts (A and B) and the time cuts (C and D) differ in how they divide the qubit lines. Every tree in A or B has an edge with at least 32 complete qubit lines on each side. In C and D, every edge leaves at least one side with at most two complete lines. Fig.~\ref{fig:supp-circuit-cut-planes}(a) shows how the groups differ within each family. Along increasing chip row $y$, the fitted time cut moves later in C but earlier in D. The two spatial planes are much closer together: at fixed $x$, their boundary shifts by only $+0.031$ and $-0.043$ chip-row units per circuit cycle in A and B, respectively. The planes agree with 94.4\%, 94.5\%, 93.9\%, and 94.1\% of the tree--tensor assignments in A through D, respectively.

On Sycamore the two fitted planes cross (Fig.~\ref{fig:supp-circuit-cut-planes}(b)). At fixed chip row $y$, moving one unit to the right shifts the fitted cut 1.40 cycles earlier in A but 1.47 cycles later in B. Thus the earlier branch extends farther into the circuit on the left in A and on the right in B. The fitted sides agree with 90.6\% and 91.9\% of the individual tree--tensor assignments, respectively.

\section{Contraction time and memory on a GPU}\label{sec:supp-gpu}

\begin{figure}[htbp]
    \centering
    \includegraphics[width=\textwidth]{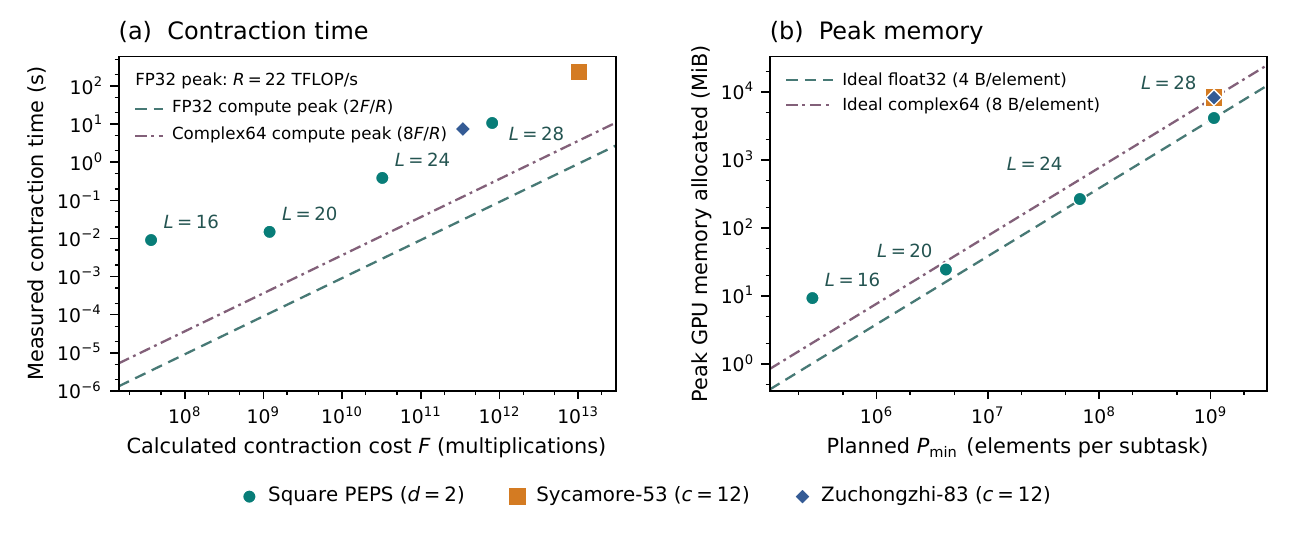}
    \caption{Contractions on an NVIDIA GeForce RTX 4060 Ti (16~GB). (a) Measured time for the complete contraction versus its multiplication count $F$. The lines assume peak arithmetic throughput. (b) Peak GPU memory allocated during execution versus the planned peak $P_{\min}$ per subtask for the same execution schedule. The lines count four bytes per real element and eight per complex element.}
    \label{fig:supp-gpu}
\end{figure}

Fig.~\ref{fig:supp-gpu} shows measurements for six contraction trees on one NVIDIA GeForce RTX 4060 Ti with 16~GB of memory. For the square PEPS we used bond dimension $d=2$, rather than $d=4$ as in the main benchmarks, so that the NestOpt trees for $L=16,20,24,28$ could all be contracted without slicing. We used single-precision real tensors for the PEPS and single-precision complex tensors for the Sycamore-53 and Zuchongzhi-83 circuits at $c=12$. To keep each subtask within the GPU memory limit, we sliced seven binary bonds in Sycamore and three in Zuchongzhi, yielding 128 and 8 subtasks, respectively. We contracted the subtasks sequentially with PyTorch 2.5.1 and TF32 disabled. Within each subtask, the permutation copies and matrix multiplications followed the schedule computed in Sec.~\ref{sec:supp-execution-plan}.

Across the four square PEPS sizes in Fig.~\ref{fig:supp-gpu}, the measured contraction time increases with the multiplication count $F$, and the peak GPU memory increases with $P_{\min}$. For the circuits, nearly equal per-slice peaks coexist with very different total times. Sycamore and Zuchongzhi each peak at about 8.01~GiB, but over all slices Sycamore requires about 30 times as many multiplications and takes about 32 times as long (238.48~s versus 7.48~s).

For Fig.~\ref{fig:supp-gpu}(b), the original inputs stay on the GPU across subtasks in both the plan and the measured execution. For Zuchongzhi at $c=12$, the predicted peak is 8\,192.05~MiB and the measured peak is 8\,200.36~MiB. For the $L=28$ PEPS the planned and measured peaks are 4\,096.05 and 4\,104.51~MiB. Across all six cases the allocator reports 8.2--8.5~MiB more than the live tensor storage in the plan; this difference matters most for the smallest PEPS.

The absolute runtimes also depend on how much data each contraction moves, which the peak-throughput lines in Fig.~\ref{fig:supp-gpu}(a) do not count. For the $L=28$ PEPS, 187 of the 783 binary contractions read a 2~GiB operand and write a 2~GiB result with only four multiplications per output element. These steps account for nearly half of all scalar multiplications. Counting the reads and writes of both matrix multiplications and permutation copies over the whole tree gives 2.13~TB, or about 0.76 floating-point operations per byte. This low arithmetic intensity helps explain why the contraction takes 10.76~s rather than the 0.074~s implied by peak arithmetic throughput.

To minimize total contraction time, we can include data movement in the tree objective. Which inputs need a permutation copy depends on the index orders in the execution plan. During the search we assume that each contraction $A,B\to C$ copies both inputs once. These copies read and write $|A|+|B|$ elements; the multiplication then reads both inputs and writes $C$. This gives $q=3(|A|+|B|)+|C|$ element transfers per contraction and an estimated traffic of $\widehat Q=\sum q$ for the tree.

We weight the two costs by their estimated times. For arithmetic throughput $R$, memory bandwidth $b$, and $s$ bytes per element, their sum is $2F/R+s\widehat Q/b$, counting a real multiply-add as two FLOPs. Minimizing this estimate is equivalent to minimizing $J=F+\alpha\widehat Q$, with $\alpha=sR/(2b)$. For FP32 on this GPU, $s=4$ bytes, $R=22$~TFLOP/s and $b=288$~GB/s give $\alpha\simeq153$ multiplications per transferred element.

We modify our algorithm as follows. LO adds $\alpha q$ to the multiplication count of each candidate merge in its window dynamic program. NLO uses the same objective for its inner LO updates, for accepting outer-window replacements, and for retaining the best tree. Inner SA rotations still use their original local FLOP cost.

For the $28\times28$ square PEPS (Table~\ref{tab:supp-gpu-objectives}), the tree found with $J$ performs 5.88 times as many FLOPs as the FLOP-only tree but copies only about $1/23$ as much data for permutations. Peak GPU memory is nearly unchanged, while the total contraction time falls from 10.76~s to 1.35~s, a 7.98-fold speedup.

\begin{table}[htbp]
    \centering
    \caption{GPU contraction of the $L=28$, $d=2$ square PEPS using the FLOP-only tree from Fig.~\ref{fig:supp-gpu} and the joint-objective tree from seed~4. Copy volume counts each materialized permutation copy once.}
    \label{tab:supp-gpu-objectives}
    \begin{tabular}{@{}lrrrr@{}}
        \toprule
        Tree objective & FLOPs ($10^{12}$) & Copy volume (GB) & GPU peak (GiB) & Total time (s) \\
        \midrule
        $F$                 & 1.62 & 526.90 & 4.01 & 10.76 \\
        $F+\alpha\widehat Q$ & 9.50 &  22.80 & 4.01 &  1.35 \\
        \bottomrule
    \end{tabular}
\end{table}

\section{NestOpt and baseline solvers under a time budget}\label{sec:supp-nestopt-budget}

For the comparison in Fig.~\ref{fig:solver-success} of the main text, all five solvers start from the same unsliced network and construct their own trees. Each run uses one core, and the time budget includes network preparation, tree construction, and optimization. At each budget we run each solver with seeds 1--96 and report the fraction of runs that produce a tree meeting the network's target cost by the deadline.

\subsection{NestOpt}

NestOpt accepts a time budget of at least 1~s. Let $n$ be the number of tensors after reduction. For $n<20$, we solve the entire reduced network exactly. We allow outer products in this search because even a connected network may require an outer product to attain the minimum contraction cost~\cite{supp-pfeifer14}.

For $n\ge20$, we time 1,000 rotation attempts at $T=1$ on the Greedy tree and continue from the resulting tree. We allocate at most half the remaining time to whole-tree SA-fast. Using the measured time per rotation, we reserve up to 10,000 attempts at the final temperature $T=0.05$ and use the rest of this allocation to cool from $T=1$ to $0.05$, up to $\operatorname{round}(0.2n^3)$ attempts. We retain the best tree visited during the final low-temperature stage and use the remaining time for LO or NLO.

For a target outer window size of $N=200$, we begin the large-window search immediately after SA-fast. For $N=300$ and $400$, we first run $\mathrm{NLO}(100,6)$ for up to 40 and 80~s, respectively. If time remains, we switch to the target window size, starting from the best tree found so far.

For each candidate in these large windows, we run $5{,}000N$ SA rotation attempts at $T=1$ and cool geometrically to $T=0.05$ over another $5{,}000N$ attempts. We start LO from the tree at the end of cooling. For $N=200$, $300$, and $400$, we run 6,000 updates of $\mathrm{LO}(8)$, 4,000 of $\mathrm{LO}(10)$, and 2,000 of $\mathrm{LO}(12)$, respectively.

\subsection{Baseline solvers}

For the two Cotengra baselines we use HyperOptimizer~\cite{supp-Gray21} (Cotengra 0.8.3 with \texttt{cotengrust} 0.2.1). It builds trees with Greedy or KaHyPar, uses Optuna to tune the builder parameters, and refines each tree by reconfiguring subtrees of up to 12 leaves to reduce the multiplication count. The second configuration, Cotengra HyperOptimizer + SA, adds Cotengra's annealing between tree construction and subtree reconfiguration. It cools from $T=2$ to $0.05$ using 50 temperatures and 50 sweeps per temperature. For both configurations we score the lowest-cost tree available after any stage that finishes within the budget.

For the other two baselines we use Google's Tensor Network Contraction Optimizer (TNCO)~\cite{supp-google2025ergodicity}. After tensor fusion with the default width limit of four, TNCO builds a random contraction tree and runs one SA chain per seed without a memory limit. The two configurations differ only in the target inverse temperature: both start at $\beta=0$ and increase $\beta$ linearly with the number of updates, one toward $1{,}000$ and the other toward $10{,}000$. To fit the schedule to the time budget, we estimate the update rate in separate calibration runs on the same network. The timed chain stops after the planned number of updates or at the deadline, whichever comes first, and returns its best tree.

\section{Experimental Protocol and Benchmark Results}\label{sec:supp-protocol}

This section specifies the paired benchmark in Fig.~\ref{fig:main} and Table~\ref{tab:main} of the main text. Every network and initial-tree family has 96 trials, with seeds 1--96. LO, NLO, SA-fast, and SA-slow load the same saved initial tree for each seed. All searches minimize the scalar-multiplication count and use no slicing or additional restart. Each C++ search runs on one core of an Intel Xeon Platinum 9242 processor. The programs were compiled with GCC 14.3.0, C++23, and \texttt{-O3 -ffast-math -march=native}.

\subsection{Networks and common input preparation}

The 20 networks comprise square PEPS with $L=24,28,32,36,40$ and bond dimension 4; cubic PEPS with $L=6,7,8,9,10$ and bond dimension 2; and Sycamore-53 and Zuchongzhi-83 single-amplitude circuit networks with $c=16,20,24,28,32$. The PEPS have open boundary conditions and no physical legs. Circuit input preparation absorbs one-qubit gates into adjacent gates and fixes the input and output states.

Before generating any initial tree, we apply the connected reduction of Sec.~\ref{sec:supp-reduction} and save both the fixed contractions and the reduced network. All optimizers use this same network without further reduction. We add the fixed contraction cost to the cost of the tree on the reduced network before taking $\log_{10}$.

We report the cost of each initial tree after preparing it for connected search as described in Sec.~\ref{sec:supp-outer-products}.

\subsection{Initial-tree generators}

The Random generator repeatedly selects a current tensor uniformly and contracts it with a uniformly selected adjacent tensor. It uses only the network connectivity, without a prescribed lattice or circuit contraction order. One tree is generated per seed.

Cotengra/KaHyPar uses Cotengra 0.8.3, KaHyPar 1.3.7, cotengrust 0.2.1, and Optuna 4.5.0 with its default TPE sampler. The hyperoptimizer is restricted to \texttt{methods=['kahypar']}, with \texttt{minimize='flops'}, \texttt{parallel=False}, and a 600-s search limit per seed. The repeat cap is set high enough that time is the limiting criterion; a trial already in progress may finish after 600 s. Partition-tree assembly uses the seeded, single-threaded random-greedy solver with 128 repeats for its subproblems. No SA, subtree reconfiguration, or slicing is used in this initialization stage. We retain both the raw tree and the tree prepared for connected search.

The randomized Greedy builder follows the size-based scoring of Cotengra's greedy construction. With \texttt{costmod=1}, a candidate contraction has score $s=S_{AB}-S_A-S_B$, where $S_A$, $S_B$, and $S_{AB}$ are the input and output tensor sizes. Candidates are ordered by a signed logarithm of this score with Gumbel perturbations; we use \texttt{temperature=0.01}. A candidate retains its perturbation until either endpoint is merged. This temperature was chosen from $0.01,0.1,0.3,1$ in an eight-seed, build-only pilot on square PEPS $L=24$, cubic PEPS $L=8$, Sycamore-53 $c=32$, and Zuchongzhi-83 $c=32$. One tree is generated per seed. Initial-cost distributions and construction times are listed in Table~\ref{tab:initial}.

\subsection{Optimization schedules}\label{sec:supp-schedules}

For both LO and NLO, we sample the window root and expandable frontier nodes uniformly as described in Secs.~\ref{sec:supp-window-selection} and~\ref{sec:supp-window-expansion}. We run $\mathrm{LO}(16)$ for 150,000 attempted updates using the randomized small-window solver of Sec.~\ref{sec:supp-randomized-sampling} with $\epsilon=0.01$.

NLO(100,6) uses a Random candidate builder followed by 25,000 inner LO(6) updates per candidate. A selected outer window permits at most five candidates. A rejected candidate is discarded and the window is restored before the next candidate is generated; an accepted candidate ends the trials for that window. The outer acceptance rule uses $\epsilon=0.01$, as described in Sec.~\ref{sec:supp-nlo-acceptance}. One reported NLO step is one completed candidate attempt, whether accepted or rejected. The full runs contain 30,000 attempts, except for square PEPS $L=36$ and $L=40$, which use 40,000 and 50,000 attempts, respectively.

SA-fast and SA-slow use the three-subtree rotations and local acceptance rule described in Sec.~\ref{sec:supp-sa}. For a working network of $n$ tensors, a common warmup performs $K_{\rm h}=2n^3$ attempts at $T_{\rm h}=1$. Each terminal warmup tree then starts two cooling runs with $T_{\rm l}=0.05$: SA-fast uses $K_{\rm c}=\operatorname{round}(0.02n^3)$ attempts, whereas SA-slow uses $K_{\rm c}=2n^3$ attempts. The two branches use the same cooling random-number seed. Both finish with $K_{\rm l}=10{,}000$ attempts at $T_{\rm l}$. Warmup and cooling do not track or restore the best tree. Only the final low-temperature stage retains and returns its best tree, including its entry state; these trees supply the SA results in Fig.~\ref{fig:main} of the main text.

The time-to-target comparison in Fig.~\ref{fig:efficiency} of the main text uses separate SA schedules. Sec.~\ref{sect:efficiency} of the main text specifies their cooling lengths, added warmup, and handoff to NLO.

For cubic PEPS $L=8,9,10$, Sycamore-53 $c=16,20$, and Zuchongzhi-83 $c=24,28,32$, we also run $\mathrm{NLO}(200,\mathrm{SA}{+}8)$ from the same 96 trees in each initialization family. Within each outer window, a Random builder produces a candidate, followed by $10^6$ local-cost SA rotation attempts at fixed $T=1$ and 6,000 $\mathrm{LO}(8)$ updates from the terminal SA state. The outer candidate limit and acceptance rule are the same as for $\mathrm{NLO}(100,6)$. We report the best tree reached within 7,200 s per seed.

\subsection{Selected trees, resource measures, and timing}

The LO/NLO trajectories record cost, largest intermediate size, elapsed time, and acceptance after every candidate attempt. For each seed, the $\mathrm{LO}(16)$ and $\mathrm{NLO}(100,6)$ results in Fig.~\ref{fig:main} of the main text use the best tree found up to the selected evaluation point.

For each network, initialization, and optimizer, we select the tree with the fewest scalar multiplications among the 96 runs; exact ties are resolved by seed order. Let $S_v$ be the number of elements written by binary contraction $v$ in that tree, and let $C_{\mathrm{perm}}$ be the total number of elements copied to permute indices in its execution plan (Sec.~\ref{sec:supp-plan-contractions}). The largest intermediate size and the total number of elements written are
\begin{equation}
    S_{\max}=\max_v S_v,\qquad W=\sum_v S_v+C_{\mathrm{perm}}.
\end{equation}
The contractions include those fixed during reduction and the final scalar output. Each permutation copy contributes one write per copied element; a permutation implemented as a view contributes none. We report the minimum peak storage $P_{\min}$ for the same operations using the schedule in Sec.~\ref{sec:supp-plan-schedule}.

The last column gives the median search time $t_{\mathrm{opt}}$ in seconds.

\subsection{Full benchmark tables}\label{sec:supp-full-table}

Table~\ref{tab:initial} gives the quality of the saved starting trees. Table~\ref{tab:full-main} gives the full cost distributions, resource measures, and optimization times corresponding to Fig.~\ref{fig:main} of the main text. The tensor-network name is placed above each block to leave room for the numerical columns.

\begingroup
\small
\setlength{\tabcolsep}{5pt}
\begin{longtable}{@{}lrrrrr@{}}
\caption{Initial contraction-cost distributions before LO, NLO, or SA, with 96 saved trees per family. All optimizers use the same individual starting tree for each seed. Costs include the common fixed contractions. The final column gives the median time in seconds to generate and prepare an initial tree; it is separate from optimization time.}\label{tab:initial}\\
\toprule
Initial tree & Best & Median & p90 & Worst & $t_{\mathrm{build}}\,(\mathrm{s})$ \\
\midrule
\endfirsthead
\multicolumn{6}{c}{\tablename\ \thetable\ (continued)}\\
\toprule
Initial tree & Best & Median & p90 & Worst & $t_{\mathrm{build}}\,(\mathrm{s})$ \\
\midrule
\endhead
\bottomrule
\endfoot
\midrule
\multicolumn{6}{@{}l}{\textbf{Square PEPS, $L=24$}} \\*
Random & 59.70 & 80.39 & 97.25 & 122.82 & 0.216 \\*
Cotengra/KaHyPar & 21.99 & 22.04 & 22.22 & 22.67 & 601.859 \\*
Greedy & 26.52 & 30.13 & 33.11 & 35.02 & 0.194 \\
\midrule
\multicolumn{6}{@{}l}{\textbf{Square PEPS, $L=28$}} \\*
Random & 62.01 & 106.58 & 130.80 & 155.33 & 0.311 \\*
Cotengra/KaHyPar & 25.60 & 25.73 & 25.90 & 26.29 & 603.556 \\*
Greedy & 31.62 & 35.83 & 39.44 & 42.75 & 0.303 \\
\midrule
\multicolumn{6}{@{}l}{\textbf{Square PEPS, $L=32$}} \\*
Random & 78.27 & 129.44 & 157.15 & 189.66 & 0.157 \\*
Cotengra/KaHyPar & 29.20 & 29.44 & 29.90 & 29.90 & 601.713 \\*
Greedy & 34.72 & 40.97 & 44.56 & 47.56 & 0.130 \\
\midrule
\multicolumn{6}{@{}l}{\textbf{Square PEPS, $L=36$}} \\*
Random & 101.17 & 149.01 & 187.54 & 223.97 & 0.307 \\*
Cotengra/KaHyPar & 32.81 & 33.06 & 33.51 & 33.98 & 606.721 \\*
Greedy & 40.39 & 47.56 & 51.18 & 53.58 & 0.268 \\
\midrule
\multicolumn{6}{@{}l}{\textbf{Square PEPS, $L=40$}} \\*
Random & 121.64 & 177.01 & 216.74 & 269.12 & 0.223 \\*
Cotengra/KaHyPar & 36.43 & 37.12 & 37.12 & 38.39 & 605.793 \\*
Greedy & 47.92 & 53.60 & 57.21 & 65.62 & 0.146 \\
\midrule
\multicolumn{6}{@{}l}{\textbf{Cubic PEPS, $L=6$}} \\*
Random & 40.11 & 53.79 & 61.71 & 67.73 & 0.534 \\*
Cotengra/KaHyPar & 16.56 & 16.56 & 16.56 & 16.56 & 605.588 \\*
Greedy & 22.92 & 26.34 & 28.30 & 34.02 & 0.077 \\
\midrule
\multicolumn{6}{@{}l}{\textbf{Cubic PEPS, $L=7$}} \\*
Random & 63.82 & 85.73 & 98.14 & 108.07 & 0.575 \\*
Cotengra/KaHyPar & 23.20 & 23.20 & 23.20 & 23.20 & 605.646 \\*
Greedy & 31.96 & 37.78 & 41.69 & 46.06 & 0.081 \\
\midrule
\multicolumn{6}{@{}l}{\textbf{Cubic PEPS, $L=8$}} \\*
Random & 95.13 & 126.43 & 142.69 & 161.65 & 0.143 \\*
Cotengra/KaHyPar & 29.20 & 29.20 & 29.20 & 29.20 & 601.401 \\*
Greedy & 46.06 & 52.58 & 57.80 & 63.52 & 0.091 \\
\midrule
\multicolumn{6}{@{}l}{\textbf{Cubic PEPS, $L=9$}} \\*
Random & 136.37 & 185.89 & 201.24 & 227.58 & 0.168 \\*
Cotengra/KaHyPar & 37.93 & 37.93 & 37.93 & 37.93 & 601.741 \\*
Greedy & 60.42 & 68.63 & 74.20 & 80.38 & 0.098 \\
\midrule
\multicolumn{6}{@{}l}{\textbf{Cubic PEPS, $L=10$}} \\*
Random & 183.93 & 255.90 & 277.85 & 316.08 & 0.194 \\*
Cotengra/KaHyPar & 45.46 & 45.46 & 45.46 & 45.46 & 602.856 \\*
Greedy & 76.76 & 88.80 & 95.58 & 102.05 & 0.097 \\
\midrule
\multicolumn{6}{@{}l}{\textbf{Sycamore-53, $c=16$}} \\*
Random & 39.44 & 49.67 & 55.09 & 59.30 & 0.639 \\*
Cotengra/KaHyPar & 17.11 & 17.50 & 17.65 & 17.72 & 610.073 \\*
Greedy & 22.98 & 25.62 & 27.10 & 28.62 & 0.066 \\
\midrule
\multicolumn{6}{@{}l}{\textbf{Sycamore-53, $c=20$}} \\*
Random & 49.07 & 62.92 & 68.18 & 74.05 & 0.618 \\*
Cotengra/KaHyPar & 18.61 & 18.73 & 18.77 & 18.79 & 611.102 \\*
Greedy & 25.12 & 28.61 & 31.31 & 34.02 & 0.064 \\
\midrule
\multicolumn{6}{@{}l}{\textbf{Sycamore-53, $c=24$}} \\*
Random & 58.74 & 74.05 & 83.69 & 92.72 & 0.131 \\*
Cotengra/KaHyPar & 18.88 & 18.93 & 18.95 & 19.05 & 605.308 \\*
Greedy & 25.56 & 30.46 & 33.57 & 40.04 & 0.067 \\
\midrule
\multicolumn{6}{@{}l}{\textbf{Sycamore-53, $c=28$}} \\*
Random & 62.62 & 85.95 & 96.93 & 104.46 & 0.112 \\*
Cotengra/KaHyPar & 19.01 & 19.08 & 19.13 & 19.41 & 604.434 \\*
Greedy & 26.38 & 31.98 & 35.99 & 43.35 & 0.087 \\
\midrule
\multicolumn{6}{@{}l}{\textbf{Sycamore-53, $c=32$}} \\*
Random & 71.66 & 95.50 & 108.22 & 118.00 & 0.139 \\*
Cotengra/KaHyPar & 19.13 & 19.19 & 19.22 & 19.29 & 604.919 \\*
Greedy & 27.45 & 32.64 & 36.58 & 41.87 & 0.067 \\
\midrule
\multicolumn{6}{@{}l}{\textbf{Zuchongzhi-83, $c=16$}} \\*
Random & 55.49 & 67.58 & 74.81 & 81.28 & 0.202 \\*
Cotengra/KaHyPar & 16.18 & 16.73 & 16.87 & 17.32 & 605.694 \\*
Greedy & 22.02 & 27.93 & 31.01 & 33.42 & 0.072 \\
\midrule
\multicolumn{6}{@{}l}{\textbf{Zuchongzhi-83, $c=20$}} \\*
Random & 63.11 & 82.03 & 91.81 & 97.23 & 0.242 \\*
Cotengra/KaHyPar & 19.15 & 19.78 & 20.11 & 20.50 & 606.726 \\*
Greedy & 27.42 & 33.52 & 38.09 & 43.65 & 0.081 \\
\midrule
\multicolumn{6}{@{}l}{\textbf{Zuchongzhi-83, $c=24$}} \\*
Random & 77.06 & 101.45 & 111.53 & 126.73 & 0.190 \\*
Cotengra/KaHyPar & 22.98 & 23.65 & 24.13 & 25.45 & 606.838 \\*
Greedy & 32.65 & 40.94 & 44.34 & 48.47 & 0.084 \\
\midrule
\multicolumn{6}{@{}l}{\textbf{Zuchongzhi-83, $c=28$}} \\*
Random & 84.89 & 119.21 & 132.30 & 140.28 & 0.127 \\*
Cotengra/KaHyPar & 26.57 & 27.28 & 28.19 & 28.73 & 604.199 \\*
Greedy & 36.50 & 44.25 & 49.22 & 57.50 & 0.079 \\
\midrule
\multicolumn{6}{@{}l}{\textbf{Zuchongzhi-83, $c=32$}} \\*
Random & 103.86 & 133.66 & 150.51 & 163.16 & 0.157 \\*
Cotengra/KaHyPar & 28.94 & 30.93 & 31.79 & 33.41 & 605.964 \\*
Greedy & 42.02 & 48.77 & 53.28 & 60.21 & 0.086 \\
\end{longtable}
\endgroup

\begingroup
\footnotesize
\setlength{\tabcolsep}{3pt}
\begin{longtable}{@{}llrrrrrrrr@{}}
\caption{Full results for the cross-network benchmark in the main text. Cost statistics are $\log_{10}F$ over 96 paired seeds. For the lowest-cost tree in each row, $S_{\max}$ is the size of the largest intermediate, $P_{\min}$ is the peak number of live elements including reordering buffers under the minimum-memory schedule of Sec.~\ref{sec:supp-execution-plan}, and $W$ counts elements written by contractions and permutation copies in that plan. The final column gives the median search time. Bold cost entries are column minima within each tensor network, including ties at the displayed precision. For $\mathrm{NLO}(200,\mathrm{SA}{+}8)$, the search time is 7,200 s per seed.}\label{tab:full-main}\\
\toprule
 & & \multicolumn{4}{c}{Cost ($\log_{10}F$)} & \multicolumn{3}{c}{Best tree ($\log_{10}$)} & \\
\cmidrule(lr){3-6}\cmidrule(lr){7-9}
Initial tree & Optimizer & Best & Median & p90 & Worst & $S_{\max}$ & $P_{\min}$ & $W$ & $t_{\mathrm{opt}}\,(\mathrm{s})$ \\
\midrule
\endfirsthead
\multicolumn{10}{c}{\tablename\ \thetable\ (continued)}\\
\toprule
 & & \multicolumn{4}{c}{Cost ($\log_{10}F$)} & \multicolumn{3}{c}{Best tree ($\log_{10}$)} & \\
\cmidrule(lr){3-6}\cmidrule(lr){7-9}
Initial tree & Optimizer & Best & Median & p90 & Worst & $S_{\max}$ & $P_{\min}$ & $W$ & $t_{\mathrm{opt}}\,(\mathrm{s})$ \\
\midrule
\endhead
\bottomrule
\endfoot
\midrule
\multicolumn{10}{@{}l}{\textbf{Square PEPS, $L=24$}} \\*
Random & $\mathrm{LO}(16)$ & 18.82 & 21.09 & 24.10 & 25.93 & 15.05 & 15.35 & 17.79 & 1024.5 \\*
 & SA-fast & 18.86 & 21.15 & 21.89 & 22.94 & 15.05 & 15.40 & 17.78 & 94.3 \\*
 & SA-slow & 20.29 & 21.18 & 21.38 & 21.52 & 17.46 & 17.76 & 18.74 & 176.8 \\*
 & $\mathrm{NLO}(100,6)$ & \textbf{18.79} & \textbf{18.79} & \textbf{18.79} & \textbf{18.79} & 15.05 & 15.40 & 17.82 & 612.8 \\*
Cotengra/KaHyPar & $\mathrm{LO}(16)$ & 18.85 & 21.67 & 21.69 & 21.98 & 15.05 & 15.53 & 17.76 & 2530.4 \\*
 & SA-fast & 19.07 & 21.15 & 21.89 & 24.25 & 16.26 & 16.56 & 17.92 & 94.3 \\*
 & SA-slow & 20.23 & 21.17 & 21.39 & 21.78 & 16.86 & 17.16 & 18.45 & 176.9 \\*
 & $\mathrm{NLO}(100,6)$ & \textbf{18.79} & \textbf{18.79} & \textbf{18.79} & \textbf{18.79} & 15.05 & 15.40 & 17.82 & 488.0 \\*
Greedy & $\mathrm{LO}(16)$ & 18.85 & 21.09 & 22.90 & 24.08 & 15.05 & 15.40 & 17.76 & 1020.3 \\*
 & SA-fast & 19.58 & 21.24 & 22.05 & 23.09 & 16.86 & 17.16 & 18.24 & 95.0 \\*
 & SA-slow & 20.29 & 21.19 & 21.49 & 21.86 & 17.46 & 17.76 & 18.75 & 180.2 \\*
 & $\mathrm{NLO}(100,6)$ & \textbf{18.79} & \textbf{18.79} & \textbf{18.79} & \textbf{18.79} & 15.05 & 15.40 & 17.82 & 620.7 \\
\midrule
\multicolumn{10}{@{}l}{\textbf{Square PEPS, $L=28$}} \\*
Random & $\mathrm{LO}(16)$ & 21.40 & 25.31 & 28.61 & 31.35 & 17.46 & 17.81 & 20.37 & 2614.1 \\*
 & SA-fast & 22.35 & 24.30 & 25.45 & 28.90 & 18.66 & 18.96 & 20.47 & 245.7 \\*
 & SA-slow & 23.20 & 24.32 & 24.85 & 26.11 & 19.27 & 19.57 & 20.95 & 459.8 \\*
 & $\mathrm{NLO}(100,6)$ & \textbf{21.36} & \textbf{21.36} & \textbf{21.38} & \textbf{21.40} & 17.46 & 17.94 & 20.42 & 913.9 \\*
Cotengra/KaHyPar & $\mathrm{LO}(16)$ & 24.78 & 25.59 & 25.59 & 25.59 & 17.46 & 17.76 & 19.68 & 2547.6 \\*
 & SA-fast & 22.48 & 24.32 & 25.36 & 26.71 & 19.87 & 20.17 & 21.09 & 247.9 \\*
 & SA-slow & 23.62 & 24.27 & 24.89 & 25.45 & 19.87 & 20.17 & 21.61 & 461.6 \\*
 & $\mathrm{NLO}(100,6)$ & \textbf{21.36} & \textbf{21.36} & \textbf{21.38} & \textbf{21.40} & 17.46 & 17.81 & 20.42 & 1096.1 \\*
Greedy & $\mathrm{LO}(16)$ & 21.40 & 25.29 & 27.09 & 29.50 & 17.46 & 17.81 & 20.37 & 2606.1 \\*
 & SA-fast & 22.51 & 24.41 & 25.45 & 27.86 & 19.87 & 20.17 & 21.17 & 245.7 \\*
 & SA-slow & 23.64 & 24.32 & 24.87 & 25.34 & 20.47 & 20.77 & 21.84 & 458.4 \\*
 & $\mathrm{NLO}(100,6)$ & \textbf{21.36} & \textbf{21.36} & \textbf{21.38} & \textbf{21.40} & 17.46 & 17.94 & 20.42 & 913.7 \\
\midrule
\multicolumn{10}{@{}l}{\textbf{Square PEPS, $L=32$}} \\*
Random & $\mathrm{LO}(16)$ & 24.30 & 30.10 & 34.04 & 40.97 & 20.47 & 20.77 & 22.93 & 869.3 \\*
 & SA-fast & 26.41 & 27.78 & 29.06 & 30.31 & 23.48 & 23.78 & 25.07 & 557.8 \\*
 & SA-slow & 26.26 & 27.76 & 28.43 & 28.98 & 22.88 & 23.18 & 24.50 & 1044.1 \\*
 & $\mathrm{NLO}(100,6)$ & \textbf{23.91} & \textbf{23.92} & \textbf{23.93} & \textbf{24.01} & 19.87 & 20.17 & 22.98 & 1212.7 \\*
Cotengra/KaHyPar & $\mathrm{LO}(16)$ & 29.00 & 29.20 & 29.20 & 29.53 & 19.87 & 20.17 & 21.79 & 865.1 \\*
 & SA-fast & 26.59 & 27.83 & 28.98 & 30.32 & 23.48 & 23.78 & 24.87 & 553.6 \\*
 & SA-slow & 26.63 & 27.76 & 28.38 & 29.67 & 22.88 & 23.18 & 24.61 & 1035.9 \\*
 & $\mathrm{NLO}(100,6)$ & \textbf{23.91} & 23.93 & \textbf{23.93} & 24.02 & 19.87 & 20.35 & 22.98 & 1099.4 \\*
Greedy & $\mathrm{LO}(16)$ & 24.82 & 29.51 & 31.91 & 33.82 & 19.87 & 20.35 & 22.85 & 864.7 \\*
 & SA-fast & 25.50 & 27.87 & 28.97 & 29.72 & 22.28 & 22.58 & 23.94 & 554.1 \\*
 & SA-slow & 26.05 & 27.86 & 28.47 & 29.11 & 22.88 & 23.18 & 24.26 & 1045.3 \\*
 & $\mathrm{NLO}(100,6)$ & \textbf{23.91} & \textbf{23.92} & \textbf{23.93} & 24.02 & 19.87 & 20.17 & 22.98 & 1209.5 \\
\midrule
\multicolumn{10}{@{}l}{\textbf{Square PEPS, $L=36$}} \\*
Random & $\mathrm{LO}(16)$ & 27.26 & 34.92 & 39.19 & 45.27 & 23.48 & 23.78 & 25.55 & 1049.0 \\*
 & SA-fast & 29.68 & 31.49 & 32.57 & 33.33 & 26.49 & 26.79 & 27.97 & 1146.6 \\*
 & SA-slow & 29.69 & 31.36 & 31.99 & 32.68 & 27.09 & 27.39 & 28.26 & 2141.4 \\*
 & $\mathrm{NLO}(100,6)$ & \textbf{26.45} & \textbf{26.46} & \textbf{26.52} & \textbf{26.58} & 22.28 & 22.58 & 25.50 & 2410.5 \\*
Cotengra/KaHyPar & $\mathrm{LO}(16)$ & 32.52 & 32.81 & 32.81 & 32.81 & 22.88 & 23.18 & 24.67 & 1050.0 \\*
 & SA-fast & 29.74 & 31.50 & 32.58 & 36.89 & 27.09 & 27.39 & 28.27 & 1151.9 \\*
 & SA-slow & 29.69 & 31.36 & 32.07 & 32.76 & 27.09 & 27.39 & 28.26 & 2142.9 \\*
 & $\mathrm{NLO}(100,6)$ & \textbf{26.45} & \textbf{26.46} & \textbf{26.52} & \textbf{26.58} & 22.28 & 22.58 & 25.50 & 2571.9 \\*
Greedy & $\mathrm{LO}(16)$ & 29.60 & 33.72 & 35.53 & 37.93 & 24.08 & 24.38 & 25.90 & 1050.8 \\*
 & SA-fast & 29.74 & 31.48 & 32.59 & 33.28 & 27.09 & 27.39 & 28.26 & 1154.0 \\*
 & SA-slow & 29.09 & 31.37 & 32.07 & 32.13 & 26.49 & 26.79 & 27.66 & 2149.7 \\*
 & $\mathrm{NLO}(100,6)$ & \textbf{26.45} & \textbf{26.46} & \textbf{26.52} & \textbf{26.58} & 22.28 & 22.58 & 25.50 & 2568.0 \\
\midrule
\multicolumn{10}{@{}l}{\textbf{Square PEPS, $L=40$}} \\*
Random & $\mathrm{LO}(16)$ & 30.72 & 39.49 & 46.12 & 56.00 & 24.68 & 24.99 & 27.89 & 1063.3 \\*
 & SA-fast & 32.38 & 34.50 & 36.17 & 36.81 & 29.50 & 29.80 & 30.94 & 2229.4 \\*
 & SA-slow & 32.33 & 34.51 & 35.64 & 36.29 & 29.50 & 29.80 & 30.77 & 4183.7 \\*
 & $\mathrm{NLO}(100,6)$ & \textbf{28.96} & \textbf{29.02} & \textbf{29.24} & 29.67 & 24.68 & 24.99 & 28.02 & 3026.3 \\*
Cotengra/KaHyPar & $\mathrm{LO}(16)$ & 36.42 & 36.42 & 36.42 & 36.75 & 24.08 & 24.56 & 26.41 & 1067.0 \\*
 & SA-fast & 32.81 & 35.58 & 36.02 & 36.34 & 30.10 & 30.40 & 31.45 & 2227.1 \\*
 & SA-slow & 32.68 & 34.98 & 35.69 & 36.32 & 29.50 & 29.80 & 30.91 & 4179.3 \\*
 & $\mathrm{NLO}(100,6)$ & \textbf{28.96} & 29.06 & \textbf{29.24} & 29.61 & 24.68 & 24.99 & 28.02 & 2995.7 \\*
Greedy & $\mathrm{LO}(16)$ & 31.40 & 37.48 & 39.75 & 41.54 & 24.68 & 25.16 & 27.80 & 1067.2 \\*
 & SA-fast & 33.20 & 35.14 & 36.19 & 36.35 & 30.10 & 30.40 & 31.50 & 2247.1 \\*
 & SA-slow & 33.16 & 34.99 & 35.69 & 36.29 & 29.50 & 29.80 & 30.85 & 4195.1 \\*
 & $\mathrm{NLO}(100,6)$ & \textbf{28.96} & 29.06 & \textbf{29.24} & \textbf{29.36} & 24.68 & 24.99 & 28.02 & 2987.6 \\
\midrule
\multicolumn{10}{@{}l}{\textbf{Cubic PEPS, $L=6$}} \\*
Random & $\mathrm{LO}(16)$ & \textbf{15.44} & 16.26 & 18.68 & 19.29 & 12.94 & 13.25 & 14.83 & 762.9 \\*
 & SA-fast & \textbf{15.44} & 16.06 & 16.46 & 18.73 & 12.94 & 13.25 & 14.85 & 5.5 \\*
 & SA-slow & \textbf{15.44} & 16.04 & 16.27 & 16.54 & 12.94 & 13.25 & 14.84 & 10.6 \\*
 & $\mathrm{NLO}(100,6)$ & \textbf{15.44} & \textbf{15.44} & \textbf{15.44} & \textbf{15.44} & 12.94 & 13.34 & 14.86 & 629.5 \\*
Cotengra/KaHyPar & $\mathrm{LO}(16)$ & 16.43 & 16.56 & 16.56 & 16.56 & 14.15 & 14.45 & 15.30 & 807.1 \\*
 & SA-fast & \textbf{15.44} & 16.04 & 16.40 & 18.75 & 12.94 & 13.25 & 14.85 & 5.5 \\*
 & SA-slow & \textbf{15.44} & 15.47 & 16.28 & 18.89 & 12.94 & 13.25 & 14.85 & 10.6 \\*
 & $\mathrm{NLO}(100,6)$ & \textbf{15.44} & \textbf{15.44} & \textbf{15.44} & \textbf{15.44} & 12.94 & 13.25 & 14.85 & 522.9 \\*
Greedy & $\mathrm{LO}(16)$ & \textbf{15.44} & 16.22 & 17.76 & 18.99 & 12.94 & 13.25 & 14.84 & 747.1 \\*
 & SA-fast & \textbf{15.44} & 16.02 & 16.49 & 17.88 & 12.94 & 13.25 & 14.84 & 5.5 \\*
 & SA-slow & \textbf{15.44} & 15.49 & 16.29 & 17.82 & 12.94 & 13.25 & 14.84 & 10.6 \\*
 & $\mathrm{NLO}(100,6)$ & \textbf{15.44} & \textbf{15.44} & \textbf{15.44} & \textbf{15.44} & 12.94 & 13.25 & 14.85 & 522.7 \\
\midrule
\multicolumn{10}{@{}l}{\textbf{Cubic PEPS, $L=7$}} \\*
Random & $\mathrm{LO}(16)$ & \textbf{19.96} & 23.79 & 25.67 & 29.37 & 17.16 & 17.46 & 19.39 & 746.2 \\*
 & SA-fast & 20.00 & 20.62 & 23.61 & 25.36 & 17.46 & 17.76 & 19.39 & 23.3 \\*
 & SA-slow & 20.01 & 20.58 & 22.39 & 25.13 & 17.46 & 17.76 & 19.40 & 44.6 \\*
 & $\mathrm{NLO}(100,6)$ & \textbf{19.96} & \textbf{19.96} & \textbf{19.96} & 20.34 & 17.16 & 17.46 & 19.38 & 2043.8 \\*
Cotengra/KaHyPar & $\mathrm{LO}(16)$ & 22.37 & 23.18 & 23.18 & 23.18 & 20.47 & 20.77 & 21.75 & 768.2 \\*
 & SA-fast & 20.35 & 22.32 & 22.65 & 25.10 & 18.06 & 18.36 & 19.71 & 23.1 \\*
 & SA-slow & 20.36 & 20.59 & 22.42 & 25.07 & 18.06 & 18.36 & 19.72 & 44.3 \\*
 & $\mathrm{NLO}(100,6)$ & \textbf{19.96} & \textbf{19.96} & \textbf{19.96} & 19.97 & 17.16 & 17.46 & 19.37 & 2555.0 \\*
Greedy & $\mathrm{LO}(16)$ & 20.40 & 22.40 & 25.33 & 26.00 & 18.36 & 18.66 & 19.77 & 748.6 \\*
 & SA-fast & 19.99 & 20.61 & 22.53 & 25.09 & 17.46 & 17.76 & 19.38 & 23.2 \\*
 & SA-slow & 20.01 & 20.59 & 22.43 & 25.21 & 17.46 & 17.76 & 19.40 & 44.4 \\*
 & $\mathrm{NLO}(100,6)$ & \textbf{19.96} & \textbf{19.96} & \textbf{19.96} & \textbf{19.96} & 17.16 & 17.46 & 19.38 & 3058.7 \\
\midrule
\multicolumn{10}{@{}l}{\textbf{Cubic PEPS, $L=8$}} \\*
Random & $\mathrm{LO}(16)$ & 25.27 & 32.95 & 37.91 & 46.46 & 22.58 & 22.88 & 24.67 & 742.6 \\*
 & SA-fast & 25.18 & 27.24 & 32.05 & 32.39 & 22.58 & 22.88 & 24.56 & 81.0 \\*
 & SA-slow & 25.17 & 27.28 & 32.02 & 32.31 & 22.58 & 22.88 & 24.54 & 154.0 \\*
 & $\mathrm{NLO}(100,6)$ & 25.15 & 27.19 & 27.19 & 32.01 & 22.58 & 22.88 & 24.56 & 1531.6 \\*
 & $\mathrm{NLO}(200,\mathrm{SA}{+}8)$ & \textbf{25.04} & \textbf{25.04} & \textbf{25.04} & \textbf{25.04} & 21.98 & 22.28 & 24.45 & 7200.0 \\*
Cotengra/KaHyPar & $\mathrm{LO}(16)$ & 29.20 & 29.20 & 29.20 & 29.20 & 19.87 & 20.17 & 21.77 & 761.6 \\*
 & SA-fast & 25.18 & 27.53 & 29.93 & 32.06 & 22.58 & 22.88 & 24.54 & 80.5 \\*
 & SA-slow & 25.17 & 27.52 & 29.62 & 32.08 & 22.58 & 22.88 & 24.57 & 153.6 \\*
 & $\mathrm{NLO}(100,6)$ & 25.15 & 27.19 & 27.34 & 27.49 & 22.58 & 22.88 & 24.55 & 2043.2 \\*
 & $\mathrm{NLO}(200,\mathrm{SA}{+}8)$ & \textbf{25.04} & \textbf{25.04} & \textbf{25.04} & \textbf{25.04} & 21.98 & 22.28 & 24.45 & 7200.0 \\*
Greedy & $\mathrm{LO}(16)$ & 25.40 & 29.65 & 32.02 & 34.92 & 23.18 & 23.48 & 24.79 & 710.2 \\*
 & SA-fast & 25.08 & 27.30 & 30.67 & 32.36 & 22.58 & 22.88 & 24.47 & 80.5 \\*
 & SA-slow & 25.06 & 27.27 & 29.66 & 32.16 & 22.28 & 22.58 & 24.44 & 154.1 \\*
 & $\mathrm{NLO}(100,6)$ & 25.15 & 27.19 & 27.19 & 27.49 & 22.58 & 22.88 & 24.56 & 1533.1 \\*
 & $\mathrm{NLO}(200,\mathrm{SA}{+}8)$ & \textbf{25.04} & \textbf{25.04} & \textbf{25.04} & \textbf{25.04} & 21.98 & 22.28 & 24.46 & 7200.0 \\
\midrule
\multicolumn{10}{@{}l}{\textbf{Cubic PEPS, $L=9$}} \\*
Random & $\mathrm{LO}(16)$ & 32.91 & 41.95 & 53.31 & 72.05 & 31.01 & 31.31 & 32.30 & 734.2 \\*
 & SA-fast & 30.70 & 34.11 & 38.91 & 40.85 & 28.00 & 28.30 & 30.08 & 246.8 \\*
 & SA-slow & 30.65 & 32.94 & 38.85 & 40.56 & 28.00 & 28.30 & 30.04 & 467.2 \\*
 & $\mathrm{NLO}(100,6)$ & \textbf{30.64} & 32.82 & 35.32 & 39.95 & 27.69 & 28.00 & 30.04 & 3043.1 \\*
 & $\mathrm{NLO}(200,\mathrm{SA}{+}8)$ & \textbf{30.64} & \textbf{30.64} & \textbf{30.64} & \textbf{32.43} & 27.69 & 28.00 & 30.04 & 7200.0 \\*
Cotengra/KaHyPar & $\mathrm{LO}(16)$ & 35.22 & 37.93 & 37.93 & 37.93 & 30.71 & 31.01 & 32.14 & 770.6 \\*
 & SA-fast & 30.69 & 35.33 & 37.50 & 40.26 & 28.00 & 28.30 & 30.06 & 244.6 \\*
 & SA-slow & 30.66 & 35.15 & 35.45 & 40.27 & 27.69 & 28.00 & 30.04 & 463.4 \\*
 & $\mathrm{NLO}(100,6)$ & \textbf{30.64} & 32.74 & 35.27 & 35.32 & 27.69 & 28.00 & 30.05 & 2535.2 \\*
 & $\mathrm{NLO}(200,\mathrm{SA}{+}8)$ & \textbf{30.64} & \textbf{30.64} & \textbf{30.64} & \textbf{32.43} & 27.69 & 28.00 & 30.04 & 7200.0 \\*
Greedy & $\mathrm{LO}(16)$ & 33.31 & 38.14 & 43.35 & 46.36 & 31.31 & 31.61 & 32.71 & 722.1 \\*
 & SA-fast & 30.68 & 35.14 & 39.91 & 40.28 & 28.00 & 28.30 & 30.06 & 244.2 \\*
 & SA-slow & 30.65 & 32.92 & 39.68 & 40.25 & 27.69 & 28.00 & 30.04 & 462.9 \\*
 & $\mathrm{NLO}(100,6)$ & 32.43 & 32.73 & 35.32 & 40.15 & 30.10 & 30.40 & 31.83 & 2033.4 \\*
 & $\mathrm{NLO}(200,\mathrm{SA}{+}8)$ & \textbf{30.64} & \textbf{30.64} & \textbf{30.64} & \textbf{32.43} & 27.69 & 28.00 & 30.04 & 7200.0 \\
\midrule
\multicolumn{10}{@{}l}{\textbf{Cubic PEPS, $L=10$}} \\*
Random & $\mathrm{LO}(16)$ & 39.47 & 54.79 & 69.62 & 83.90 & 37.33 & 37.63 & 38.87 & 1481.4 \\*
 & SA-fast & 38.25 & 41.66 & 48.89 & 51.29 & 35.82 & 36.12 & 37.65 & 664.3 \\*
 & SA-slow & 38.20 & 41.30 & 48.75 & 50.97 & 35.82 & 36.12 & 37.58 & 1255.7 \\*
 & $\mathrm{NLO}(100,6)$ & 38.19 & 44.17 & 47.67 & 49.01 & 35.82 & 36.12 & 37.57 & 1014.7 \\*
 & $\mathrm{NLO}(200,\mathrm{SA}{+}8)$ & \textbf{36.76} & \textbf{36.76} & \textbf{38.18} & 41.18 & 33.72 & 34.02 & 36.16 & 7200.0 \\*
Cotengra/KaHyPar & $\mathrm{LO}(16)$ & 45.15 & 45.46 & 45.46 & 45.46 & 38.83 & 39.13 & 40.64 & 1549.8 \\*
 & SA-fast & 38.52 & 41.53 & 43.04 & 62.94 & 35.82 & 36.12 & 37.90 & 654.1 \\*
 & SA-slow & 38.53 & 41.44 & 41.87 & 53.39 & 35.82 & 36.12 & 37.88 & 1239.4 \\*
 & $\mathrm{NLO}(100,6)$ & 38.25 & 41.18 & 41.77 & 41.95 & 35.82 & 36.12 & 37.63 & 2511.2 \\*
 & $\mathrm{NLO}(200,\mathrm{SA}{+}8)$ & \textbf{36.76} & \textbf{36.76} & \textbf{38.18} & \textbf{41.07} & 33.72 & 34.02 & 36.16 & 7200.0 \\*
Greedy & $\mathrm{LO}(16)$ & 41.23 & 47.63 & 53.28 & 58.40 & 39.13 & 39.43 & 40.63 & 1510.6 \\*
 & SA-fast & 36.83 & 41.26 & 48.33 & 49.50 & 34.02 & 34.32 & 36.22 & 658.8 \\*
 & SA-slow & 36.82 & 41.28 & 48.32 & 49.12 & 34.32 & 34.62 & 36.20 & 1237.6 \\*
 & $\mathrm{NLO}(100,6)$ & 38.19 & 41.65 & 44.66 & 49.18 & 35.82 & 36.12 & 37.58 & 1013.5 \\*
 & $\mathrm{NLO}(200,\mathrm{SA}{+}8)$ & \textbf{36.76} & \textbf{36.76} & \textbf{38.18} & 48.71 & 33.72 & 34.02 & 36.16 & 7200.0 \\
\midrule
\multicolumn{10}{@{}l}{\textbf{Sycamore-53, $c=16$}} \\*
Random & $\mathrm{LO}(16)$ & 16.34 & 17.14 & 18.12 & 21.83 & 14.15 & 14.45 & 15.75 & 949.7 \\*
 & SA-fast & 16.35 & 16.54 & 17.77 & 18.17 & 14.15 & 14.45 & 15.71 & 15.1 \\*
 & SA-slow & 16.35 & 16.42 & 17.09 & 18.11 & 14.15 & 14.45 & 15.65 & 29.5 \\*
 & $\mathrm{NLO}(100,6)$ & \textbf{16.33} & 16.34 & 16.72 & \textbf{16.72} & 14.15 & 14.45 & 15.68 & 335.3 \\*
 & $\mathrm{NLO}(200,\mathrm{SA}{+}8)$ & \textbf{16.33} & \textbf{16.33} & 16.72 & \textbf{16.72} & 14.15 & 14.45 & 15.64 & 7200.0 \\*
Cotengra/KaHyPar & $\mathrm{LO}(16)$ & 16.34 & 16.36 & 16.55 & 16.84 & 14.15 & 14.45 & 15.76 & 959.6 \\*
 & SA-fast & 16.36 & 16.42 & 17.08 & 18.20 & 14.15 & 14.45 & 15.73 & 14.6 \\*
 & SA-slow & 16.34 & 16.37 & 16.89 & 18.09 & 14.15 & 14.45 & 15.73 & 28.9 \\*
 & $\mathrm{NLO}(100,6)$ & \textbf{16.33} & \textbf{16.33} & \textbf{16.34} & \textbf{16.72} & 14.15 & 14.45 & 15.65 & 223.1 \\*
 & $\mathrm{NLO}(200,\mathrm{SA}{+}8)$ & \textbf{16.33} & \textbf{16.33} & \textbf{16.34} & \textbf{16.72} & 14.15 & 14.45 & 15.66 & 7200.0 \\*
Greedy & $\mathrm{LO}(16)$ & 16.35 & 17.13 & 18.08 & 18.15 & 14.15 & 14.45 & 15.76 & 956.6 \\*
 & SA-fast & 16.35 & 16.97 & 17.83 & 18.10 & 14.15 & 14.45 & 15.69 & 14.8 \\*
 & SA-slow & 16.35 & 16.84 & 17.81 & 18.07 & 14.15 & 14.45 & 15.68 & 29.1 \\*
 & $\mathrm{NLO}(100,6)$ & \textbf{16.33} & 16.72 & 16.72 & \textbf{16.72} & 14.15 & 14.45 & 15.67 & 336.2 \\*
 & $\mathrm{NLO}(200,\mathrm{SA}{+}8)$ & \textbf{16.33} & 16.34 & 16.72 & \textbf{16.72} & 14.15 & 14.45 & 15.67 & 7200.0 \\
\midrule
\multicolumn{10}{@{}l}{\textbf{Sycamore-53, $c=20$}} \\*
Random & $\mathrm{LO}(16)$ & 18.06 & 18.47 & 22.78 & 28.43 & 15.65 & 15.95 & 17.56 & 1319.4 \\*
 & SA-fast & 18.09 & 18.50 & 19.72 & 21.10 & 15.65 & 15.95 & 17.58 & 31.8 \\*
 & SA-slow & 18.03 & 18.37 & 19.67 & 21.03 & 15.65 & 15.95 & 17.48 & 62.1 \\*
 & $\mathrm{NLO}(100,6)$ & \textbf{18.02} & \textbf{18.02} & 18.28 & \textbf{18.28} & 15.65 & 15.95 & 17.50 & 1106.7 \\*
 & $\mathrm{NLO}(200,\mathrm{SA}{+}8)$ & \textbf{18.02} & \textbf{18.02} & 18.28 & 18.29 & 15.65 & 15.95 & 17.47 & 7200.0 \\*
Cotengra/KaHyPar & $\mathrm{LO}(16)$ & \textbf{18.02} & 18.21 & 18.29 & 18.44 & 15.65 & 15.95 & 17.50 & 1326.7 \\*
 & SA-fast & 18.12 & 18.30 & 18.50 & 18.55 & 15.65 & 15.95 & 17.57 & 30.5 \\*
 & SA-slow & 18.03 & 18.06 & 18.43 & 18.47 & 15.65 & 15.95 & 17.51 & 60.2 \\*
 & $\mathrm{NLO}(100,6)$ & \textbf{18.02} & \textbf{18.02} & \textbf{18.02} & \textbf{18.28} & 15.65 & 15.95 & 17.51 & 1434.6 \\*
 & $\mathrm{NLO}(200,\mathrm{SA}{+}8)$ & \textbf{18.02} & \textbf{18.02} & \textbf{18.02} & \textbf{18.28} & 15.65 & 15.95 & 17.51 & 7200.0 \\*
Greedy & $\mathrm{LO}(16)$ & \textbf{18.02} & 18.38 & 18.52 & 21.19 & 15.65 & 15.95 & 17.53 & 1305.1 \\*
 & SA-fast & 18.08 & 18.49 & 18.56 & 20.33 & 15.65 & 15.95 & 17.57 & 31.4 \\*
 & SA-slow & 18.04 & 18.37 & 18.47 & 20.29 & 15.65 & 15.95 & 17.54 & 61.8 \\*
 & $\mathrm{NLO}(100,6)$ & \textbf{18.02} & \textbf{18.02} & 18.28 & \textbf{18.28} & 15.65 & 15.95 & 17.49 & 888.9 \\*
 & $\mathrm{NLO}(200,\mathrm{SA}{+}8)$ & \textbf{18.02} & \textbf{18.02} & 18.28 & 18.29 & 15.65 & 15.95 & 17.53 & 7200.0 \\
\midrule
\multicolumn{10}{@{}l}{\textbf{Sycamore-53, $c=24$}} \\*
Random & $\mathrm{LO}(16)$ & \textbf{18.50} & 18.64 & 24.73 & 31.95 & 15.95 & 16.26 & 18.02 & 2218.4 \\*
 & SA-fast & 18.64 & 18.75 & 18.81 & 25.28 & 15.95 & 16.26 & 18.08 & 58.3 \\*
 & SA-slow & 18.52 & 18.67 & 18.70 & 25.25 & 15.95 & 16.26 & 17.98 & 113.2 \\*
 & $\mathrm{NLO}(100,6)$ & \textbf{18.50} & \textbf{18.50} & 18.62 & \textbf{18.62} & 15.95 & 16.26 & 17.97 & 1089.2 \\*
Cotengra/KaHyPar & $\mathrm{LO}(16)$ & \textbf{18.50} & 18.55 & 18.64 & 18.72 & 15.95 & 16.26 & 18.01 & 2219.5 \\*
 & SA-fast & 18.65 & 18.71 & 18.77 & 18.80 & 15.95 & 16.26 & 18.11 & 56.1 \\*
 & SA-slow & 18.54 & 18.57 & 18.69 & 18.71 & 15.95 & 16.26 & 18.01 & 110.7 \\*
 & $\mathrm{NLO}(100,6)$ & \textbf{18.50} & \textbf{18.50} & \textbf{18.50} & \textbf{18.62} & 15.95 & 16.26 & 17.96 & 1740.5 \\*
Greedy & $\mathrm{LO}(16)$ & 18.51 & 18.64 & 18.68 & 18.71 & 15.95 & 16.26 & 17.97 & 2187.4 \\*
 & SA-fast & 18.65 & 18.75 & 18.79 & 18.81 & 15.95 & 16.26 & 18.10 & 58.4 \\*
 & SA-slow & 18.53 & 18.67 & 18.70 & 18.71 & 15.95 & 16.26 & 18.01 & 114.1 \\*
 & $\mathrm{NLO}(100,6)$ & \textbf{18.50} & \textbf{18.50} & 18.62 & \textbf{18.62} & 15.95 & 16.26 & 17.93 & 658.4 \\
\midrule
\multicolumn{10}{@{}l}{\textbf{Sycamore-53, $c=28$}} \\*
Random & $\mathrm{LO}(16)$ & 18.76 & 18.87 & 29.11 & 35.43 & 15.95 & 16.26 & 18.24 & 2174.4 \\*
 & SA-fast & 18.86 & 18.93 & 18.97 & 29.15 & 15.95 & 16.26 & 18.29 & 95.1 \\*
 & SA-slow & 18.80 & 18.86 & 18.92 & 28.83 & 15.95 & 16.26 & 18.25 & 186.5 \\*
 & $\mathrm{NLO}(100,6)$ & \textbf{18.75} & \textbf{18.75} & 18.79 & \textbf{18.80} & 15.95 & 16.26 & 18.20 & 1622.5 \\*
Cotengra/KaHyPar & $\mathrm{LO}(16)$ & \textbf{18.75} & 18.80 & 18.84 & 18.90 & 15.95 & 16.26 & 18.21 & 2155.5 \\*
 & SA-fast & 18.87 & 18.91 & 18.95 & 18.99 & 15.95 & 16.26 & 18.33 & 93.2 \\*
 & SA-slow & 18.81 & 18.83 & 18.90 & 18.93 & 15.95 & 16.26 & 18.25 & 183.4 \\*
 & $\mathrm{NLO}(100,6)$ & \textbf{18.75} & \textbf{18.75} & \textbf{18.75} & \textbf{18.80} & 15.95 & 16.26 & 18.21 & 1632.2 \\*
Greedy & $\mathrm{LO}(16)$ & 18.76 & 18.82 & 18.88 & 22.11 & 15.95 & 16.26 & 18.22 & 2143.9 \\*
 & SA-fast & 18.88 & 18.93 & 18.97 & 18.99 & 15.95 & 16.26 & 18.32 & 96.4 \\*
 & SA-slow & 18.80 & 18.87 & 18.91 & 18.93 & 15.95 & 16.26 & 18.24 & 194.8 \\*
 & $\mathrm{NLO}(100,6)$ & \textbf{18.75} & \textbf{18.75} & 18.79 & \textbf{18.80} & 15.95 & 16.26 & 18.19 & 1761.9 \\
\midrule
\multicolumn{10}{@{}l}{\textbf{Sycamore-53, $c=32$}} \\*
Random & $\mathrm{LO}(16)$ & 18.92 & 19.00 & 32.81 & 45.61 & 15.95 & 16.43 & 18.38 & 2152.1 \\*
 & SA-fast & 19.02 & 19.05 & 19.08 & 39.52 & 15.95 & 16.26 & 18.46 & 146.7 \\*
 & SA-slow & 18.97 & 19.01 & 19.04 & 32.76 & 15.95 & 16.26 & 18.40 & 287.4 \\*
 & $\mathrm{NLO}(100,6)$ & \textbf{18.91} & \textbf{18.92} & 18.94 & 18.97 & 15.95 & 16.26 & 18.36 & 1082.6 \\*
Cotengra/KaHyPar & $\mathrm{LO}(16)$ & \textbf{18.91} & 18.95 & 18.98 & 19.01 & 15.95 & 16.26 & 18.38 & 2126.5 \\*
 & SA-fast & 19.02 & 19.04 & 19.07 & 30.29 & 15.95 & 16.26 & 18.46 & 144.8 \\*
 & SA-slow & 18.97 & 19.00 & 19.02 & 19.04 & 15.95 & 16.26 & 18.42 & 288.3 \\*
 & $\mathrm{NLO}(100,6)$ & \textbf{18.91} & \textbf{18.92} & \textbf{18.92} & \textbf{18.94} & 15.95 & 16.26 & 18.35 & 1064.5 \\*
Greedy & $\mathrm{LO}(16)$ & 18.92 & 18.96 & 18.99 & 19.02 & 15.95 & 16.43 & 18.36 & 2103.1 \\*
 & SA-fast & 19.02 & 19.05 & 19.07 & 19.08 & 15.95 & 16.26 & 18.47 & 145.9 \\*
 & SA-slow & 18.97 & 19.01 & 19.04 & 19.05 & 15.95 & 16.26 & 18.42 & 286.6 \\*
 & $\mathrm{NLO}(100,6)$ & \textbf{18.91} & \textbf{18.92} & 18.94 & 18.97 & 15.95 & 16.26 & 18.35 & 1086.1 \\
\midrule
\multicolumn{10}{@{}l}{\textbf{Zuchongzhi-83, $c=16$}} \\*
Random & $\mathrm{LO}(16)$ & 14.82 & 17.93 & 22.67 & 25.16 & 12.64 & 13.00 & 14.17 & 901.9 \\*
 & SA-fast & 14.87 & 15.94 & 18.61 & 23.42 & 12.64 & 12.94 & 14.12 & 54.7 \\*
 & SA-slow & 14.87 & 15.22 & 18.35 & 20.74 & 12.64 & 12.94 & 14.08 & 106.5 \\*
 & $\mathrm{NLO}(100,6)$ & \textbf{14.81} & \textbf{14.82} & \textbf{14.97} & 17.37 & 12.64 & 12.94 & 14.13 & 217.5 \\*
Cotengra/KaHyPar & $\mathrm{LO}(16)$ & 14.84 & 15.50 & 15.75 & 15.81 & 12.64 & 12.94 & 14.18 & 903.1 \\*
 & SA-fast & 14.87 & 15.85 & 17.45 & 20.98 & 12.64 & 12.94 & 14.10 & 54.7 \\*
 & SA-slow & 14.87 & 15.24 & 17.39 & 18.90 & 12.64 & 12.94 & 14.13 & 106.7 \\*
 & $\mathrm{NLO}(100,6)$ & \textbf{14.81} & \textbf{14.82} & \textbf{14.97} & \textbf{14.97} & 12.64 & 13.00 & 14.13 & 543.7 \\*
Greedy & $\mathrm{LO}(16)$ & 14.83 & 16.02 & 18.64 & 21.30 & 12.64 & 12.94 & 14.14 & 906.4 \\*
 & SA-fast & 14.88 & 15.95 & 18.25 & 20.92 & 12.64 & 12.94 & 14.10 & 54.6 \\*
 & SA-slow & 14.84 & 15.21 & 17.40 & 18.88 & 12.64 & 12.94 & 14.19 & 106.6 \\*
 & $\mathrm{NLO}(100,6)$ & \textbf{14.81} & \textbf{14.82} & \textbf{14.97} & 17.37 & 12.64 & 13.00 & 14.13 & 654.3 \\
\midrule
\multicolumn{10}{@{}l}{\textbf{Zuchongzhi-83, $c=20$}} \\*
Random & $\mathrm{LO}(16)$ & 18.44 & 23.36 & 26.41 & 31.66 & 16.56 & 16.86 & 17.82 & 1362.5 \\*
 & SA-fast & 17.87 & 18.55 & 22.17 & 24.01 & 15.65 & 15.95 & 17.11 & 115.1 \\*
 & SA-slow & 17.85 & 18.17 & 22.14 & 24.00 & 15.65 & 15.95 & 17.13 & 224.7 \\*
 & $\mathrm{NLO}(100,6)$ & \textbf{17.83} & \textbf{18.12} & 18.17 & 23.73 & 15.65 & 15.95 & 17.18 & 1697.1 \\*
Cotengra/KaHyPar & $\mathrm{LO}(16)$ & 17.84 & 18.43 & 18.74 & 19.02 & 15.65 & 15.95 & 17.23 & 1375.3 \\*
 & SA-fast & 17.86 & 18.48 & 19.44 & 25.73 & 15.65 & 15.95 & 17.18 & 114.7 \\*
 & SA-slow & 17.85 & 18.16 & 19.14 & 25.66 & 15.65 & 15.95 & 17.18 & 224.4 \\*
 & $\mathrm{NLO}(100,6)$ & \textbf{17.83} & 18.13 & \textbf{18.13} & \textbf{18.13} & 15.65 & 15.95 & 17.16 & 315.0 \\*
Greedy & $\mathrm{LO}(16)$ & 17.92 & 18.90 & 22.68 & 26.49 & 15.95 & 16.26 & 17.30 & 1376.2 \\*
 & SA-fast & 17.85 & 18.49 & 20.85 & 22.19 & 15.65 & 15.95 & 17.17 & 116.3 \\*
 & SA-slow & 17.85 & 18.18 & 20.85 & 22.14 & 15.65 & 15.95 & 17.10 & 226.0 \\*
 & $\mathrm{NLO}(100,6)$ & \textbf{17.83} & \textbf{18.12} & \textbf{18.13} & 18.17 & 15.65 & 15.95 & 17.18 & 1806.9 \\
\midrule
\multicolumn{10}{@{}l}{\textbf{Zuchongzhi-83, $c=24$}} \\*
Random & $\mathrm{LO}(16)$ & 21.36 & 25.97 & 30.96 & 36.58 & 19.27 & 19.57 & 20.70 & 1348.5 \\*
 & SA-fast & 21.08 & 21.76 & 25.66 & 36.12 & 19.27 & 19.57 & 20.45 & 213.2 \\*
 & SA-slow & 21.08 & 21.44 & 25.62 & 25.86 & 19.27 & 19.57 & 20.48 & 414.6 \\*
 & $\mathrm{NLO}(100,6)$ & \textbf{21.07} & 21.13 & 25.38 & 25.73 & 19.27 & 19.57 & 20.48 & 547.0 \\*
 & $\mathrm{NLO}(200,\mathrm{SA}{+}8)$ & \textbf{21.07} & 21.12 & 25.41 & 25.42 & 19.27 & 19.57 & 20.47 & 7200.0 \\*
Cotengra/KaHyPar & $\mathrm{LO}(16)$ & \textbf{21.07} & 22.30 & 22.61 & 23.31 & 19.27 & 19.57 & 20.48 & 1378.2 \\*
 & SA-fast & 21.17 & 21.66 & 23.03 & 25.85 & 18.96 & 19.27 & 20.49 & 215.3 \\*
 & SA-slow & 21.08 & 21.34 & 22.13 & 25.76 & 19.27 & 19.57 & 20.46 & 416.4 \\*
 & $\mathrm{NLO}(100,6)$ & \textbf{21.07} & \textbf{21.07} & 21.25 & 21.78 & 19.27 & 19.57 & 20.49 & 327.3 \\*
 & $\mathrm{NLO}(200,\mathrm{SA}{+}8)$ & \textbf{21.07} & \textbf{21.07} & \textbf{21.13} & \textbf{21.14} & 19.27 & 19.57 & 20.48 & 7200.0 \\*
Greedy & $\mathrm{LO}(16)$ & 21.57 & 23.73 & 26.67 & 28.33 & 19.57 & 19.87 & 21.03 & 1353.0 \\*
 & SA-fast & 21.15 & 21.69 & 25.64 & 27.17 & 18.96 & 19.27 & 20.56 & 212.3 \\*
 & SA-slow & 21.08 & 21.35 & 25.52 & 27.17 & 19.27 & 19.57 & 20.50 & 413.5 \\*
 & $\mathrm{NLO}(100,6)$ & \textbf{21.07} & 21.12 & 25.38 & 25.73 & 19.27 & 19.57 & 20.45 & 549.2 \\*
 & $\mathrm{NLO}(200,\mathrm{SA}{+}8)$ & \textbf{21.07} & 21.12 & \textbf{21.13} & 25.42 & 19.27 & 19.57 & 20.49 & 7200.0 \\
\midrule
\multicolumn{10}{@{}l}{\textbf{Zuchongzhi-83, $c=28$}} \\*
Random & $\mathrm{LO}(16)$ & 24.31 & 28.53 & 35.44 & 45.97 & 22.28 & 22.58 & 23.72 & 1003.3 \\*
 & SA-fast & \textbf{23.60} & 24.35 & 26.60 & 31.17 & 21.67 & 21.98 & 22.98 & 354.6 \\*
 & SA-slow & \textbf{23.60} & 24.00 & 26.29 & 31.18 & 21.67 & 21.98 & 23.01 & 701.0 \\*
 & $\mathrm{NLO}(100,6)$ & \textbf{23.60} & 24.06 & 26.32 & 27.52 & 21.67 & 21.98 & 23.07 & 2176.2 \\*
 & $\mathrm{NLO}(200,\mathrm{SA}{+}8)$ & \textbf{23.60} & 23.96 & 26.27 & 26.27 & 21.67 & 21.98 & 23.10 & 7200.0 \\*
Cotengra/KaHyPar & $\mathrm{LO}(16)$ & 23.68 & 25.10 & 26.19 & 27.39 & 21.67 & 21.98 & 23.12 & 1026.3 \\*
 & SA-fast & 23.61 & 23.77 & 26.05 & 34.99 & 21.67 & 21.98 & 23.01 & 354.1 \\*
 & SA-slow & \textbf{23.60} & 23.65 & 25.39 & 30.10 & 21.67 & 21.98 & 22.98 & 690.9 \\*
 & $\mathrm{NLO}(100,6)$ & \textbf{23.60} & 23.61 & 24.06 & 24.80 & 21.67 & 21.98 & 23.06 & 1413.8 \\*
 & $\mathrm{NLO}(200,\mathrm{SA}{+}8)$ & \textbf{23.60} & \textbf{23.60} & \textbf{23.96} & \textbf{23.96} & 21.67 & 21.98 & 23.06 & 7200.0 \\*
Greedy & $\mathrm{LO}(16)$ & 23.81 & 27.11 & 29.05 & 34.32 & 21.67 & 21.98 & 23.16 & 998.4 \\*
 & SA-fast & 23.61 & 24.02 & 26.88 & 27.51 & 21.67 & 21.98 & 22.98 & 355.3 \\*
 & SA-slow & \textbf{23.60} & 24.04 & 26.82 & 27.48 & 21.67 & 21.98 & 23.01 & 692.4 \\*
 & $\mathrm{NLO}(100,6)$ & \textbf{23.60} & 23.96 & 26.32 & 27.34 & 21.67 & 21.98 & 23.03 & 1969.3 \\*
 & $\mathrm{NLO}(200,\mathrm{SA}{+}8)$ & \textbf{23.60} & 23.96 & 26.18 & 26.28 & 21.67 & 21.98 & 23.07 & 7200.0 \\
\midrule
\multicolumn{10}{@{}l}{\textbf{Zuchongzhi-83, $c=32$}} \\*
Random & $\mathrm{LO}(16)$ & 27.46 & 30.18 & 39.07 & 46.04 & 24.99 & 25.29 & 26.94 & 2463.6 \\*
 & SA-fast & 26.70 & 27.48 & 28.16 & 37.26 & 24.68 & 24.99 & 26.11 & 669.1 \\*
 & SA-slow & 26.69 & 27.45 & 27.66 & 35.95 & 24.68 & 24.99 & 26.10 & 1252.8 \\*
 & $\mathrm{NLO}(100,6)$ & \textbf{26.67} & 27.42 & 27.60 & 37.08 & 24.68 & 24.99 & 26.13 & 886.6 \\*
 & $\mathrm{NLO}(200,\mathrm{SA}{+}8)$ & \textbf{26.67} & \textbf{27.39} & \textbf{27.41} & \textbf{27.45} & 24.68 & 24.99 & 26.17 & 7200.0 \\*
Cotengra/KaHyPar & $\mathrm{LO}(16)$ & 27.06 & 27.64 & 29.50 & 31.31 & 24.99 & 25.29 & 26.53 & 2408.5 \\*
 & SA-fast & 26.68 & 27.45 & 27.53 & 27.76 & 24.68 & 24.99 & 26.09 & 639.7 \\*
 & SA-slow & 26.69 & 27.42 & 27.48 & 27.76 & 24.68 & 24.99 & 26.15 & 1229.7 \\*
 & $\mathrm{NLO}(100,6)$ & \textbf{26.67} & \textbf{27.39} & 27.53 & 28.08 & 24.68 & 24.99 & 26.09 & 440.9 \\*
 & $\mathrm{NLO}(200,\mathrm{SA}{+}8)$ & \textbf{26.67} & \textbf{27.39} & 27.42 & 27.52 & 24.68 & 24.99 & 26.15 & 7200.0 \\*
Greedy & $\mathrm{LO}(16)$ & 27.09 & 27.73 & 29.93 & 37.63 & 24.99 & 25.29 & 26.53 & 2416.4 \\*
 & SA-fast & 26.71 & 27.48 & 27.69 & 38.18 & 24.68 & 24.99 & 26.14 & 644.6 \\*
 & SA-slow & 26.68 & 27.45 & 27.65 & 37.87 & 24.68 & 24.99 & 26.09 & 1232.9 \\*
 & $\mathrm{NLO}(100,6)$ & \textbf{26.67} & 27.41 & 27.60 & 28.03 & 24.68 & 25.04 & 26.13 & 552.9 \\*
 & $\mathrm{NLO}(200,\mathrm{SA}{+}8)$ & \textbf{26.67} & 27.40 & \textbf{27.41} & 27.53 & 24.68 & 24.99 & 26.14 & 7200.0 \\
\end{longtable}
\endgroup

\DoNotMakeWarningsErrors
\providecommand{\newblock}{}

\end{document}